\documentclass[british]{aa}  

\usepackage{graphicx}
\usepackage{txfonts}
\usepackage{subcaption}       
                               
\usepackage{lscape}            
                              
\usepackage{xcolor}
\usepackage{adjustbox} 
\usepackage{booktabs} 
\usepackage{rotating} 
\usepackage{multirow}

\usepackage{array}
\usepackage{longtable}
\usepackage{placeins}
\usepackage{pdflscape}

\usepackage{hyperref}

\usepackage{natbib}
\usepackage{float}
\bibpunct{(}{)}{;}{a}{}{,} 

\begin{document}

\authorrunning{Guti\'{e}rrez Soto et al.}
\titlerunning{Globular cluster system in NGC\,5128} 

   \title{The multiple phases of the build-up of the GC system of NGC\,5128 out to $\sim 32\,R_{\rm e}$}

   \subtitle{Ages and metallicities from 12-band SED fitting}

\author{
  L. A. Guti\'{e}rrez-Soto\inst{1,2,3}\thanks{E-mail: gsoto.angel@gmail.com},
  J. P. Caso\inst{1,4}\thanks{E-mail: jpceda@gmail.com},
  A. L. Chies-Santos\inst{2},
  R. Salinas\inst{5},
  A. Monachesi\inst{6},
  P. Floriano\inst{2},
  P. dos Santos-Lopes\inst{2},
  M. T. Moura\inst{3},
  P. R. T. Coelho\inst{3},
  C. J. Bonatto\inst{2},
  G. B. Oliveira Schwarz\inst{7},
  E. Telles\inst{8},
  L. F. Lomel\'i-N\'u\~nez\inst{8},
  M. Grossi\inst{8},
  N. M. Cardoso\inst{7},
  P. K. Humire\inst{3}
}

\institute{
  Instituto de Astrof\'{i}sica de La Plata (CCT La Plata - CONICET - UNLP), B1900FWA, La Plata, Argentina
  \and
  Departamento de Astronomia, Instituto de F\'isica, Universidade Federal do Rio Grande do Sul (UFRGS), Porto Alegre, RS 90040-060, Brazil
  \and
  Departamento de Astronomia, Instituto de Astronomia, Geof\'isica e Ci\^encias Atmosf\'ericas da USP, Cidade Universit\'aria, 05508-090 S\~ao Paulo, SP, Brazil
  \and
  Consejo Nacional de Investigaciones Cient\'ificas y T\'ecnicas, Godoy Cruz 2290, C1425FQB, Ciudad Aut\'onoma de Buenos Aires, Argentina
  \and
  Nicolaus Copernicus Astronomical Center, Polish Academy of Sciences, Bartycka 18, 00-716 Warszawa, Poland
  \and
  Departamento de Astronom\'ia, Universidad de La Serena, Avenida Ra\'ul Bitr\'an 1305, La Serena, Chile
  \and
  Escola Polit\'ecnica, Universidade de S\~ao Paulo, S\~ao Paulo, 05508-010, SP, Brazil
  \and
  Observat\'orio Nacional, Rua Gal. Jos\'e Cristino 77, 20921-400, Rio~de~Janeiro, RJ, Brazil
}

   \date{Received September 30, 20XX}

  \abstract
   {The system of globular clusters (GCs) in NGC\,5128, the nearest giant early-type galaxy, preserves a record of its assembly history.}
   {We aim to derive ages and metallicities for a large sample of GCs out to large galactocentric distances in order to constrain the formation history of the galaxy.} 
   {We combined new photometry in seven narrow-band filters from the T80-South telescope with published five-band DECam photometry and fitted the 12-band spectral energy distributions with CIGALE.}
   {We obtained ages and metallicities for 884 GCs (with $\chi^2_\nu \leq 2$, out of $\sim$1400 fitted candidates), out to $\sim$186\,kpc ($\sim$32\,$R_\mathrm{e}$), providing the first homogeneous determinations for such a large sample in NGC\,5128. The metallicities agree with spectroscopic values (mean absolute error of $\sim$0.26--0.28\,dex), with a systematic uncertainty of up to $\sim$0.3\,dex from the modelling choices. We decompose the metallicity distribution into metal-poor, intermediate, and metal-rich populations. We also identify a younger, mostly metal-rich population ($<8$\,Gyr), likely associated with a recent major merger. The metal-poor and metal-rich populations show negative metallicity gradients that are robust against the modelling choices, whereas the intermediate population shows a flat gradient (dependent on the stellar population library) that is consistent with radial mixing by the late merger. The metal-rich population is more centrally concentrated than the other two populations. Most of the GCs associated with the streams and shells in the halo (21 of 25) are older than 8\,Gyr and indistinguishable from those of the relaxed halo.}
   {These results support a hierarchical assembly of NGC\,5128, with early \textit{in-situ} formation followed by multiple accretion events and a late major merger.}


   \maketitle
   \nolinenumbers 

 \section{Introduction} 
    
    In the $\Lambda$CDM paradigm, gravitational instabilities in the early Universe led to dark matter haloes (DMHs), that grow in mass through hierarchical assembly \citep[e.g.][]{White:1978, Frenk:1988, Bullock:2017, Frenk:2012}. In this context, it is currently accepted that massive early-type galaxies (ETGs) have undergone two distinct formation phases \citep[e.g.,][]{ose10,Forbes:2011,barbosa21,jegatheesan25}; an initial burst of star formation at high redshift, which resulted in a population of compact objects commonly referred to as red nuggets \linebreak[0] \citep{dam09, vanderWel2014, carnall23, Moura:2025, Leung26}, and a second phase, extending up to the present, ruled by accretion and merger processes, which are responsible for building up the stellar and dark matter haloes of the massive ellipticals from the Local Universe \citep{vdo10,sch14,pul21,2021Davison}. 
    
    The environment plays a key role in the merger history of DMHs, and influences the current properties of the baryonic component of the galaxy. In this sense, recent surveys suggest that galaxy mergers are more frequent in group-like environments than in both, lower and higher-density environments \citep[e.g.,][]{omo23,pea24,sur24}. This is the case even for merger remnants currently residing in clusters of galaxies, that experienced the merging episode before the infall to the cluster, when they used to reside in less massive haloes \citep[e.g.,][]{ben20}.
    
    It is currently accepted that globular clusters (GCs) formed in gas-rich environments at high redshift, and were subsequently redistributed to the halo of the galaxy by merging episodes \citep[e.g.][]{kru19,li19}. In massive galaxies, these merging episodes also contributed by adding GCs to the {\it in situ} population of GCs, particularly with metal-poor ones \citep{Forbes:2011,ram20,rei23, Valenzuela:2025}. Hence, the current properties of globular cluster systems (GCSs) provide valuable insight about the merging history of the host galaxy \citep[e.g.][]{cho19, kru19, pfe23,del24, Moura:2026}. The GCSs associated to massive ETGs in low-density environments are less populated than those hosted by central galaxies of similar stellar mass ($M_{\star}$) in high-density environments \citep{Salinas:2015}, suggesting a paucity of mergers through their evolution \citep{deb22}. In particular, the GCSs hosted by nearby merger remnants often display distinctive properties, including the presence of intermediate-age GCs \citep{str04,ses18}, spatial distributions that follows the low surface-brightness substructure \citep{blo14,enn24} and complex colour distributions \citep{Chies-Santos:2012, cas15,esc20}.
    
    The merger remnant NGC\,5128, also known as Cen\,A, is the central galaxy of the Centaurus group. Presenting $M_\star \approx 2\times 10^{11}\,M_\odot$ and $M_{\rm vir}\approx 4\times 10^{12}\,M_\odot$, it is the nearest giant elliptical ($\approx$ 3.8\,Mpc, \citealt{har10}), with a heliocentric radial velocity of roughly \(547 \pm 5\ \mathrm{km}\,\mathrm{s}^{-1}\) \citep{Graham:1978}. Due to its proximity it has been extensively studied, yet its formation history is still debated. NGC\,5128 has a large GCS ($\approx 3000$ members), with a transitional radius from its intrinsic GCs to intra-group clusters around 55\,kpc \citep{Taylor:2017}. The galaxy is characterised by its prominent dust lane, which traces a warped disc of gas and dust extending from the nucleus out to $\sim$6.5\,kpc \citep{qui06,qui10}. The disc contains $\approx 5\times10^{8}\,M_\odot$ of ${\rm H_I}$ \citep{str10}, $\approx1.4\times 10^{9}\,M_\odot$ of molecular gas and $\approx 1.6\times 10^7\,M_\odot$ of dust \citep{par12}. Recent wide photometric surveys around NGC\,5128 have shown evidence of accretion in the outskirts of this galaxy, with the discovery of several stellar streams, shells and dwarf satellite galaxies \citep{Crn:2016}. These discoveries in NGC\,5128’s stellar halo suggest an active accretion history. Its stellar halo is detected out to 150\,kpc from its centre with a relatively large intermediate-age component within the inner 30\,kpc \citep[e.g.][]{rej22}. All these recent observations provide compelling evidence that the galaxy experienced a recent major merger \citep{wan20}, which may have led to the formation of young GCs \citep[e.g.][]{Woodley:2010}.
    
    In this work, we present a photometric study of the GCS in NGC\,5128, deriving ages and metallicities through SED fitting of 12-band photometry (new photometry in seven narrow-band filters from T80S, combined with the five-band DECam photometry of the catalogue of \citealt{Taylor:2017}) out to 186 kpc from the centre of NGC\,5128. This approach enables us to trace the physical assembly and chemical evolution of the galaxy across a wide radial extent, from the central regions out to the outer halo. While spectroscopic analyses can yield more precise individual measurements, they are inherently time-consuming and typically limited to the central, brighter regions of the galaxy \citep[e.g.,][]{Beasley:2008, Hernandez:2018}. In contrast, our 24 T80S pointings, combined with the DECam catalogue
of \citet{Taylor:2017}, cover the entire NGC\,5128 system, including its faint outskirts, providing a comprehensive view of the GC population that spectroscopy alone cannot achieve within a comparable time frame. The combination of narrow-band filters targeting key spectral features provides metallicity constraints broadly consistent with low-resolution spectroscopic measurements, as demonstrated through comparison with literature values \citetext{\citealt{Chies-Santos:2022, Brito-Silva:2022, Buzzo:2022, Lomei:2025}; \citealt[]{Floriano:2026}; \citealt[]{Santos-Lopes:2026}}. The paper is organised as follows. Section~\ref{sec:photometry} describes the data, the photometry and calibration procedures, as well as the extinction corrections. In Section~\ref{sec:SED-Fitting}, we describe the model-based SED fitting for the estimation of physical parameters. In Section~\ref{sec:results}, we present the results of our SED fitting analysis, which include validation against spectroscopy, analysis of the age--metallicity diagram, global radial gradient analysis, splitting of the GCs into populations, and analysis of gradients per population. Section~\ref{sec:Dis} discusses the implications of these results, and Section~\ref{sec:conclusions} summarises our conclusions.
    
    \section{Photometric Methodology} 
    \label{sec:photometry}
    
    \subsection{Data Acquisition and Preprocessing}
    \label{sec:data-acq}
    
    We used data from two complementary sources: (1) new imaging in seven narrow-band filters obtained with the T80S camera mounted on the T80-South telescope, a 0.83~m robotic facility specifically designed for wide-field optical imaging, and (2) GC photometry in five broad-band filters from the public Dark Energy Camera (DECam) wide-field data, a subset of the `Survey of Centaurus A's Baryonic Structures' (SCABS) published in the catalogue of \citet{Taylor:2017}. The T80-South operates autonomously using the \texttt{chimera}\footnote{https://github.com/astroufsc/chimera/} observatory control system, with observing staff monitoring progress through real-time displays of cloud cover, weather conditions, and observational status \citep{Mendes:2019}.
    
\begin{figure}[t]
    \centering
    \includegraphics[width=\columnwidth]{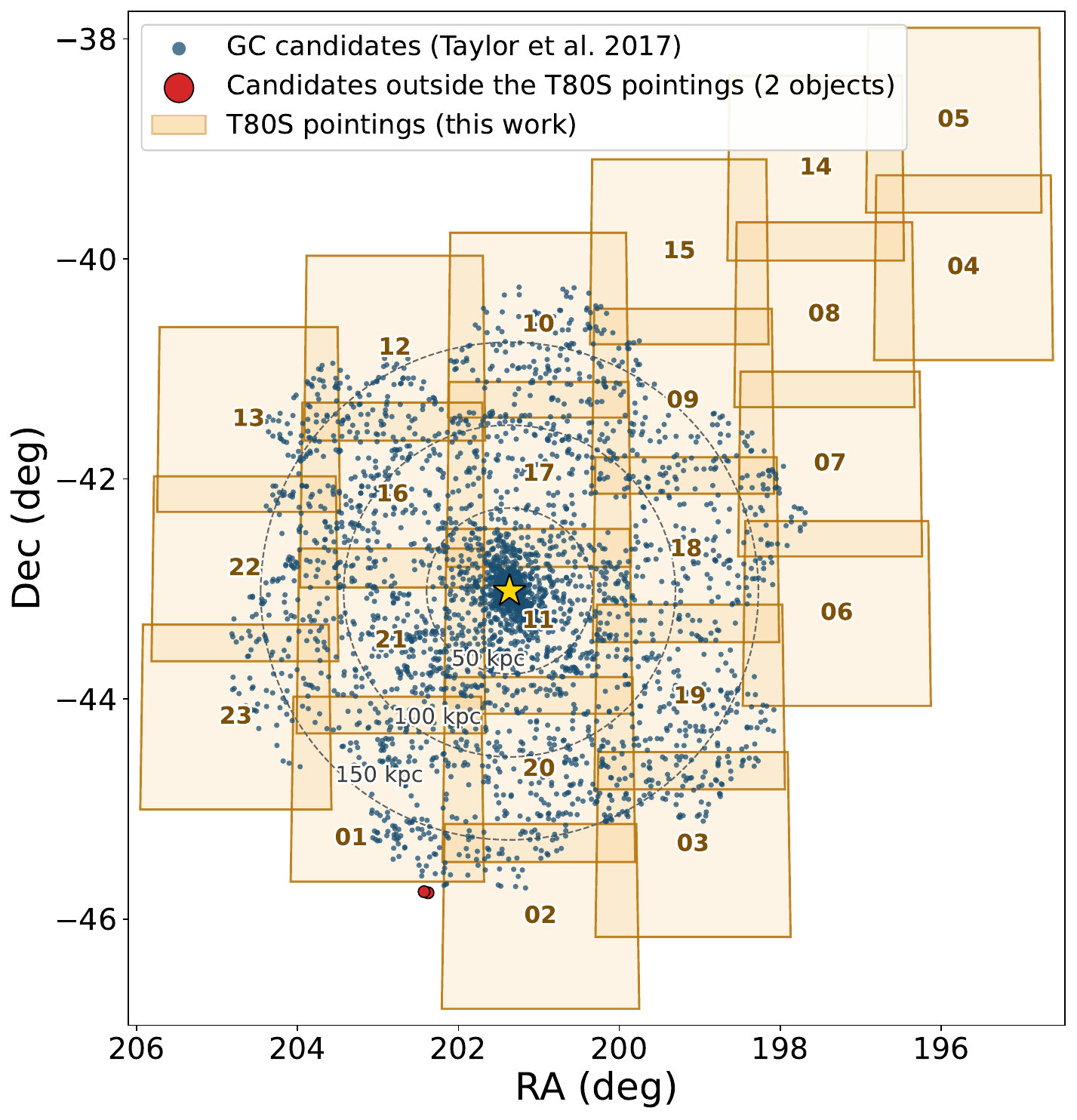}
    \caption{T80-South pointings (shaded polygons) and GC candidates from \citet{Taylor:2017} (blue points). The shaded polygons show the actual footprints of the co-added images, derived from their astrometric solutions. Two candidates that lie outside all pointings are marked with red circles. Dashed circles mark projected radii of 50, 100, and 150\,kpc from the centre of NGC\,5128 (star). One additional pointing (CenA24), at RA\,$\approx 208^\circ$ and Dec\,$\approx -48^\circ$, contains no candidates from \citet{Taylor:2017} and is not shown.}
    \label{fig:coverage}
\end{figure}

    The T80S narrow-band observations were obtained through an approved Target-of-Opportunity (ToO) observing programme with the T80-South telescope, which is operated by the Southern Photometric Local Universe Survey (S-PLUS; \citealp{Mendes:2019}). The programme targeted 24 fields, each covering $1.4^\circ \times 1.4^\circ$, encompassing NGC\,5128 and its GCS. Figure~\ref{fig:coverage} shows 23 of the 24 T80S pointings, together with the positions of the GC candidates of \citet{Taylor:2017}. The twenty-fourth pointing (CenA24) is not shown, as it lies far from the other fields and contains no GC candidates. The new observations cover the full extent of the catalogue: all but two of the 3209 candidates lie within the footprint of at least one pointing; the two exceptions are marked in red in Fig.~\ref{fig:coverage}. The S-PLUS photometric system comprises SDSS-like \textit{griz} bands (see also J-PLUS; \citealp{Cenarro:2019}), the Javalambre \textit{u}-band (uJAVA), and seven narrow-band Javalambre filters centred on key spectral features (Table~\ref{tab:filters}). These narrow-band filters are strategically designed to isolate specific spectral features: $J$0378 covers the [O II] $\lambda$3727 region; $J$0395 targets the Ca H+K $\lambda\lambda$3934,3968 region; $J$0410 includes H$\delta$ $\lambda$4101; $J$0430 encompasses the G-band $\lambda$4300; $J$0515 samples the Mgb triplet $\lambda$5175; $J$0660 captures H$\alpha$ $\lambda$6563; and $J$0861 covers the Ca triplet $\lambda\lambda$8498,8542,8662 \citep{Marin-Franch:2012}. Our analysis combines these seven  T80S narrow-band filters with five DECam broad-band filters (\textit{ugriz}) from \citet{Taylor:2017}, providing 12-band coverage from 3500 to 9250~\AA. The complete characteristics of the filters are presented in Table~\ref{tab:filters} of Appendix~\ref{sec:filters}. 

    All images were processed using the S-PLUS reduction pipeline, Multiband Astronomical Reduction (\texttt{MAR}) package \citep{Schwarz:2025}, which performs standard data reductions including overscan correction, trimming, bias subtraction, flat-fielding, artefact removal, fringing correction, and astrometric calibration. Our photometric analysis was carried out on the final calibrated images, which are delivered by \texttt{MAR} in a science-ready format. Although the T80S camera also provides five broad-band filters similar to those of DECam, we deliberately chose the DECam photometry from \citet{Taylor:2017} for the $ugriz$ bands. This dataset provides homogeneous, deep coverage of the entire NGC\,5128 field and has been extensively used in previous globular cluster studies. Therefore, our Target of Opportunity proposal and observations concentrated on the seven narrow-band filters, which constitute the unique photometric contribution of this telescope to the present work.

 The catalogue of GC candidates as well as their broad-band photometry was originally published by \citet{Taylor:2017}, based on DECam $u'g'r'i'z'$ imaging of the central $\sim$21\,deg$^2$ of the Centaurus~A group, out to projected radii of $\sim$150\,kpc. That article indicates that magnitudes were measured using PSF fitting and calibrated onto the AB $ugriz$ standard system. Background galaxies were removed morphologically, and each remaining candidate was assigned a probability of being a GC, $P$(GC), based on the relative numbers of modelled GCs and foreground stars around it in the $(u-r)_0$ versus $(r-z)_0$ plane. The catalogue contains 3\,209 unique sources, including 385 previously confirmed GCs that did not survive the selection procedure of \citet{Taylor:2017} and therefore have no $P$(GC) (see Sect.~\ref{sec:SED-Fitting}).    

    \subsection{Aperture Photometry and Calibration}
    \label{sec:Aper-pho}
    
    To obtain reliable photometry in regions dominated by the bright background of NGC\,5128, we applied an unsharp masking technique. A detailed description of the procedure and the resulting image quality can be found in Appendix~\ref{sec:galaxy_subtraction}. We performed forced aperture photometry on the seven narrow-band T80S filters using the \texttt{photutils} Python package \citep{bradley2016photutils}. The photometry was conducted at the positions of the 3\,209 GC candidates in our 24 fields, as catalogued by \citet{Taylor:2017}, regardless of whether a given cluster was individually detected in a particular narrow-band image.
    
    Given the T80S pixel scale of 0.55 arcsec pixel$^{-1}$ and typical seeing conditions of $\sim$1.5 arcsec FWHM, we adopted a 3 arcsec diameter aperture. This size was selected after evaluating both 2 and 3 arcsec apertures; the latter provided an optimal balance between flux recovery and signal-to-noise ratio, effectively enclosing the majority of the PSF wings. Local background subtraction was performed using a circular annulus with an inner diameter of 4 arcsec and an outer diameter of 6 arcsec to account for any small-scale residuals remaining after the galaxy background subtraction described in Appendix~\ref{sec:galaxy_subtraction}. Since our photometric zero-points were derived using the same 3 arcsec aperture on Gaia reference stars (described in the following paragraph), any systematic flux loss is self-consistently accounted for in the calibration, and no further aperture corrections were required.

    The photometric calibration followed the methodology used in the S-PLUS internal data releases (iDR6). We selected 100 reference stars in each field based on Gaia quality flags and photometric stability criteria. The
procedure consisted of the following steps: (1) measuring the instrumental photometry of these stars with the same 3\arcsec\ aperture used for the GCs; (2) retrieving their Gaia DR3 XP spectra \citep{Vallenari:2023} and
reconstructing them with the \texttt{gaiaxp} package \citep{Ruz-Mieres:2025}; (3) deriving synthetic magnitudes by convolving the XP spectra with the S-PLUS filter transmission curves; and (4) computing the zero point of each field as the median of the differences between the synthetic and instrumental magnitudes of the 100 reference stars, after iterative 2.5$\sigma$ clipping.

The dispersion of these differences is in the range 0.01--0.02\,mag for the
five redder narrow bands and $\sim$0.05\,mag in the case of $J0378$ and $J0395$, so the statistical uncertainty of the zero points is $\lesssim$0.006\,mag. Figure~\ref{fig:exam-synt} in Appendix~\ref{sec:filters} illustrates the calibration for a representative reference star, comparing its synthetic and instrumental magnitudes.

\begin{figure*}
    \centering
    \begin{minipage}{0.49\textwidth}
    \centering
    \includegraphics[width=\linewidth]{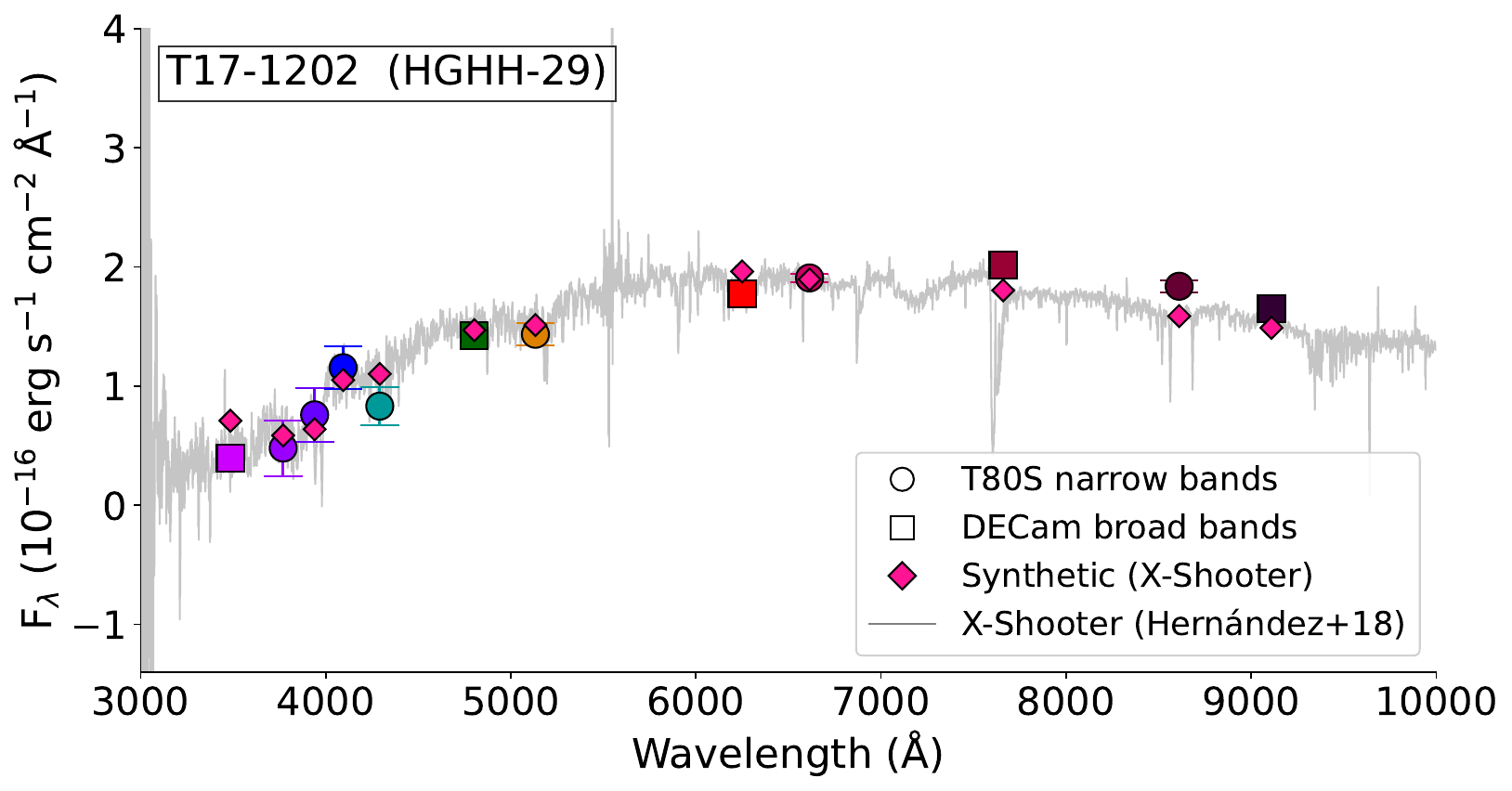}
    \small (a) T17‑1202 
    \end{minipage}
    \hfill
    \begin{minipage}{0.49\textwidth}
    \centering
    \includegraphics[width=\linewidth]{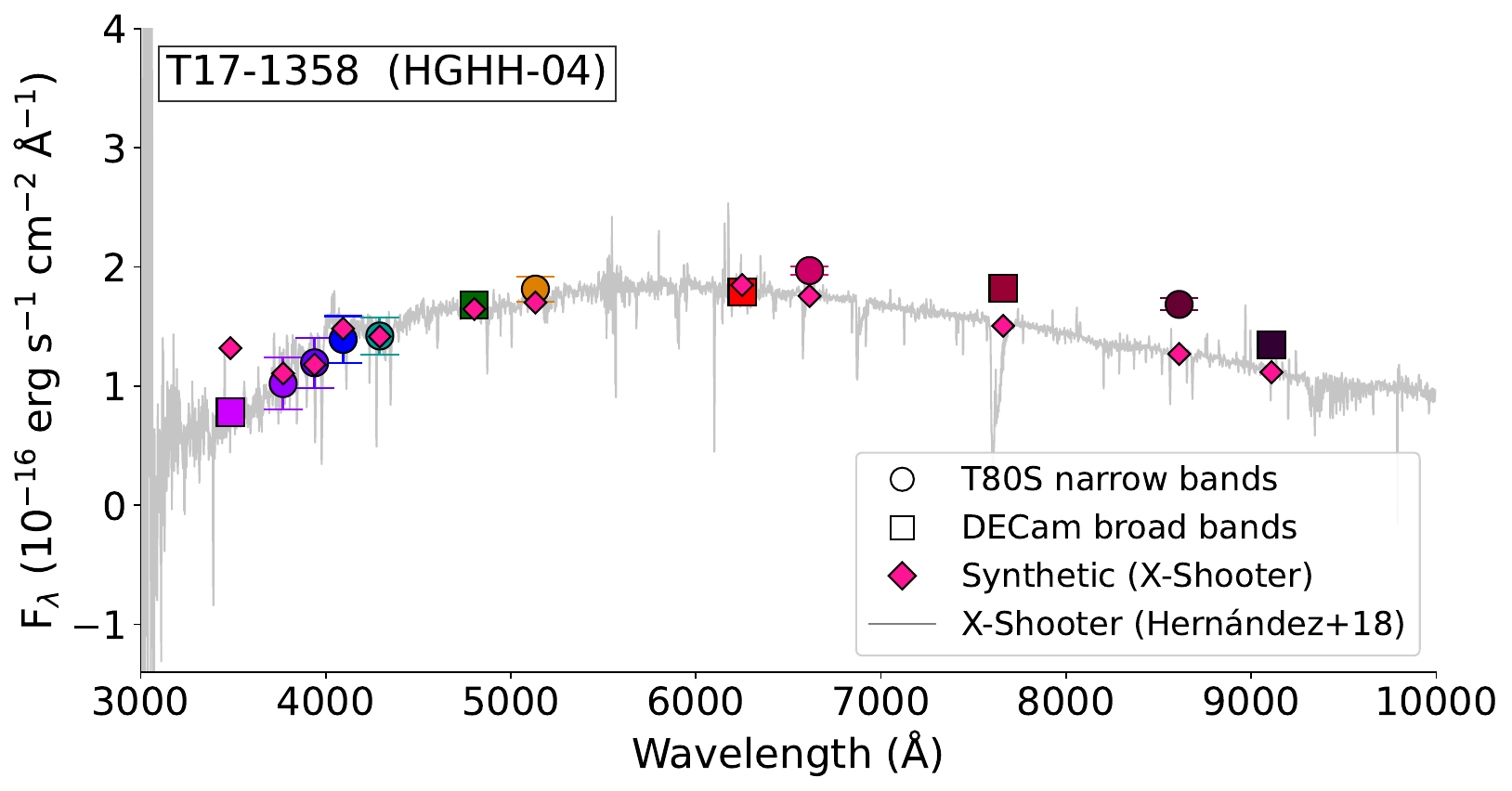}
    \small (b) T17‑1358
    \end{minipage}
    \caption{Example photospectra of two GCs in NGC\,5128 from the catalogue of \citet{Taylor:2017}. The two clusters shown are: (a) T17‑1202 and (b) T17‑1358. Circle symbols represent our 3\arcsec aperture photometry obtained with the T80S narrow‑band filters (from left to right): $J$0378, $J$0395, $J$0410, $J$0430, $J$0515, $J$0660, and $J$0861. Square symbols represent the PSF photometry from \citet{Taylor:2017} (from left to right): $u$, $g$, $r$, $i$, and $z$. All photometric points have been converted from observed magnitudes to flux density units of 10$^{-16}$ erg s$^{-1}$ cm$^{-2}$ \AA$^{-1}$. The continuous grey line shows the X‑Shooter spectrum from \citet{Hernandez:2018}. The $g‑$band magnitudes are 18.80 and 18.62, respectively. Neither the photometry nor the spectrum has been corrected for Galactic extinction. The pink diamonds show the synthetic photometry obtained by convolving the X-Shooter spectrum with the transmission curves of the SDSS $u'g'r'i'z'$ and T80S filters.}
    \label{fig:photospectra}
    \end{figure*}

    Figure~\ref{fig:photospectra} presents example photospectra for two GCs, combining our T80S narrow-band aperture photometry with DECam $u$, $g$, $r$, $i$, and $z$ PSF photometry from \citet{Taylor:2017}, together with the X-Shooter spectrum from \citet{Hernandez:2018}, in order to check consistency. We also show the synthetic photometry obtained by convolving the spectrum with the transmission curves of the filters. The observed photometry agrees with the synthetic one in the blue and green bands, but is systematically redder in the $i$, $z$, and $J0861$ filters. Telluric absorption, which is not corrected in the archival spectra (e.g., the O$_2$ A-band at $\sim$7600\,\AA{} and H$_2$O bands beyond $\sim$8000\,\AA{}; see \citealt{Smette:2015}), accounts for a small part of this difference, which is most likely due to the flux calibration of the spectra, obtained with a narrow slit and not corrected for slit losses. 

    Broad-band photometry was not obtained with T80S, as high-quality DECam measurements are already available in the literature and adequately complement our narrow-band dataset. We note that the DECam measurements were derived using PSF-fitting techniques, whereas our T80S photometry is based on fixed-aperture measurements. We deliberately chose aperture photometry for the narrow-band data to ensure that the fluxes in all seven bands are measured within an identical physical region of each source, which is critical for the accuracy of narrow-band colours. Any systematic flux loss is self-consistently absorbed by the aperture-matched zero-points derived from Gaia reference stars using the same aperture. A comparison with PSF photometry of the CenA11 (one of the 24 T80S pointings that covers the central region of NGC\,5128) field in the $J0378$ and $J0660$ filters confirmed that our aperture measurements agree with the PSF results, supporting the reliability of the adopted approach.
    
    All photometry was corrected for Galactic foreground extinction on a per‑source basis using the Schlegel, Finkbeiner \& Davis (SFD) dust maps \citep{Schlegel:1998}. A detailed description of the extinction coefficients, the applied corrections, and the median reddening is provided in Appendix~\ref{sec:extinc}.

\subsection{Depth of the narrow-band imaging}
\label{sec:depth}

\begin{figure}
    \centering
    \includegraphics[width=0.47\textwidth]{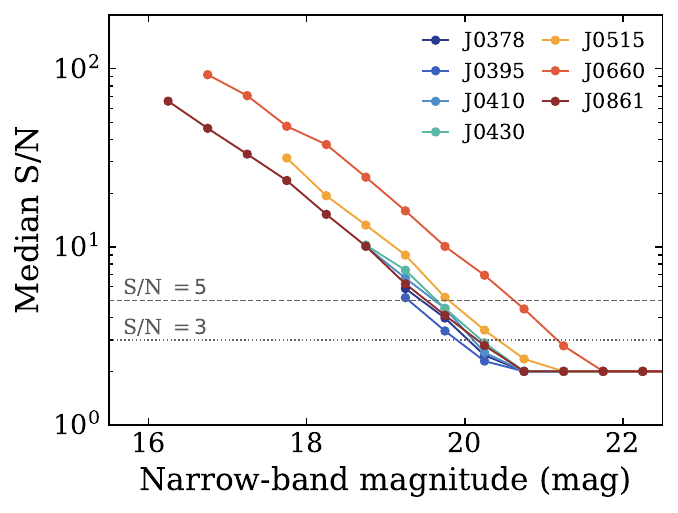}
    \caption{Median S/N as a function of narrow-band magnitude for the seven T80S filters, measured for the 3028 GC candidates of \citet{Taylor:2017}. Magnitudes are AB magnitudes in each filter's own band, in 0.5-mag bins. Filters are colour-coded from the bluest ($J$0378) to the reddest ($J$0861). The dashed and dotted lines mark S/N\,=\,5 and S/N\,=\,3. The flat level at S/N\,=\,2 is the floor imposed by the photometric pipeline (see Sect.~\ref{sec:depth}).}
    \label{fig:snr_depth}
\end{figure}

To quantify the depth of the narrow-band data, we computed the median S/N of our forced-aperture photometry for the 3028 GC candidates of \citet{Taylor:2017} with valid $r$-band magnitudes, in 0.5-mag bins in each filter's own AB magnitude. The results are shown in Fig.~\ref{fig:snr_depth}, and the magnitudes at which the median S/N crosses 3 and 5 are listed in Table~\ref{tab:depth}. Bins containing fewer than three GCs are omitted. 

Typically the spectral energy distribution of GCs correspond to intermediate age to old populations, and then fluxes in bluer bands are lower than in redder ones; consequently, the blue curves (from $J0378$ to $J0430$ filters) start at fainter magnitudes than the red ones ($J$0660 and $J$0861).

The deepest filter is $J$0660, which reaches a 5$\sigma$ depth of 20.64 mag. The remaining filters are 0.8--1.3 mag shallower, with 5$\sigma$ depths between 19.30 mag ($J$0395) and 19.81 mag ($J$0515); $J$0861 reaches 19.54 mag. These differences reflect the combined effect of filter throughput, detector quantum efficiency, sky brightness, and exposure time in each band (Table~\ref{tab:filters}). At the faint end, the median S/N levels off at S/N\,=\,2\ in all filters, because the photometric pipeline caps the magnitude uncertainties at 0.543\,mag (S/N = 2) to avoid divergent errors for sources with fluxes close to zero, while keeping the measured fluxes. The $5\sigma$ depths lie well above this level and are unaffected, whereas the $3\sigma$ depths lie closer to it and may be slightly optimistic. The impact of these depths on the completeness of the final GC sample is quantified in Sect.~\ref{sec:completeness}.

\begin{table}
\centering
\caption{Narrow-band depths, defined as the magnitudes at which the median S/N of the 3028 GC candidates of \citet{Taylor:2017}, computed in 0.5-mag bins of each filter's own magnitude, crosses 3 and 5.}
\label{tab:depth}
\begin{tabular}{llccc}
\hline
Filter & Feature & $\lambda_{\rm eff}$ & $3\sigma$ depth & $5\sigma$ depth \\
 & & $\AA$ & mag & mag \\
\hline
$J$0378 & [O\,\textsc{ii}]   & 3770 & 20.07 & 19.48 \\
$J$0395 & Ca\,H+K            & 3940 & 19.92 & 19.30 \\
$J$0410 & H$\delta$          & 4094 & 20.14 & 19.64 \\
$J$0430 & G\,band            & 4292 & 20.22 & 19.67 \\
$J$0515 & Mg\,b              & 5133 & 20.44 & 19.81 \\
$J$0660 & H$\alpha$          & 6614 & 21.19 & 20.64 \\
$J$0861 & Ca\,\textsc{ii}    & 8611 & 20.17 & 19.54 \\
\hline
\end{tabular}
\end{table}

    \section{Stellar Population Parameters from SED Fitting}
    \label{sec:SED-Fitting}
    
    We performed spectral energy distribution (SED) fitting on our GC sample using photometry from the seven T80S narrow-band filters combined with the five DECam broad-band filters of \citet{Taylor:2017}. The SED fitting was carried out with CIGALE \citep[Code Investigating GALaxy Emission;][]{Boquien:2019}, a publicly available Bayesian analysis tool designed to estimate physical properties of stellar populations.
    
    CIGALE employs a chi-square minimisation approach to find the best-fit model by comparing observed photometry with synthetic photometry from stellar population models. The code uses a Bayesian framework to estimate probability distributions for physical parameters, providing both best-fit values and uncertainties through the analysis of the probability distribution functions. In its standard configuration, CIGALE employs a Bayesian analysis that computes the posterior‑weighted mean and standard deviation of each physical parameter from the full probability distribution function, rather than selecting a single best‑fit model.

    \subsection{Sample Selection and Fitting Setup}
\label{sec:sample-selec}
    
    Prior to running CIGALE, we applied quality criteria to select a clean sample of GCs with reliable photometry. From the initial catalogue of \citet{Taylor:2017}, which contains 3209 unique sources, we first selected objects with a probability, P(GC), of being genuine GCs greater than 0.7, reducing the sample to 2717 candidates. In that catalogue, \(P(\mathrm{GC})\) is derived from the relative numbers of modelled GCs and foreground stars around each source in colour--colour space, after background galaxies are removed morphologically (see Sect.~3 of \citealp{Taylor:2017}). It thus quantifies the risk of foreground star contamination, and more than 99\% of our selected sample have \(P(\mathrm{GC}) > 0.9\). Background galaxies that survive the morphological selection are not accounted for, so some residual contamination cannot be excluded, particularly for red GCs at large radii \citep{Taylor:2017}. The catalogue includes 638 previously confirmed GCs, listed with their former identifiers \citep[e.g.][]{Woodley:2010b}. Of these, 253 survived the selection procedure of \citet{Taylor:2017} and have $P$(GC), whereas the remaining 385 did not survive it (their Sects.~3.4 and 4.1) and are listed in the catalogue without $P$(GC). These 385 GCs are concentrated in the central region (82\% within 20\,kpc; median projected radius of 10\,kpc, compared with 102\,kpc for the candidates with $P$(GC)$\,\geq0.7$), and 181 of them lack DECam photometry. We did not include them, so that the whole sample is selected with the same probabilistic criterion; 175 of the 884 GCs of our final sample are previously confirmed GCs with $P$(GC). 
    
   We then applied quality cuts on the magnitude errors of the narrow-band filters, which are presented in Table~\ref{tab:quality_cuts}. These cuts are more permissive for the bluest filters (\(J0378\), \(J0395\)), which have intrinsically lower signal-to-noise, and stricter for \(J0660\) and \(J0861\), which are the most important for constraining the metallicity. Specifically, we adopted per-object error limits of 0.5--0.8\,mag for the bluer bands, and an object is retained if at least three of the seven narrow-band filters satisfy these thresholds. This procedure yielded a sample of 1\,394 GC candidates (51\% of the probability-selected sample). Because most of these GCs are only marginally detected in the bluest filters as shown in Sect.~\ref{sec:depth}, the selection relies mainly on \(J0515\), \(J0660\), and \(J0861\), where the median errors are 0.36, 0.11, and 0.19\,mag, respectively. The exact thresholds used are provided in Table~\ref{tab:quality_cuts} of Appendix~\ref{sec:quality} for reproducibility.
   We assumed a delayed SFH, the XSL SSP models, and a modified Calzetti attenuation law (details in Appendix~~\ref{sec:conf}); this is our fiducial setup, chosen because it best matches the spectroscopic metallicities (Sect.~\ref{sec:model_dependence}).

\begin{figure*}
    \centering
    \begin{tabular}{l l}
        \includegraphics[width=0.5\linewidth, clip]{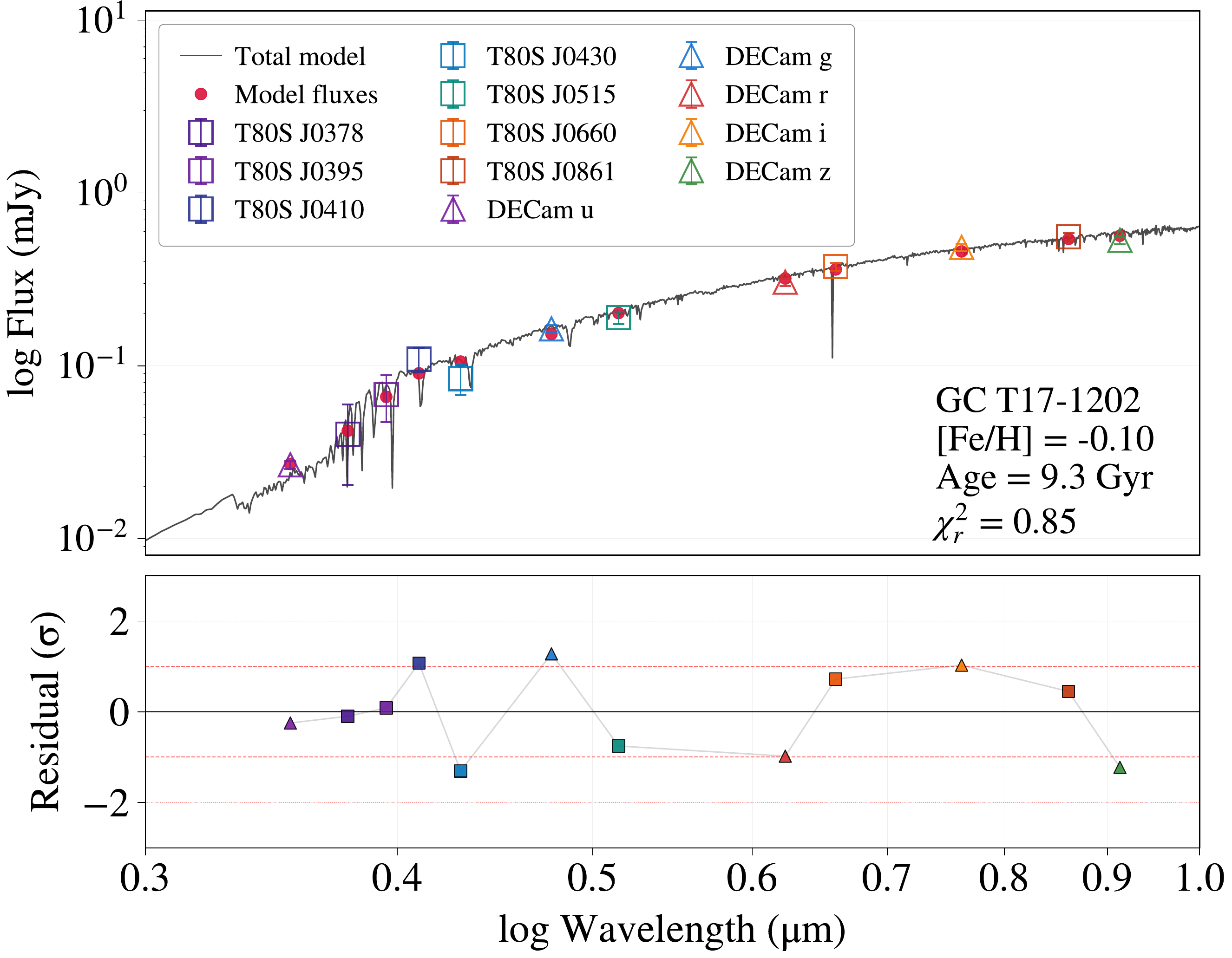}
        \includegraphics[width=0.5\linewidth,  clip]{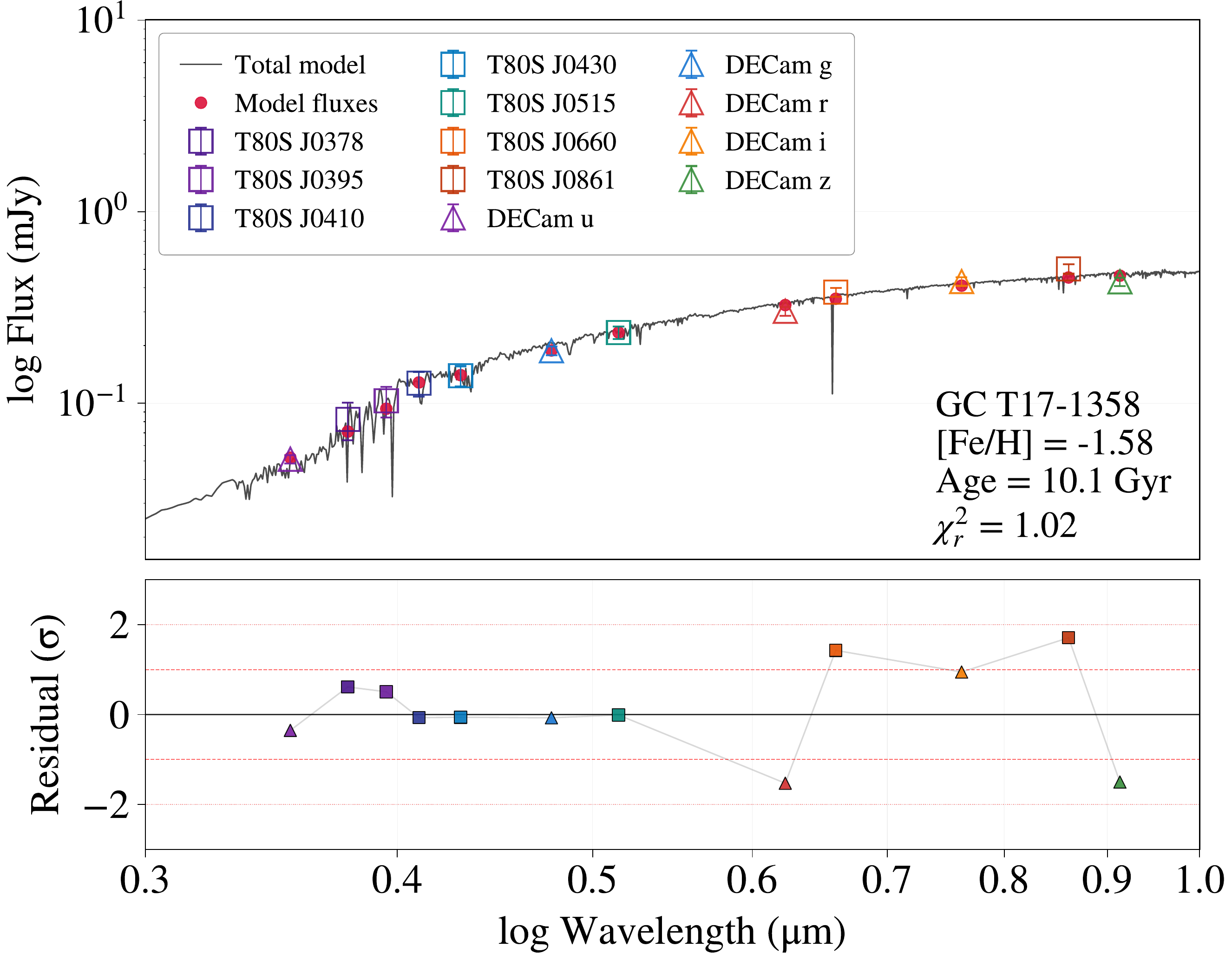} 
        \end{tabular}  
        \caption{SED fitting results for two representative GCs in NGC\,5128 of the Figure~\ref{fig:photospectra}, illustrating the diversity of their stellar populations. \textit{Left:} T17-1202, a moderately metal-rich cluster with an intermediate age ($[\mathrm{Fe/H}] = -0.10$ dex, age = 9.3~Gyr). \textit{Right:} T17-1358, an old, metal-poor cluster ($[\mathrm{Fe/H}] = -1.58$ dex, age = 10.1~Gyr). In both panels, squares with error bars show the observed photometry from the seven T80S narrow-band and five DECam broad-band filters, while the black solid line represents the best-fit CIGALE model. Circular markers indicate the model fluxes integrated in each filter. The lower panels display the normalised residuals (observed minus model divided by the photometric uncertainty), with horizontal dashed and dotted lines indicating residual levels of 0, $\pm1\sigma$, and $\pm2\sigma$. The reduced $\chi^2$ values are 0.85 and 1.02 for T17-1202 and T17-1358, respectively, indicating good-quality fits. Both clusters have previously been studied spectroscopically (e.g., \citealp{Beasley:2008, Hernandez:2018}).}
    \label{fig:SEDs}
    \end{figure*}

    Figure~\ref{fig:SEDs} shows representative CIGALE SED fitting results for two GCs, T17-1202 and T17-1358 (as in Figure~\ref{fig:photospectra}), demonstrating the quality of the best-fit models obtained using our photometric data. CIGALE provides the total metallicity $Z$. For comparison with spectroscopic measurements and for all subsequent analyses, we convert $Z$ into [Fe/H] using $\text{[Fe/H]} \approx \log_{10} (Z/Z_{\sun})$, where  $Z_{\sun}$ is the solar metallicity. 

   To account for uncertainties in the absolute calibration of the combined T80S and DECam photometry  and in the stellar population models, we added in quadrature an uncertainty of 5\% of the flux to all bands, through the \texttt{additionalerror} parameter of CIGALE. The median uncertainty in [Fe/H] for the final sample is 0.54\,dex as shown in Sect.~\ref{sec:model_dependence}.

\subsection{Completeness of the GC sample}
\label{sec:completeness}

\begin{figure}
    \centering
    \includegraphics[width=0.47\textwidth]{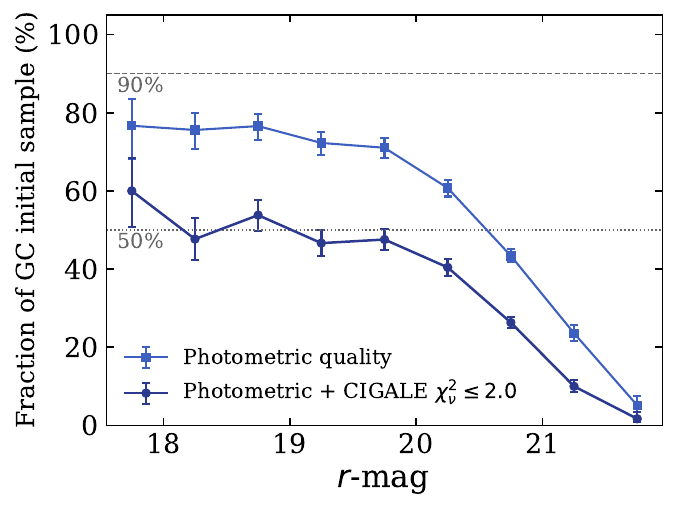}
    \caption{Fraction of the GCs in the initial sample ($P(\mathrm{GC}) \ge 0.7$, 2717 objects) retained by the photometric selection (light blue) and, in addition, by the $\chi^2_\nu \le 2$ cut (dark blue), as a function of $r$-band magnitude. Error bars are 68\% binomial confidence intervals.}
    \label{fig:completeness_r}
\end{figure}

Of the 3209 GC candidates of \citet{Taylor:2017}, 2717 have $P(\mathrm{GC}) \ge 0.7$ and a valid $r$-band magnitude; we refer to these as the initial sample. The photometric criteria of Sect.~\ref{sec:sample-selec} (Table~\ref{tab:quality_cuts}) retain 1394 objects, which were fitted with CIGALE, 884 of these have $\chi^2_\nu \le 2$. Figure~\ref{fig:completeness_r} shows the completeness as a function of $r$. The photometric quality cuts retain 71--77\% of the initial sample for $r < 20$, decreasing to 61\%, 43\%, and 5\% at $r \approx 20.25$, 20.75, and 21.75. Among the photometrically selected objects, the fraction with $\chi^2_\nu \le 2$ is roughly constant at 60--78\% down to $r \approx 20.75$, dropping to 42\% and 33\% at fainter magnitudes. The final sample is therefore $\sim$50\% complete for $r < 20$ and drops rapidly beyond $r \approx 20.5$; its median magnitude is 0.42\,mag brighter than that of the initial sample.

\begin{figure}
    \centering
    \includegraphics[width=0.47\textwidth]{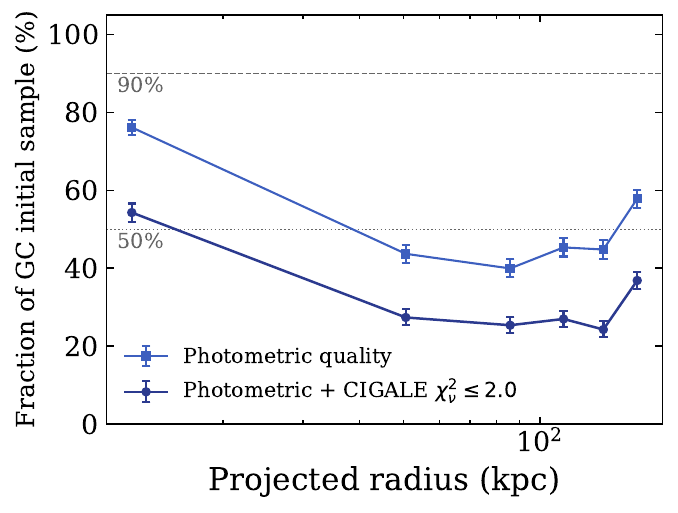}
    \caption{As Fig.~\ref{fig:completeness_r}, but as a function of projected galactocentric radius, for all GCs in the initial sample. Radial bins contain equal numbers of GCs.}
    \label{fig:completeness_radius}
\end{figure}

Most GCs are only marginally detected in the bluest filters: only 8--24\% of the final sample have S/N\,$>$\,3 in $J$0378--$J$0430, compared with 52\%, 99\%, and 92\% in $J$0515, $J$0660, and $J$0861. In practice, the selection therefore relies mainly on these three filters. Completeness also depends on position: 76\% of the GCs in the innermost radial bin (median galactocentric distance $R_{\rm gal} \approx 13$\,kpc) pass the photometric criteria, compared with 40--57\% at $R_{\rm gal} \approx 50$--165\,kpc (Figure~\ref{fig:completeness_radius}). Part of this difference arises because GCs in the outer regions are fainter on average: their median $r$ magnitude is 20.50--20.59 in the outer bins, compared with 20.12 in the innermost one, and the fraction of candidates brighter than $r = 20.3$ decreases from 57\% to 35--40\%. However, the trend persists at fixed magnitude: for $r < 20.3$, 98\% of the GCs in the innermost bin pass the photometric criteria, compared with 56--67\% in the outer bins. An imperfect subtraction of the galaxy light cannot explain this trend, since it would lower the completeness in the inner regions, where the galaxy background is brightest. Moreover, the completeness does not decrease monotonically with radius (57\% in the outermost bin, compared with 40--45\% at intermediate radii), although the GCs have similar magnitudes. This suggests depth variations among the T80S fields, due to the different observing conditions.

The quality cuts do not level out the differences in luminosity with radius: the innermost bin remains 0.4--0.8\,mag brighter than the outer ones in the final sample (0.5--0.6\,mag in the initial sample). To test whether the radial variations in completeness affect the metallicity gradients (see~Sect.~\ref{sec:gradi-Sub}), we repeated the fits for bright GCs only ($r<20$ and $r<19.5$; 404 and 252 GCs) and weighting each GC by the inverse of the completeness in its bin of radius and magnitude. The global slopes ($-0.136\pm0.047$,
$-0.120\pm0.059$, and $-0.103\pm0.038$\,dex\,dex$^{-1}$, respectively) agree
with that of the full sample ($-0.110\pm0.035$), and the slopes of the MP, Int,
and MR populations remain consistent within the uncertainties. In addition, within each radial bin the fraction of the initial sample that reaches the final sample does not depend significantly on the $(g-z)$ colour of \citet{Taylor:2017}, which we use as a proxy for metallicity ($\chi^2$ test, $p=0.06$--$0.96$), so the cuts do not preferentially remove metal-poor or metal-rich GCs. We therefore conclude that the radial variations in completeness are unlikely to produce the measured gradients.

    \section{Results} 
    \label{sec:results}

    \subsection{Metallicity Comparison with the literature}
    \label{sec:comp-lit}
    
    \subsubsection{Seven narrow band plus five broad band filters}
    
    Although our 12-band photometry, particularly the seven narrow-band filters targeting specific spectral features, helps mitigate age-metallicity degeneracy \citep{Worthey:1994}, some residual correlation remains in our parameter estimates. This degeneracy is strongest for intermediate-age clusters ($\sim$5--9~Gyr), where isochrones in colour-metallicity space run nearly parallel \citep{Bruzual:2003}. However, previous spectroscopic studies that have focused on small samples located at the centre of NGC\,5128 have suggested that the GC system is dominated by old populations, with ages typically higher than $\sim$8–10~Gyr \citep{Beasley:2008}. In these older populations, the degeneracy is less severe because stellar evolutionary phases are simpler and their integrated colours are more sensitive to metallicity variations \citep{Conroy:2013}. Our 12-band photometric system, including seven narrow-band filters strategically positioned at key spectral features (Mg\,b triplet, Ca\,H+K, Ca\,II triplet), helps to partially break this degeneracy compared to broad-band photometry alone.
    
\begin{figure}
    \centering
    \includegraphics[width=0.47\textwidth]{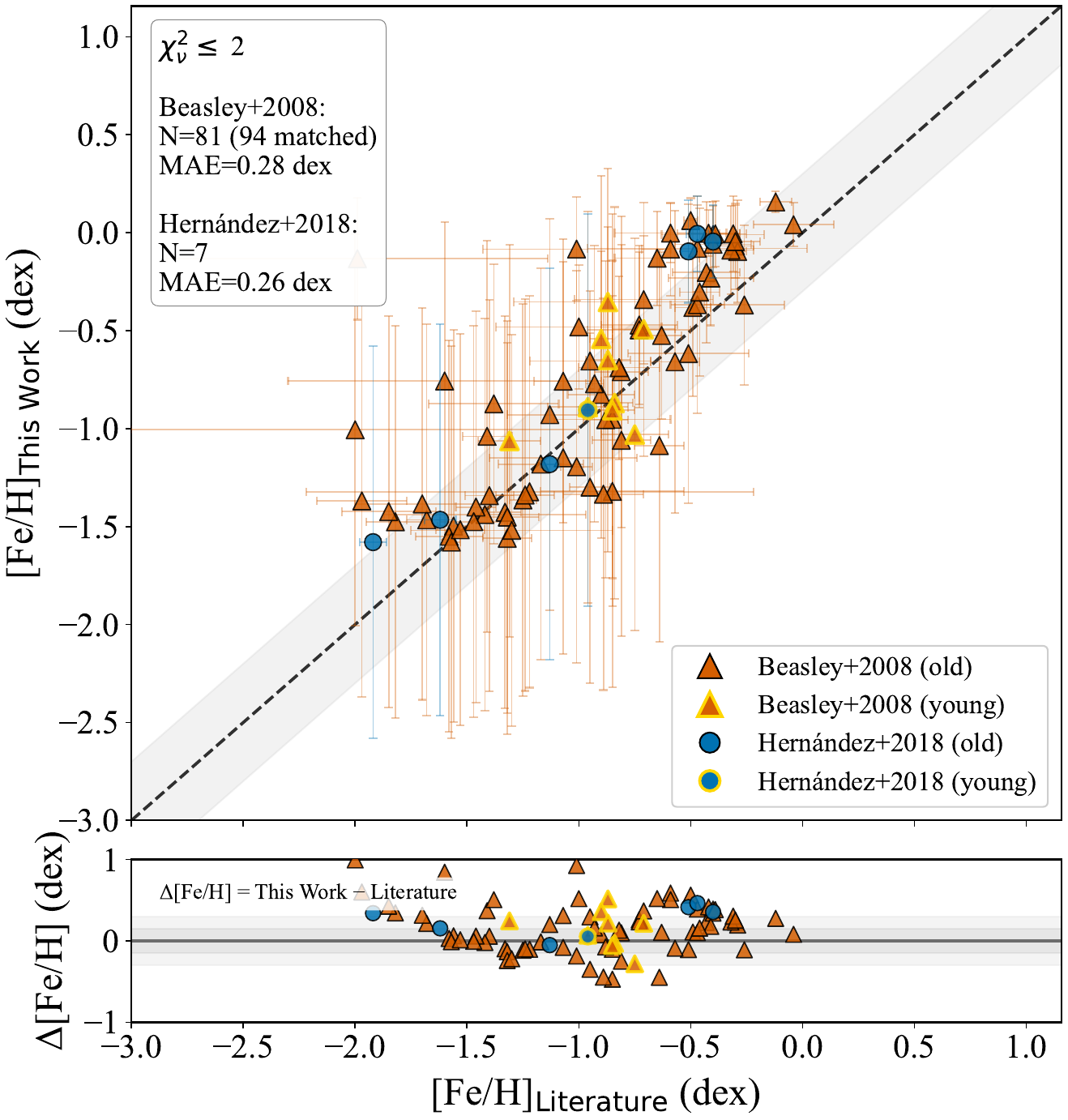}
    \caption{Comparison of metallicities derived in this work using CIGALE (T80S plus DECam photometry) with literature values from \citet{Beasley:2008} (orange triangles) and \citet{Hernandez:2018} (blue circles). \citet{Beasley:2008} measured total metallicities [M/H] from a spectroscopic study of globular clusters in NGC\,5128 using the 2dF facility, while \citet{Hernandez:2018} reported [Fe/H] from high-resolution spectroscopy obtained with X-Shooter. Only objects with $\chi^2_\nu \leq 2.0$ are shown. Points with golden edges indicate clusters with estimated ages $<8$ Gyr (young/intermediate-age population), highlighting those that may be associated with more recent formation episodes. For the comparison with \citet{Beasley:2008} (81 objects with [M/H]), the mean absolute error (MAE) is 0.279 dex with a bias of $+0.177$ dex. For \citet{Hernandez:2018} (7 objects), the MAE is 0.262 dex with a bias of $+0.247$ dex. The median internal uncertainty in our [Fe/H] measurements is 0.54 dex. The positive bias relative to \citet{Beasley:2008} likely reflects systematic differences in abundance scales, $\alpha$-element treatment, and methodological approaches (photometric SED fitting versus spectroscopy), while the youngest clusters (golden edges) do not dominate the overall offset.}
    \label{fig:comp-fe}
    \end{figure}

    \citet{Beasley:2008} derived empirical metallicities, [M/H], and the metallicity distribution function (MDF) for 207 GCs  in NGC\,5128. More recently, \citet{Hernandez:2018} measured detailed chemical abundances, including [Fe/H], for 20 GCs observed with X-Shooter at the Very Large Telescope (VLT). We cross-matched our catalogue of GCs with these two literature samples and compared their metallicity estimates with those inferred from our CIGALE SED fitting. To ensure reliable measurements, we restricted the comparison to objects with good-quality fits, adopting a cut of $\chi^2_\nu \leq 2$. With this criterion,  we identified 94 objects in common with \citet{Beasley:2008}, 81 of which have [M/H] measurements in their catalogue, and 7 objects in common with \citet{Hernandez:2018}. Figure~\ref{fig:comp-fe} shows the comparison between our inferred metallicities and those reported in the literature. Orange triangles correspond to the comparison with \citet{Beasley:2008}, while blue circles represent the comparison with \citet{Hernandez:2018}. In general, we find reasonable agreement between our results and the spectroscopic studies. When comparing  the 81 clusters in common with \citet{Beasley:2008}, we obtain a mean absolute error (MAE) of $\sim$0.28~dex and a systematic offset of $\sim$+0.18~dex (our [Fe/H] higher than their [M/H]). For \citet{Hernandez:2018} (7 clusters), we find an MAE of $\sim$0.26~dex and a bias of $\sim$+0.25~dex (our [Fe/H] higher than their [Fe/H]).

\citet{Beasley:2008} report total metallicity [M/H], while \citet{Hernandez:2018} measured iron abundances [Fe/H]. Our own values are derived from the total metallicity Z returned by \textsc{Cigale} and converted to logarithmic scale as $\log(Z/\mathrm{Z}_{\odot})$, and therefore represent [M/H] rather than [Fe/H]. For old, $\alpha$-enhanced stellar populations, [M/H] should exceed [Fe/H] by $\sim$0.2--0.3~dex \citep{Thomas:2003}. However, \citet{Hernandez:2018} found excellent agreement between their [Fe/H] measurements and the [M/H] values from \citet{Beasley:2008} without applying any transformation (see Fig.~8 in \citealt{Beasley:2008}), suggesting that the Beasley et al. scale is effectively closer to [Fe/H] than to true total metallicity. The offset found (+0.18 dex) with \citet{Beasley:2008} is consistent with \citet{Hernandez:2018} result of +0.25~dex, both indicating a systematic difference of $\sim$0.2--0.3~dex between our photometric metallicities and the spectroscopic scale. 
    
The observed offsets are consistent with the well-known degeneracies affecting photometric SED fitting when estimating metallicities for old stellar populations. We note that even spectroscopic metallicities derived from high signal-to-noise Calcium Triplet (CaT) measurements show significant intrinsic scatter when compared with literature values. For example, \citet{Usher:2012} compared different calibrations of the calcium triplet (CaT) against literature metallicities based on Lick indices and SSP models, finding rms dispersions of 0.20–0.27 dex and reduced $\chi^2$ values up to $\sim$2.3. This highlights that a substantial portion of the dispersion observed in metallicity comparisons is intrinsic to the calibration methods themselves, rather than solely driven by photometric uncertainties.

  Consequently, the 12-band photometric system provides metallicities consistent with the spectroscopic scale to within $\sim$0.3\,dex, and the inclusion of the narrow-band filters improves their accuracy (see  Sect.~\ref{sec:broadband_test}). The consistency with spectroscopic studies validates our approach for population-level analyses where spectroscopy of individual clusters is not feasible.

We further examined the subsample of metal rich candidates, defined as old clusters (age $>8$~Gyr) with photometric $\mathrm{[Fe/H]}\ge-0.2$. Among the 27 such objects with spectroscopic measurements, the mean offset is around $+0.46$ dex, and only 2 out of 27 GCs have spectroscopic metallicities $\ge-0.2$~dex. This indicates a systematic overestimation of metallicity at the metal-rich end, which we attribute to the age--metallicity degeneracy. This could also contribute to the global MAE and bias.

     \begin{figure*}
    \centering
    \includegraphics[width=\textwidth]{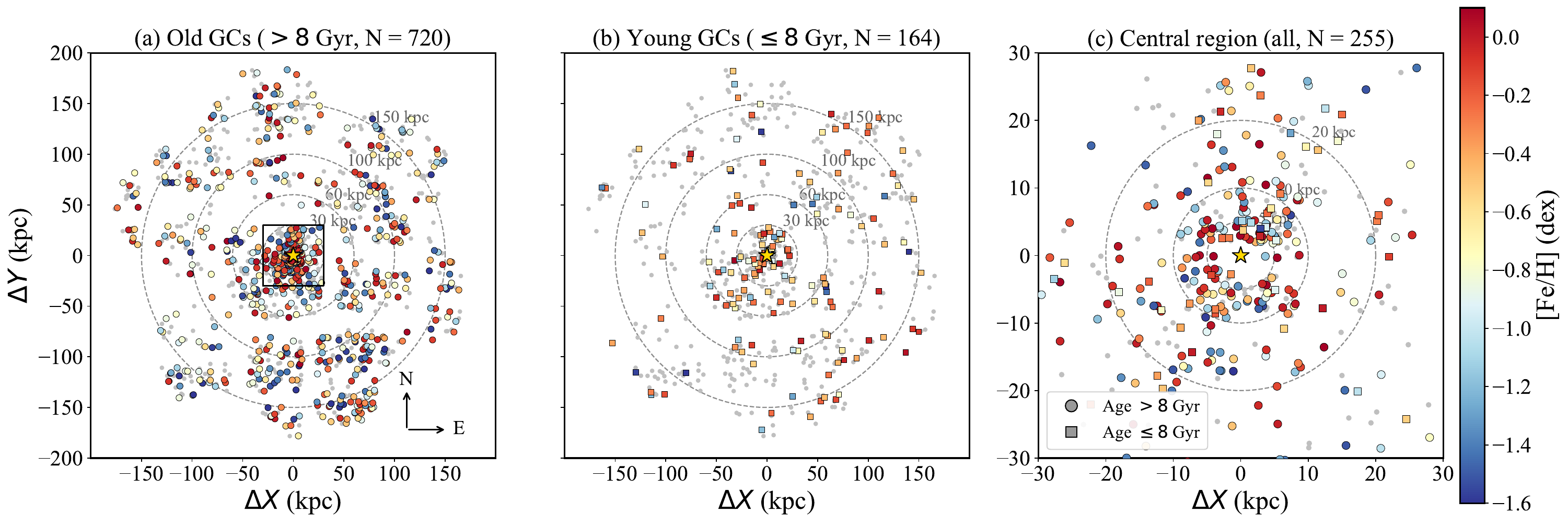}
    \caption{Projected spatial distribution of the GCs with good SED fits ($\chi^2_\nu \le 2$), colour-coded by metallicity. \textit{(a)} Old GCs (age $> 8$\,Gyr); \textit{(b)} young GCs (age $\le 8$\,Gyr); \textit{(c)} zoom on the central region (all GCs), marked by the black box in panel (a). Grey dots show the GCs with poor fits ($\chi^2_\nu > 2$). Dashed circles mark projected radii of 30, 60, 100, and 150\,kpc (5, 10, and 20\,kpc in panel c). X and Y increase towards the east and the north, respectively. The star marks the centre of NGC\,5128. Gaps in the distribution reflect the selection of the sample (photometric quality and $\chi^2_\nu$ cuts, Sect.~\ref{sec:completeness}), rather than
the spatial coverage, since the T80S pointings cover the full catalogue of \citet{Taylor:2017} (Fig.~\ref{fig:coverage}). In panels (b) and (c), GCs younger than 8\,Gyr are shown as squares and older GCs as circles.}
    \label{fig:Distri-spa}
    \end{figure*}

\subsubsection{Contribution of the narrow-band filters}
\label{sec:broadband_test}

To quantify the contribution of the narrow-band filters, we repeated the CIGALE fit using only the broad-band magnitudes, with the same input catalogue and configuration; the only change was the removal of the seven T80S narrow-band filters. To ensure a fair comparison, both runs are compared with spectroscopy using exactly the same objects: the 81 GCs from \citet{Beasley:2008} with [M/H] measurements and the 7 from \citet{Hernandez:2018} (Sect.~\ref{sec:comp-lit}). Including the narrow-band filters reduces the offset with respect to \citet{Beasley:2008} from $+0.30$ to $+0.18$\,dex and the MAE from 0.33 to 0.28\,dex; for \citet{Hernandez:2018}, the MAE decreases from 0.42 to 0.26\,dex. The results are the same if we restrict the comparison to the 801 GCs with $\chi^2_\nu \le 2$  common to both runs (out of 884 with narrow bands and 1155 without them). The narrow-band filters therefore improve the accuracy of the metallicities. However, they do not appreciably reduce the formal uncertainties (median $\sigma_{\rm [Fe/H]}$ of 0.54 and 0.55\,dex with and without narrow bands), and for the full sample the metallicities of the two runs differ only slightly (median difference $+0.03$\,dex, scatter 0.06\,dex).

When internal dust attenuation is switched off in both runs, the narrow-band filters reduce the offset only from $+0.49$ to $+0.46$\,dex, compared with a reduction from $+0.30$ to $+0.18$\,dex when dust attenuation is included. This suggests that one of the main contributions
of the narrow-band filters is to partially break the degeneracy between dust attenuation and metallicity (Sect.~\ref{sec:model_dependence}). The gain is limited by the depth of the bluest narrow-band filters, in which most GCs are only marginally detected (Sect.~\ref{sec:depth}). Deeper narrow-band imaging, or surveys with many more narrow-band filters such as J-PAS, should provide stronger constraints.

\subsubsection{Dependence on the modelling choices}
\label{sec:model_dependence}

To quantify the dependence of the metallicities on the modelling choices, we repeated the fit changing one ingredient at a time with respect to our fiducial configuration (XSL library, delayed SFH with $\tau \le 100$\,Myr, and low dust attenuation; Appendix~\ref{sec:conf}), using the same input photometry: (i) the BC03 library \citep{Bruzual:2003}; (ii) a bursty SFH (\texttt{sfhperiodic}); and (iii) no internal dust attenuation. The fiducial configuration was defined before these tests. All configurations are compared with spectroscopy using the same objects in all cases: the 81 GCs from \citet{Beasley:2008} with [M/H] measurements and the 7 from \citet{Hernandez:2018} (Table~\ref{tab:model_dependence}).

All alternative configurations yield higher metallicities than the fiducial one, with offsets of $+0.46$ to $+0.49$\,dex against spectroscopy, compared with $+0.18$\,dex for the fiducial. Since BC03 and the bursty SFH fit the photometry as well as the fiducial configuration (921 and 854 GCs with $\chi^2_\nu \le 2$, compared with 884), the absolute metallicity scale carries a systematic uncertainty of up to $\sim$0.3\,dex associated with the modelling choices. However, the scatter with respect to spectroscopy is similar in all cases (0.31--0.38\,dex), so the models mainly introduce a systematic offset in the metallicities, although individual metallicities differ from the fiducial values by 0.2--0.3\,dex as shown in Table~\ref{tab:model_dependence}.

Removing the dust attenuation reduces the median formal uncertainty in [Fe/H] from 0.54 to 0.11\,dex, but increases the offset to $+0.46$\,dex and reduces the number of acceptable fits to 667. The formal uncertainties of our metallicities are therefore dominated by the degeneracy between dust attenuation and metallicity. Since GCs are essentially dust-free, this suggests that the attenuation parameters act mainly as nuisance parameters that absorb residual colour mismatches.

\begin{table*}
\centering
\caption{Dependence of the metallicities on the modelling choices.}
\label{tab:model_dependence}
\begin{tabular}{lccccccc}
\hline
Configuration & $N_{\chi^2}$ & $\sigma_{\rm [Fe/H]}$ & \multicolumn{3}{c}{Beasley+08} & Hern\'andez+18 & $\Delta$[Fe/H] \\
 & & (dex) & MAE & bias & scatter & MAE & (dex) \\
\hline
Fiducial (XSL)            &  884 & 0.54 & 0.28 & $+0.18$ & 0.35 & 0.26 & -- \\
BC03                       &  921 & 0.50 & 0.49 & $+0.47$ & 0.35 & 0.57 & $+0.08 \pm 0.34$ \\
Bursty SFH                 &  854 & 0.45 & 0.50 & $+0.49$ & 0.38 & 0.50 & $+0.17 \pm 0.34$ \\
No internal dust           &  667 & 0.11 & 0.48 & $+0.46$ & 0.32 & 0.64 & $+0.18 \pm 0.19$ \\
Broad bands only           & 1155 & 0.55 & 0.33 & $+0.30$ & 0.31 & 0.42 & $+0.03 \pm 0.06$ \\
Broad bands only, no dust  &  677 & 0.12 & 0.50 & $+0.49$ & 0.33 & 0.65 & $+0.21 \pm 0.21$ \\
\hline
\end{tabular}
\tablefoot{All configurations use the same input photometry. MAE, bias, and scatter
   (in dex) are computed with respect to the spectroscopic values using the same objects in all configurations (81 GCs from \citet{Beasley:2008} and 7 from \citet{Hernandez:2018}). $N_{\chi^2}$: number of GCs with $\chi^2_\nu \le 2$; $\sigma_{\rm [Fe/H]}$: median formal uncertainty of these GCs; $\Delta$[Fe/H]: median difference with respect to the fiducial configuration, computed for the 884 GCs of the final sample, with the scatter (1.48\,MAD). The last two rows correspond to the broad-band-only runs of Sect.~\ref{sec:broadband_test}.}
\end{table*}
    
    \subsection{Global age and metallicity properties of the Globular Cluster System}
    \label{sec:Global}
    
    Our analysis yields 1394 GC candidates fitted with CIGALE. Of these, 884 have $\chi^2_\nu \le 2.0$ (hereafter ``good-quality'' clusters), 506  exhibit poorer fits, and for 4 the fit did not converge. These 510 objects are excluded from the population analyses, though we retain the poorer fits in some figures for completeness. Figure~\ref{fig:Distri-spa} shows the projected spatial distribution of the good-quality GCs, separating old (age $> 8$\,Gyr) and young (age $\le 8$\,Gyr) clusters, together with a zoom on the central region. The GC system is strongly concentrated towards the centre of NGC\,5128, with clusters spanning projected radii from 2.7 to 186\,kpc, assuming a distance of 3.8\,Mpc \citep{har10}. Metal-rich clusters dominate the central region, whereas the outskirts host a wider mix of metallicities. Young GCs are also concentrated towards the centre, but, like the old ones, they are also found out to the outer halo.

\begin{figure*}[ht!]
    \centering
    \begin{minipage}{0.48\textwidth}
    \centering
    \includegraphics[width=\textwidth, clip]{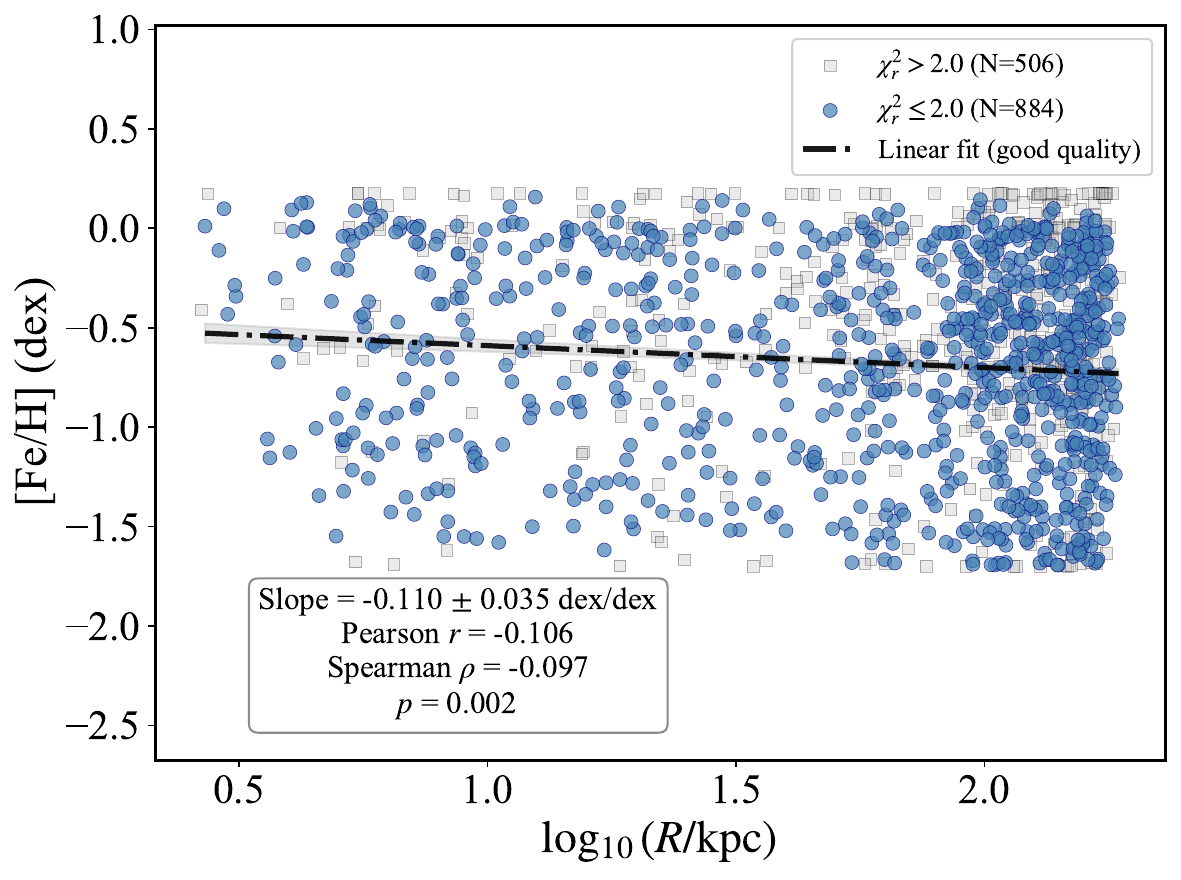}
    \end{minipage}
    \hfill
    \begin{minipage}{0.48\textwidth}
    \centering
    \includegraphics[width=\textwidth, clip]{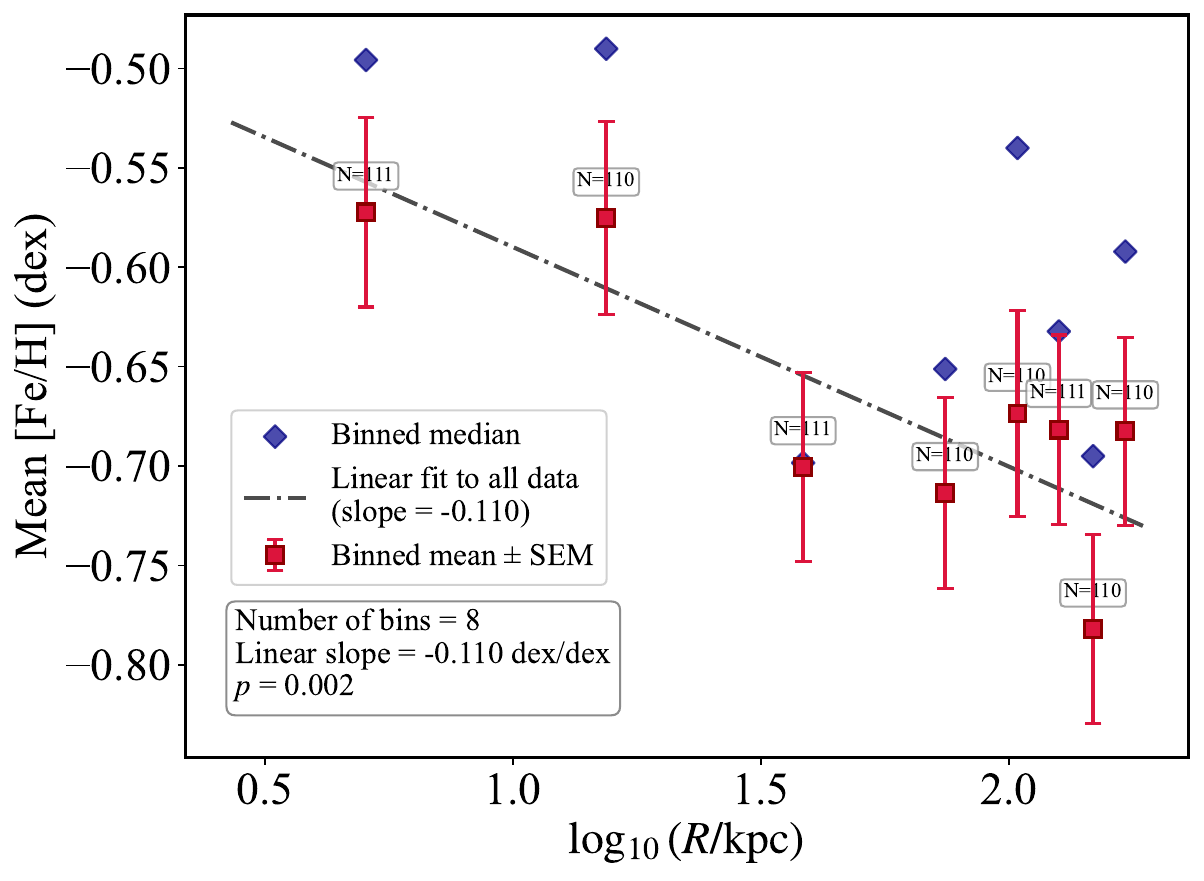}
    \end{minipage}  
        \caption{Radial metallicity gradient of globular clusters in NGC\,5128. \textit{Left:} Individual cluster metallicity [Fe/H] versus logarithm of projected radius (R in kpc). The black dash-dot line shows the best linear fit with slope $-0.110 \pm 0.035$~dex/dex (Pearson $r = -0.106$, $p = 0.0016$), and the shaded region indicates the $1\sigma$ confidence interval. The negative gradient indicates that inner clusters are on average more metal-rich than those in the outer halo. \textit{Right:} Binned analysis of the radial gradient, with red squares showing the mean [Fe/H] in each radial bin (error bars represent standard error of the mean) and blue diamonds indicating the median. The dashed line reproduces the linear fit from panel \textit{left} for comparison. The gradient persists in the binned analysis, confirming that it is not driven by outliers. Bins contain equal numbers of clusters, with $N$ values indicated near each point. Both panels reveal a statistically significant negative metallicity gradient, consistent with a transition from an in-situ dominated inner region to an accretion-dominated outer halo for NGC\,5128's globular cluster system. The lower envelope at [Fe/H] $\approx$ –1.7 corresponds to the minimum metallicity of the model grid (Appendix~\ref{sec:conf}).}
    \label{fig:radial_gradient_combined}
    \end{figure*}

    We quantify the spatial metallicity variation in Figure~\ref{fig:radial_gradient_combined}, which combines individual cluster measurements and binned analysis. Left panel  shows [Fe/H] versus logarithm of projected radius for all 884 clusters. A linear least-squares fit (black dash-dotted line) yields a slope of $-0.110 \pm 0.035$~dex per dex in radius, corresponding to a Pearson correlation coefficient of $r = -0.106$ ($p = 0.0016$). This statistically significant negative gradient indicates that inner clusters are, on average, more metal-rich than those in the outer halo. The measured slope represents a moderate but clear metallicity gradient.

    The right panel presents a binned analysis that confirms that the gradient is not driven by outliers. The mean metallicity in each radial bin (red squares; error bars represent the standard error of the mean) decreases systematically with radius, while the median values (blue diamonds) broadly follow the same trend. The dashed line reproduces the linear fit from the left panel for comparison. The metallicity gradients of GC systems in early-type galaxies range from about $-0.1$ to $-0.4$\,dex\,dex$^{-1}$ \citep[e.g.][]{Forbes:2011} and become shallower as galaxy mass increases \citep{pas15}. For galaxies with $M_\star > 10^{11}\,M_\odot$, \citet{pas15} found $-0.07\pm0.08$ and $-0.08\pm0.09$\,dex\,dex$^{-1}$ for the red and blue subpopulations, respectively. Also, \citet{Harris:2009b} obtained $\Delta\log Z/\Delta\log R = -0.10\pm0.02$ for both the red and blue GCs of six giant ellipticals. The gradient of NGC\,5128 is therefore comparable to those of other massive early-type galaxies. In these galaxies, the flattening is attributed to their richer accretion and merger histories, which is consistent with the complex merger history of NGC\,5128. 

      When the sample is split by age, the global gradient is driven by the old clusters: GCs older than 8\,Gyr show a slope of $-0.129 \pm 0.039$\,dex\,dex$^{-1}$ ($p = 0.001$), whereas the 164 younger GCs show no significant gradient ($-0.013 \pm 0.070$\,dex\,dex$^{-1}$, $p = 0.85$). Figure~\ref{fig:Distri-spa}b illustrates that the young GCs also show no radial segregation with metallicity: those with [Fe/H]~$< -1$ ($N = 28$) and [Fe/H]~$\ge -1$ ($N = 136$) have median projected radii of 68 and 80\,kpc, respectively, and a two-sample Kolmogorov--Smirnov test yields $p = 0.68$. We do not weight the fits by the formal [Fe/H] uncertainties, because these correlate with [Fe/H] itself and are larger than the observed scatter around the fits, so that weighting would bias the slopes towards the most metal-rich GCs (see Sect.~\ref{sec:gradi-Sub} for subpopulations). A jackknife and a bootstrap with replacement (2000 realisations) give uncertainties that agree with the formal ones within $\sim$5\%. The global and old-GC slopes are negative in all bootstrap realisations, whereas the young-GC slope is negative in only 57\% of them, consistent with no gradient.
    
\begin{figure}
    \centering
    \includegraphics[width=0.5\textwidth,  clip]{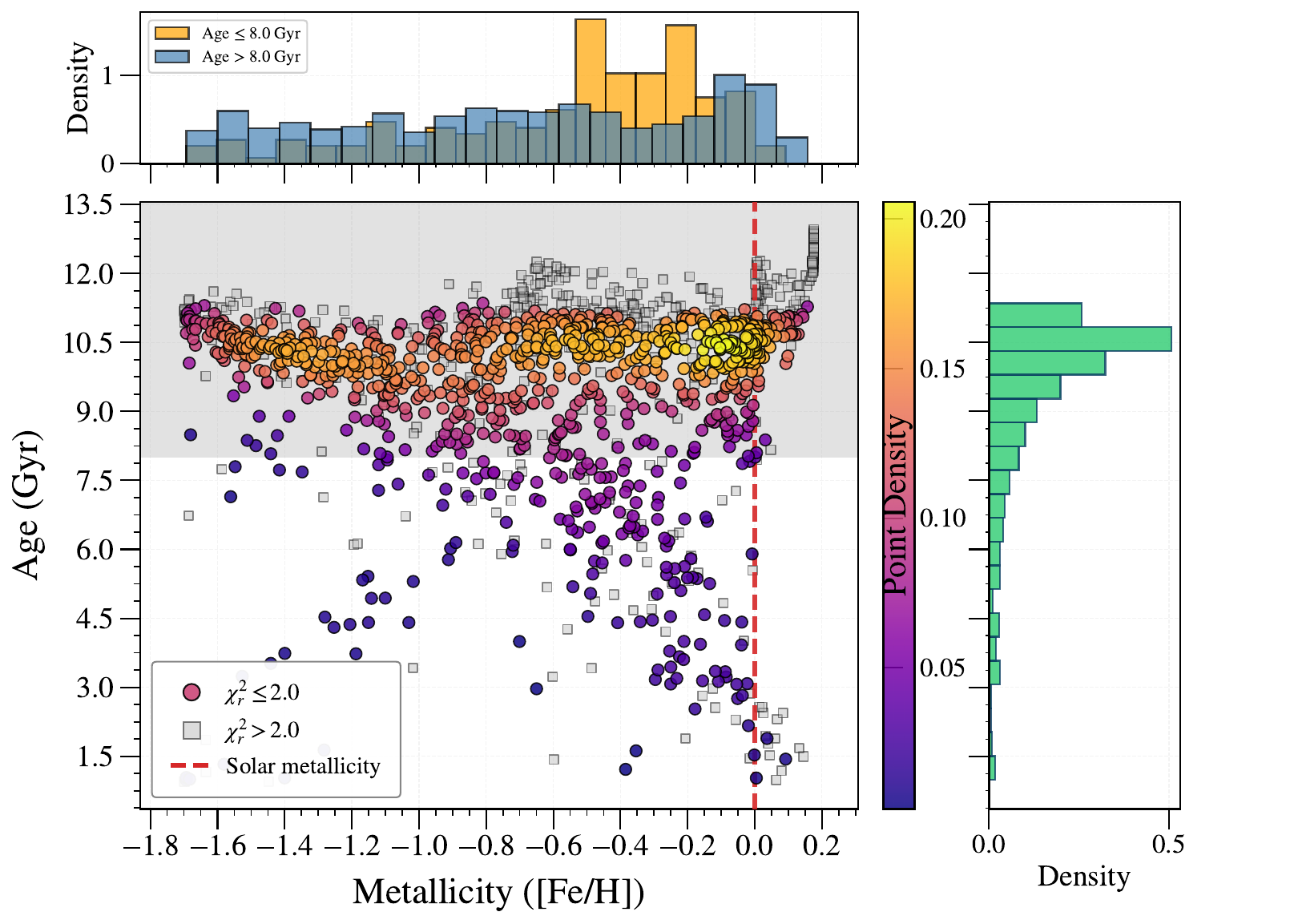}
    \caption{Age–metallicity relation for GCs in NGC\,5128. Points represent individual clusters, coloured by local point density (darker colours indicate higher density, see colour bar). Filled circles with black edges show clusters with good SED fits ($\chi^2_\nu \leq 2.0$; $N=884$), while grey squares with black edges represent poor fits ($\chi^2_\nu > 2.0$). The red dashed line marks solar metallicity ([Fe/H] = 0). The light grey shaded region highlights the old population (age $>8$ Gyr). Top and right panels show marginal distributions of metallicity and age, respectively. In the top panel, the metallicity distribution is split into two groups: clusters younger than 8 Gyr (orange histogram) and older than 8 Gyr (blue histogram). The mean age of well-fitted clusters is $9.2 \pm 2.1$ Gyr with mean metallicity $\langle \mathrm{[Fe/H]} \rangle = -0.67 \pm 0.51$ dex. The distribution shows a dominant population of old ($\gtrsim 10$ Gyr), metal-poor clusters typical of galactic haloes, along with a metal-rich population spanning intermediate ages.}
    \label{fig:age-fe}
    \end{figure}

    We explore the stellar population properties of our sample in Figure~\ref{fig:age-fe}. The age–metallicity diagram reveals a densely populated region of old clusters ($\gtrsim 10$ Gyr) that spans a wide metallicity range, from [Fe/H] $\sim -1.7$ to $\sim 0.0$. A curved sequence of points extends from the old, metal-poor regime toward younger ages (down to $\sim 1.5$ Gyr) and higher metallicities. In Appendix~\ref{sec:age-meta-gi}, we show the same diagram colour-coded by the $(g-i)_0$ colour (Figure~\ref{fig:age-fe-g-i}). In that representation, objects with $(g-i)_0 < 1$ trace the full extent of this curved sequence, connecting the old metal-poor and young metal-rich populations. Objects with $(g-i)_0 > 1$ correspond to the dominant old population outside the curved sequence, with metallicities concentrated between [Fe/H] $\sim -1$ and $0$. The age distribution (right marginal panel of Figure~\ref{fig:age-fe}) confirms the predominance of old ages, while the metallicity distribution (top marginal panel) is broad and asymmetric, hinting at the presence of multiple populations. 

\begin{figure}
    \centering
        \includegraphics[width=\linewidth, clip]{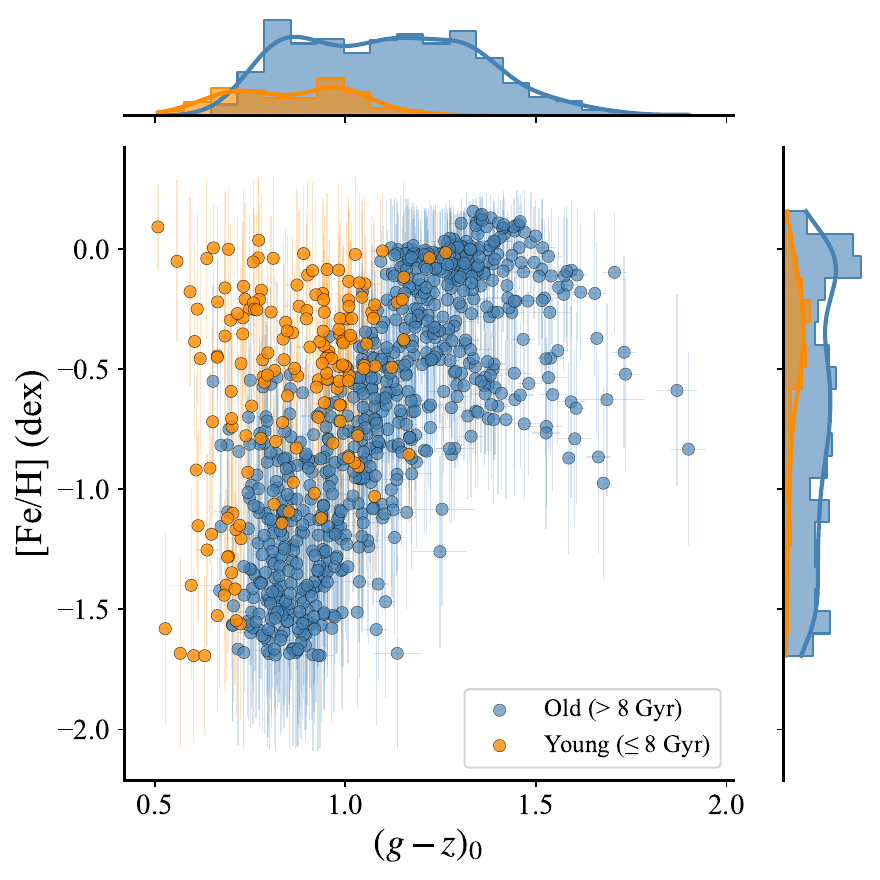} 
        \caption{Metallicity-colour relations for GCs in NGC 5128. [Fe/H] versus $(g-z)_0$ colour. Here, only high-quality fits ($\chi^2_\nu \leq 2.0$) are included. Young ($\leq 8$\,Gyr) and old ($> 8$\,Gyr) clusters are shown as orange and blue symbols, respectively. Colour shows strong correlations with metallicity, confirming their applicability as metallicity indicators. The top and right marginal histograms show the distributions of $(g-z)_0$ colour and [Fe/H] for each subsample. Colours are corrected for extinction. Error bars in [Fe/H] are truncated at 0.4\,dex for clarity.}
    \label{fig:Fevs-colors}
    \end{figure}

    As an additional consistency check, we examine the relationship between our derived metallicities and photometric colours. Figure~\ref{fig:Fevs-colors} shows the correlation between [Fe/H] and $(g-z)_0$ colour, confirming the robustness of our parameter estimates and the effectiveness of our extinction correction. As expected, bluer objects tend to be more metal-poor, while redder objects are more metal-rich. An interesting feature is visible in the diagram: a tail of objects that deviates slightly from the main locus. These are predominantly young ($\lesssim 8$\,Gyr) and metal-rich ([Fe/H] $\gtrsim -0.5$), yet exhibit relatively blue colours (orange points). This apparent contradiction is resolved by the age effect on stellar populations: young ages shift the colours blueward, counteracting the reddening effect of high metallicity. This population is consistent with GCs formed during the major merger that shaped NGC\,5128, as suggested by previous studies \citep{Woodley:2010, Beasley:2008,rej22}. We note, however, that the age-metallicity degeneracy is more severe for intermediate-age, metal-rich stellar population \citep{Worthey:1994}, making the derived parameters for these clusters more uncertain. Therefore, while their position in the colour-metallicity diagram is suggestive of a merger origin, we cannot fully exclude some contribution from degeneracy.

\begin{figure}
    \centering
       \includegraphics[width=\linewidth, clip]{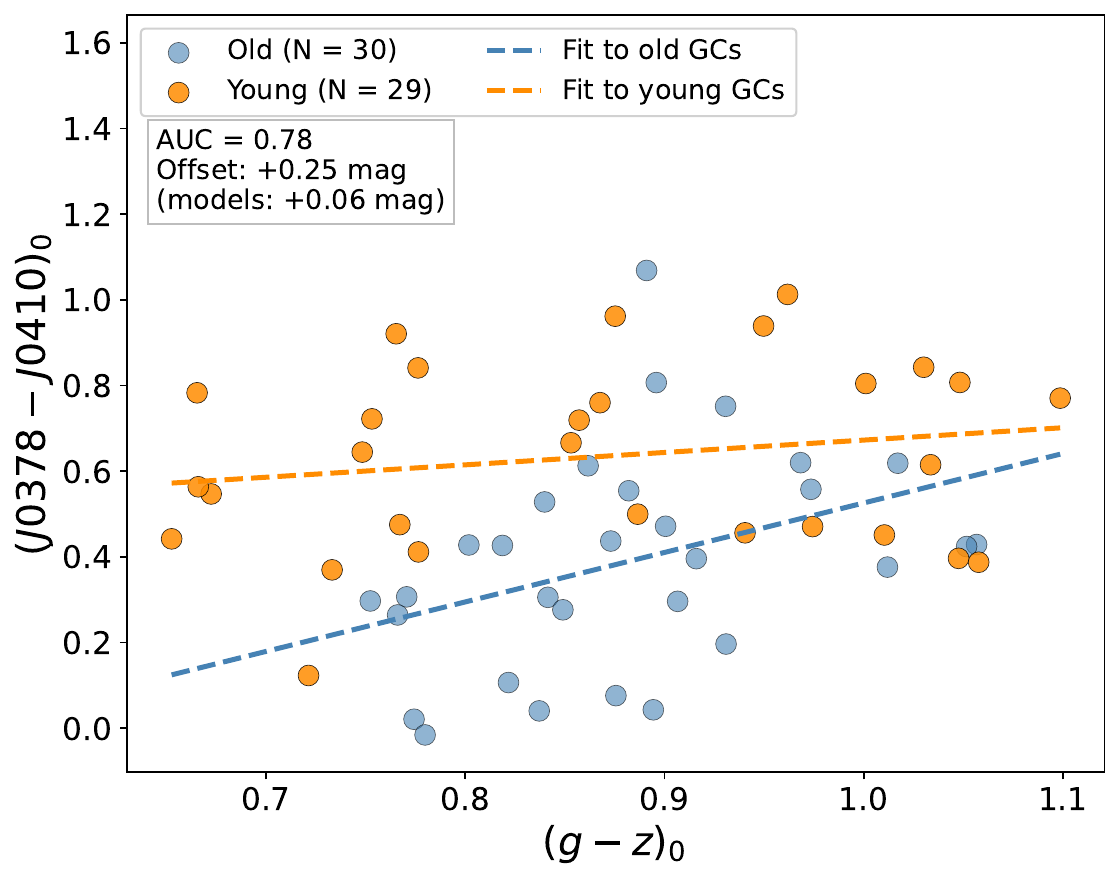} 
        \caption{Narrow-band colour \(J0378-J0410\) as a function of the broad-band colour \((g-z)_0\) for the old (\(> 8\)\,Gyr, blue) and young (\(\le 8\)\,Gyr, orange) GCs with \(S/N > 3\) in both narrow-band filters and \(0.65 \le (g-z)_0 \le 1.10\). The dashed lines are linear fits to each group. At the same \((g-z)_0\), young GCs have redder \(J0378-J0410\) colours than old GCs. The box gives the median offset between the two groups, the offset predicted by the best-fit models, and the AUC, i.e. the probability of correctly distinguishing a young from an old GC with this colour (0.5: no separation; 1: perfect separation).}
    \label{fig:narrow-contri}
    \end{figure}

 However, the narrow-band filters can help to partially break this degeneracy. To test this, we asked whether a narrow-band colour can distinguish young from old GCs that share the same broad-band colour \((g-z)_0\). In our stellar population models, one of the most discriminating colours is \(J0378-J0410\): at fixed \((g-z)_0\), young GCs are predicted to be redder by \(\sim 0.06\,\mathrm{mag}\). The observations show the same trend, as shown in Fig.~\ref{fig:narrow-contri}, where the young GCs are mostly located above the relation defined by the old GCs. Indeed, the 59 GCs with \(S/N > 3\) in both filters separate vertically in the \(J0378-J0410\) vs.\ \((g-z)_0\) plane, with a median offset of \(\sim 0.25\,\mathrm{mag}\) (Mann--Whitney \(p < 0.001\), AUC $= 0.78$).
This observed offset is likely inflated, since the ages were derived from fits that include \(J0378\) and \(J0410\), so we regard the model prediction as the more reliable estimate of the age sensitivity of this colour. In summary, the narrow-band filters carry age information complementary to that of the broad-band colours, consistent with the improved agreement with spectroscopic metallicities when they are included (see Sect.~\ref{sec:comp-lit}). However, the predicted differences are small, and for most GCs they fall below the photometric uncertainties of the blue narrow bands, so that at the current depth this contribution is limited to the brightest clusters.

\subsection{Globular Cluster Subpopulations}
\label{sec:GC-Sub}

To investigate the presence of distinct subpopulations, we applied a Gaussian Mixture Model (GMM) analysis \citep[e.g.,][]{Ashman:1994, Kundu:2001} directly to our measurements of [Fe/H] for the 884 GCs with reliable fits, rather than using colours as proxies for metallicity. We used the \texttt{scikit-learn} implementation\footnote{\url{https://scikit-learn.org/stable/}} and considered models with 2 to 5 components. The number of components was selected using the Bayesian Information Criterion (BIC; \citealp{Schwarz:1978}); the Akaike Information Criterion (AIC; \citealp{Akaike:1974}), the separation between adjacent components (in units of their combined width), and the mean membership probabilities are reported as descriptive metrics. Both criteria balance goodness of fit against model complexity, with lower values indicating a better model. The BIC penalises additional components more strongly and is therefore our primary criterion. The full set of parameters is given in Tables~\ref{tab:gmm_full} and \ref{tab:gmm_old} (Appendix~\ref{sec:gmm_tables}; see also Figs.~\ref{fig:Fe-distr-gmm-full} and \ref{fig:Fe-distr-gmm-old}).

\begin{figure*}
    \centering
    \includegraphics[width=\textwidth]{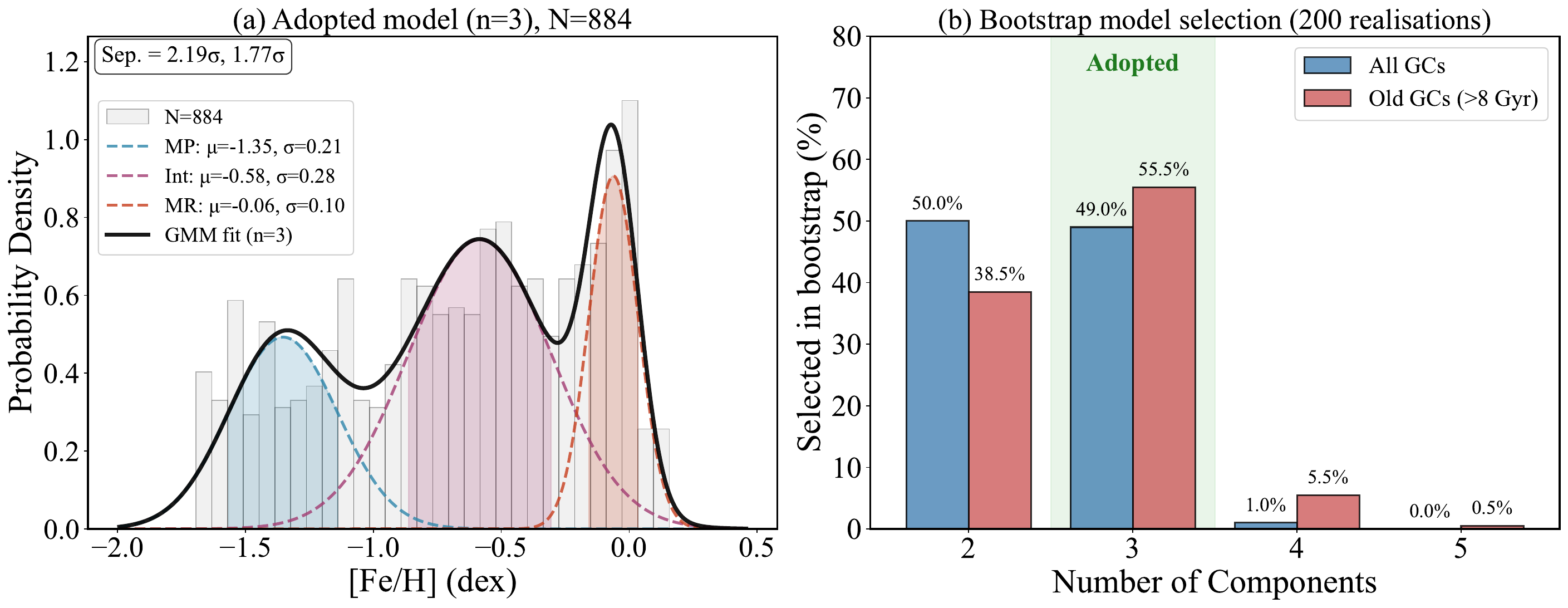}
    \caption{Adopted three-component GMM. \textit{Left:} metallicity distribution of the 884 GCs with reliable fits (histogram), with the MP, Int, and MR components (dashed curves) and the total model (solid curve); the shaded areas mark $\pm1\sigma$ around the mean of each component. \textit{Right:} percentage of the 200 bootstrap realisations (resampling the GCs and perturbing their metallicities according to their uncertainties) in which each number of components is selected by the BIC, for the full sample (blue) and for the GCs older than 8\,Gyr (red). For the full sample, two and three components are selected with similar frequencies (50.0\% and 49.0\%), whereas for the old GCs three components are preferred (55.5\%). The BIC and AIC curves for both samples are shown in Figs.~\ref{fig:Fe-distr-gmm-full} and \ref{fig:Fe-distr-gmm-old}.}
    \label{fig:gmm_adopted}
\end{figure*}

\paragraph{Tests on the full sample.} For the 884 GCs, the minimum BIC occurs for four components, with $\Delta\mathrm{BIC} = 7.2$ with respect to the three-component model (Bayes factor of 36; \citealt{Kass:1995}). To test the stability of the model selection against the [Fe/H] uncertainties, we implemented a bootstrap resampling with 200 realisations in which the GCs were resampled with replacement and each metallicity was perturbed according to its uncertainty. Two components are selected in 50.0\% of the realisations, three components in 49.0\%, and four or more in only 1.0\% (right panel of Fig.~\ref{fig:gmm_adopted}). Since the observed metallicities already include measurement noise, this test is conservative and tends to favour fewer components. The four- and five-component solutions are not robust against the [Fe/H] uncertainties, whereas the choice between two and three components is marginal.

\paragraph{Tests on the old subsample.} Restricting the analysis to the 720 GCs older than 8\,Gyr, the BIC decisively favours three components over two ($\Delta\mathrm{BIC} = 123$) and provides positive evidence over four ($\Delta\mathrm{BIC} = 2.9$, Bayes factor of 4.2). In the bootstrap resampling, three components are selected in 55.5\% of the realisations, two in 38.5\%, and four or more in 6.0\%. The additional components in the full sample are therefore associated with the younger GC population, consistent with the two-dimensional GMM in [Fe/H] and age (Appendix~\ref{sec:2D-GMM}), which isolates a young component with a mean age of $\sim$3.6\,Gyr.

\paragraph{Adopted model.} Based on these tests, we adopt the three-component decomposition as our working hypothesis, while noting that in the full sample the difference between the two- and three-component models is only marginal. Fitted to the 884 GCs (Fig.~\ref{fig:gmm_adopted}), it yields a metal-poor population (MP: $\mu = -1.353$, $\sigma = 0.213$\,dex, $f = 26.3\%$, $N = 240$), an intermediate population (Int: $\mu = -0.584$, $\sigma = 0.278$\,dex, $f = 51.9\%$, $N = 435$), and a metal-rich population (MR: $\mu = -0.062$, $\sigma = 0.096$\,dex, $f = 21.8\%$, $N = 209$), with separations of $2.19\sigma$ (MP--Int) and $1.77\sigma$ (Int--MR).
The fit to the old sample yields similar components as shown in Table~\ref{tab:gmm_old}. The GMM components are statistical modes of the metallicity distribution. The Int--MR separation is below $2\sigma$, so these two populations overlap significantly. In addition, the metal-rich component is the most sensitive to modelling choices (Sect.~\ref{sec:model_dependence}), and its old members are affected by a systematic overestimation of their metallicities (Sect.~\ref{sec:comp-lit}), so its properties should be interpreted with caution.

    \subsection{Metallicity gradients}
    \label{sec:gradi-Sub}
    
\begin{figure*}
    \centering
    \begin{minipage}{0.48\textwidth}
    \centering
    \includegraphics[width=\textwidth]{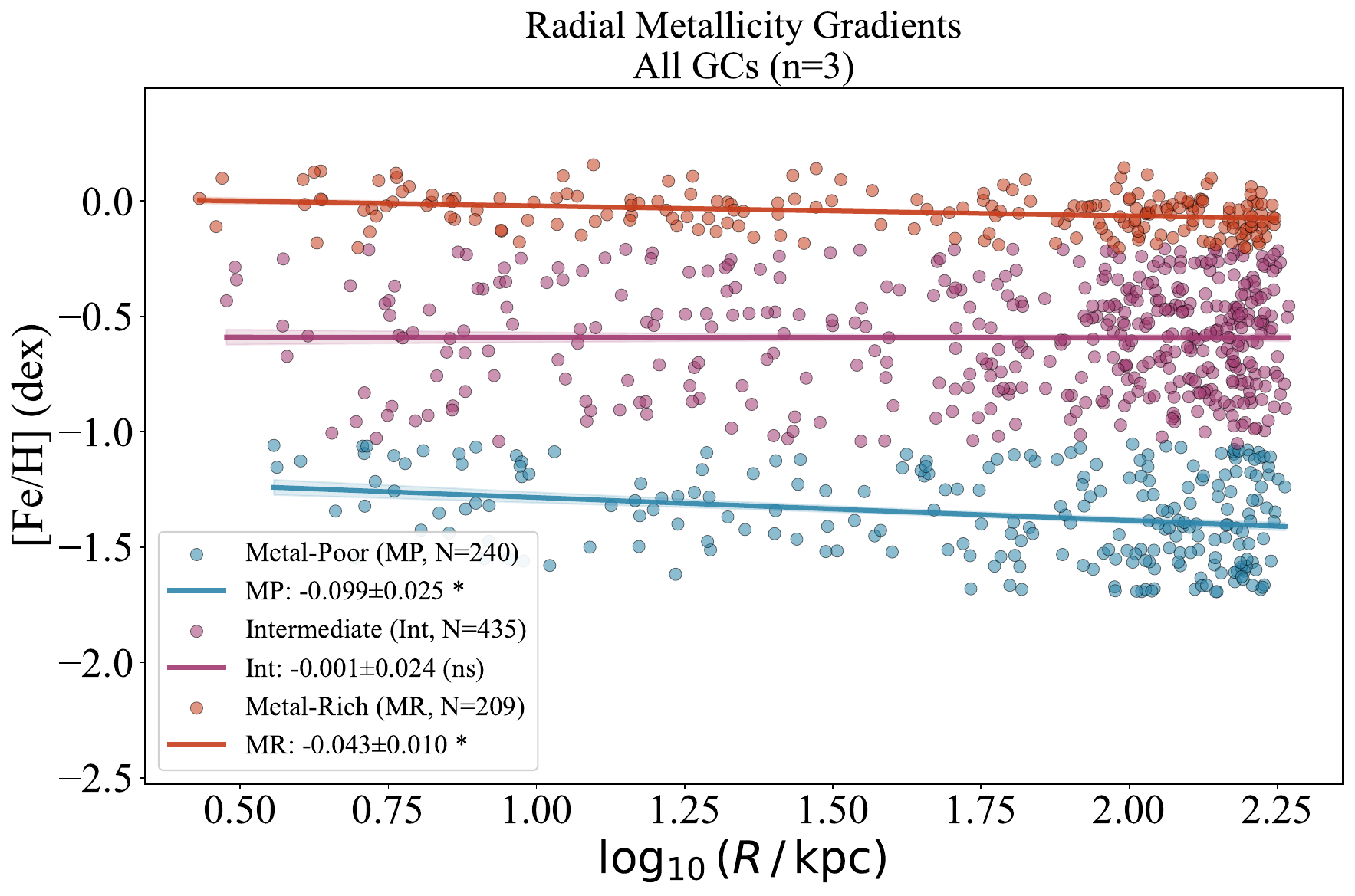}
    \end{minipage}
    \hfill
    \begin{minipage}{0.48\textwidth}
    \centering
    \includegraphics[width=\textwidth]{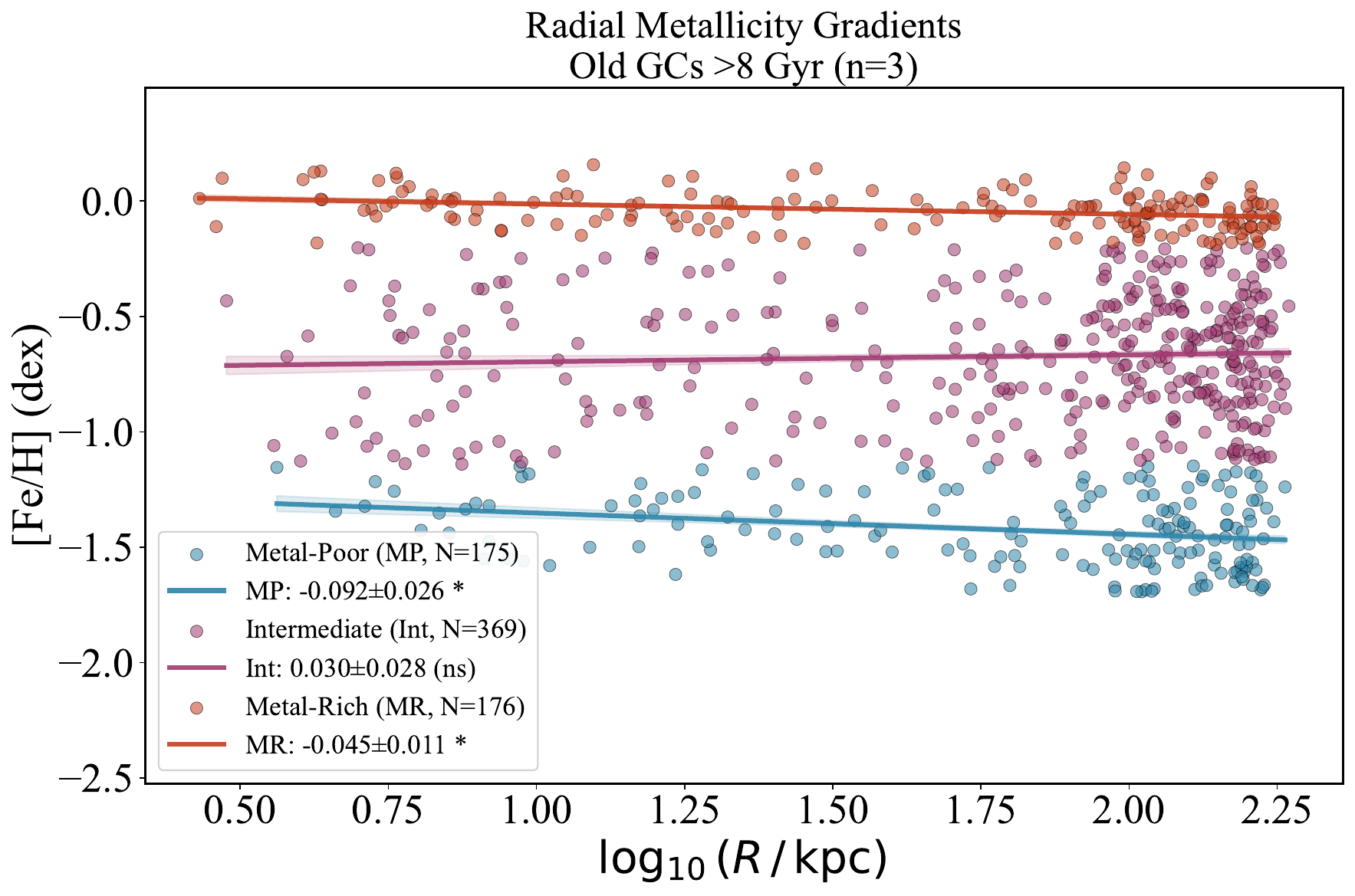}
    \end{minipage}
        \caption{Radial metallicity gradients for the three GC subpopulations. \textit{Left:} Full sample (884 GCs) classified with the adopted $n=3$ GMM. \textit{Right:} Old GC subsample ($>8$ Gyr, 720 GCs),  classified with a three-component GMM fitted to this subsample (Table~\ref{tab:gmm_old}). In both panels, points are colour-coded by population (MP: blue, Int: purple, MR: red), and solid lines represent the best linear fits, with shaded $1\sigma$ confidence bands. The slopes and their significance are given in the legends. The MP population shows significant negative gradients in both samples. The MR population also shows a negative gradient, but its interpretation is limited due to systematic uncertainties (Section~\ref{sec:comp-lit}). The Int population remains flat in both samples  in our fiducial configuration, although this result depends on the stellar population library (Sect.~\ref{sec:model_dependence}).}
    \label{fig:gradi-sub-combined}
    \end{figure*}

    \paragraph{Method.} We perform the analysis of the metallicity radial gradients for NGC\,5128, using the three subpopulations identified by our GMM: metal-poor (MP), intermediate (Int), and metal-rich (MR). For each population, we fit a linear relation between [Fe/H] and $\log_{10}(R/\mathrm{kpc})$ over the full projected radial range covered by our sample (2.7 to 186\,kpc). The results for the 884 GCs and the old GC subsample ($>8$\,Gyr, $720$) are shown in Figure~\ref{fig:gradi-sub-combined} and summarised in Table~\ref{tab:gradients_combined}.

   As in Sect.~\ref{sec:Global}, the slopes are derived using unweighted least squares. This choice is particularly important for the subpopulations, because the [Fe/H] uncertainties correlate strongly with metallicity in the Int and MR populations (Spearman $\rho$ between $-0.5$ and $-0.9$) and exceed the observed scatter around the fits (the fitted intrinsic scatter is consistent with zero). Weighting would therefore bias the slopes toward the most metal-rich GCs. To test the robustness of the slope uncertainties, we performed a jackknife and a bootstrap resampling with replacement of the GCs in each population (2000 realisations, with fixed population membership). Both agree with the formal uncertainties within around 10\% (Table~\ref{tab:gradients_combined}). We also performed a bootstrap of 300 realisations in which the GMM (as described above) is refitted in each realisation, thereby also propagating the uncertainties in the population membership. The MP and MR slopes are negative in all realisations, while the Int slope is consistent with zero within $\sim$1$\sigma$ (Appendix~\ref{sec:boot_slopes}).

   \paragraph{Gradients of the three populations.} For the complete sample, the MP population exhibits a significant negative gradient ($-0.099\pm0.025$\,dex\,dex$^{-1}$, $p<0.001$), suggesting a centrally concentrated ancient halo component. The MR population also shows a significant negative gradient ($-0.043\pm0.010$\,dex\,dex$^{-1}$, $p<0.001$), consistent with formation through in-situ processes in the central potential of NGC\,5128. In contrast, the Int population displays a flat profile ($-0.001\pm0.024$\,dex\,dex$^{-1}$, $p=0.956$),  suggesting that these clusters, which constitute the dominant fraction of the system ($f=51.9\%$, $N=435$), are radially well mixed throughout the halo, as expected if they were redistributed by accretion and merger events (although this result depends on the stellar population library; see below). 
    
 \paragraph{Old GCs.} To verify that these trends are not driven by the young GC population associated with the recent major merger of NGC\,5128, we repeat the analysis restricting the sample to old GCs ($>8$\,Gyr, $N=720$). The results are fully consistent with those obtained for the complete sample: MP: $-0.092\pm0.026$\,dex\,dex$^{-1}$ ($p<0.001$); Int: $+0.030\pm0.028$\,dex\,dex$^{-1}$ ($p=0.279$); MR: $-0.045\pm0.011$\,dex\,dex$^{-1}$ ($p<0.001$). The flat gradient of the Int population is therefore not an artefact of including young merger-related clusters.

    \paragraph{Excluding the old MR GCs.} To assess the robustness of these gradients considering the old MR GCs, we repeated the GMM analysis excluding only old MR candidates (age $>8$~Gyr and $\mathrm{[Fe/H]}\ge-0.2$). This removes 176 objects, leaving 708 clusters. For the three-component solution on this restricted sample, the MP component remains well defined ($\mu=-1.507\pm0.119$, $f=16.7\%$) and retains a significantly negative gradient ($-0.057\pm0.023$, $p=0.012$). The remaining GCs are described by two additional components that could be dominated by the Int population from the previous analysis, at intermediate metallicities ($\mu=-0.973\pm0.261$ and $\mu=-0.426\pm0.199$), with the former showing a positive gradient ($+0.073\pm0.023$, $p=0.002$) and the latter a flat gradient ($-0.013\pm0.020$, $p=0.505$). A two-component model on the same restricted sample yields a metal-poor gradient of $-0.097\pm0.026$ ($p=0.0003$) and an intermediate-metallicity gradient of $-0.018\pm0.024$ ($p=0.471$). The MP population thus shows a robust negative gradient, while the intermediate-metallicity range appears inhomogeneous and may host more than one substructure.
    
    \begin{table*}
\centering
\caption{Radial metallicity gradients for the three GC subpopulations.}
\label{tab:gradients_combined}
\begin{tabular}{llcccccc}
\hline
Sample & Population & Slope $\pm$ err & $\sigma_{\rm jack}$ &  Bootstrap (68\%) &  $P(<0)$ & $p$-value & $N$ \\
\hline
Full sample & MP  & $-0.099 \pm 0.025$ & 0.024 & $[-0.123, -0.076]$ & 1.00 & 0.0001 & 240 \\
            & Int & $-0.001 \pm 0.024$ & 0.025 & $[-0.026, +0.025]$ & 0.46 & 0.9556 & 435 \\
            & MR  & $-0.043 \pm 0.010$ & 0.011 & $[-0.054, -0.033]$ & 1.00 & $<$0.0001 & 209 \\
\hline
Old GCs ($>8$\,Gyr) & MP  & $-0.092 \pm 0.026$ & 0.024 & $[-0.114, -0.068]$ & 1.00 & 0.0005 & 175 \\
                    & Int & $+0.030 \pm 0.028$ & 0.031 & $[+0.001, +0.061]$ & 0.25 & 0.2791 & 369 \\
                    & MR  & $-0.045 \pm 0.011$ & 0.011 & $[-0.055, -0.034]$ & 1.00 & $<$0.0001 & 176 \\
\hline
\end{tabular}
\tablefoot{Gradients for the full sample (884 GCs) and for the old GC subsample (720 GCs, ages $>8$\,Gyr). Slopes are in units of dex\,dex$^{-1}$. $\sigma_{\rm jack}$: jackknife uncertainty; Bootstrap: 68\% interval from the 2000 bootstrap realisations with fixed membership; $P(<0)$: fraction of negative slopes in 300 bootstrap realisations in which the GMM is re-fitted.}
\end{table*}

\paragraph{Dependence on the modelling choices.} To test whether the gradients depend on the modelling choices (see Sect.~\ref{sec:model_dependence}), we computed them using the same GC sample and the same population membership, replacing only the metallicities with those of each alternative configuration (Table~\ref{tab:grad_models}). The global gradient is negative in all cases ($-0.110 \pm 0.035$, $-0.199 \pm 0.031$, and $-0.090 \pm 0.032$\,dex\,dex$^{-1}$ for the fiducial configuration, BC03, and the bursty SFH, respectively). The MP and MR gradients also remain negative. In contrast, the flat gradient of the Int population is recovered with the bursty SFH but not with BC03, which yields $-0.159 \pm 0.032$\,dex\,dex$^{-1}$. With BC03, all the gradients become steeper, because the BC03 metallicities differ from the fiducial ones by an amount that increases towards the centre (median offset of $+0.17$\,dex within 50\,kpc and $+0.04$\,dex beyond 50\,kpc, corresponding to a radial slope of the offset of $-0.09 \pm 0.02$\,dex\,dex$^{-1}$), which also introduces a negative gradient for the Int population. The negative gradients are therefore robust against the modelling choices, while the flatness of the Int gradient depends on the stellar population library.

\begin{table*}
\centering
\caption{Radial metallicity gradients (dex\,dex$^{-1}$) for different modelling choices.}
\label{tab:grad_models}
\begin{tabular}{lcccc}
\hline
Configuration & MP & Int & MR & All \\
\hline
Fiducial (XSL) & $-0.099 \pm 0.024$ & $-0.001 \pm 0.025$ & $-0.043 \pm 0.010$ & $-0.110 \pm 0.035$ \\
BC03           & $-0.236 \pm 0.061$ & $-0.159 \pm 0.032$ & $-0.080 \pm 0.021$ & $-0.199 \pm 0.031$ \\
Bursty SFH     & $-0.127 \pm 0.060$ & $+0.002 \pm 0.036$ & $-0.065 \pm 0.020$ & $-0.090 \pm 0.032$ \\
\hline
\end{tabular}
\tablefoot{Gradients computed for the same 884 GCs and the same population membership, changing only the metallicities. Uncertainties from bootstrap resampling.}
\end{table*}

\begin{figure*}
    \centering
    \includegraphics[width=\textwidth]{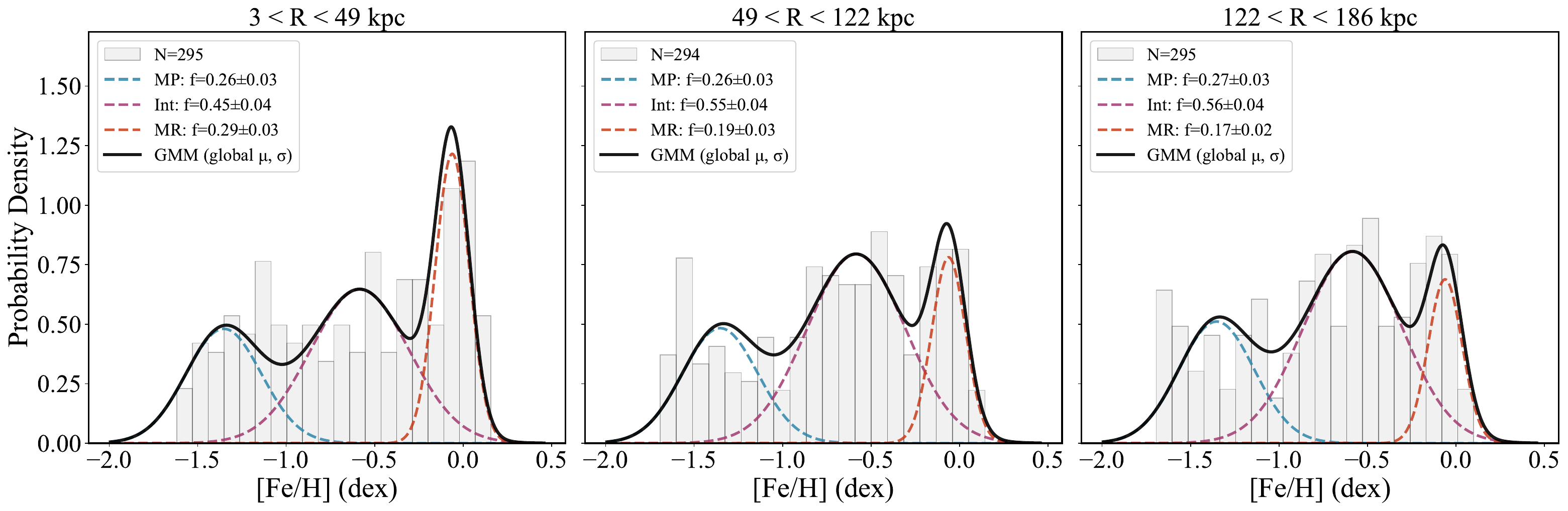}
    \caption{Metallicity distribution of the 884 GCs in three radial bins containing equal numbers of clusters. The dashed curves show the MP, Int, and MR components, with means and dispersions fixed to those of the global three-component model and fractions $f$ fitted in each bin (uncertainties from bootstrap resampling); the solid curve shows their sum.}
    \label{fig:mdf_radial}
\end{figure*}

\paragraph{Metallicity distribution in radial bins.} We explore whether the metallicity distribution changes with radius by splitting the 884 GCs into three radial bins with equal numbers of GCs (Fig.~\ref{fig:mdf_radial}). The BIC favours at least three components in all bins, so the three subpopulations are present at all radii. When we fit the fraction of each component in each bin, with means and dispersions fixed to those of the global model, the MR fraction decreases outwards (from 0.29 to 0.17), the Int fraction increases (from 0.45 to 0.56), and the MP fraction remains constant ($\approx 0.26$). In addition, the mean metallicities of the MP and MR GCs are lower in the outer bins, whereas that of the Int GCs is constant. The negative global gradient therefore has two origins: the MP and MR GCs are more metal-poor in the outer bins, and the fraction of MR GCs decreases with radius. The latter trend is found with all the modelling choices of Sect.~\ref{sec:model_dependence}. We note that these fractions assume that, within each bin, the completeness is the same at all metallicities (Sect.~\ref{sec:completeness}).

\subsection{Spatial distributions of the subpopulations}
\label{sec:spatial}

\begin{figure*}
    \centering
    \includegraphics[width=\textwidth]{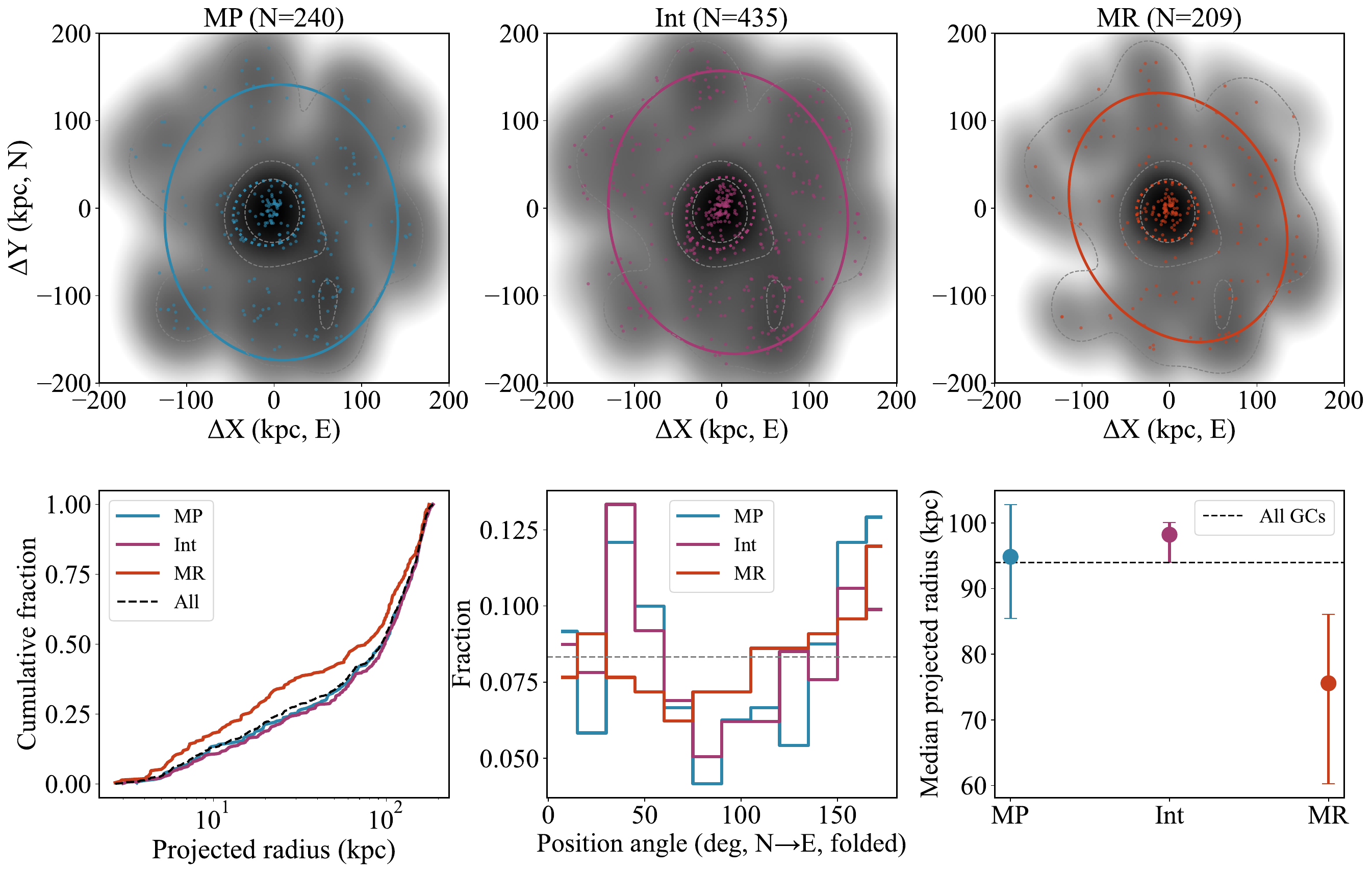}
    \caption{Spatial distribution of the three populations found by GMM. \textit{Top:} smoothed density maps of the MP, Int, and MR populations (greyscale and points), with ellipses estimated from the second moments of their projected positions; X and Y increase towards the east and the north, respectively. The dashed contours represent the full sample (884 GCs). \textit{Bottom left:} cumulative radial distributions. \textit{Bottom centre:} distribution of position angles of the GCs (east of north, folded to 0--180$^\circ$). The dashed line marks a uniform distribution. \textit{Bottom right:} median projected radius of each population with its 68\% bootstrap interval. The dashed line represents the median of the full sample.}
    \label{fig:spatial}
\end{figure*}

We compare the spatial distribution of the three populations in Fig.~\ref{fig:spatial}. Although the completeness and spatial coverage are not uniform, within each radial bin the completeness does not depend on colour (see Sect.~\ref{sec:completeness}), so they affect the three populations in the same way; we therefore compare their relative distributions rather than their absolute density profiles. The MR GCs are spatially more concentrated than the other two populations. Their median projected radius is $76^{+10}_{-15}$\,kpc, compared with $95^{+8}_{-9}$ and $98^{+2}_{-4}$\,kpc for the MP and Int GCs, and a quarter of the MR GCs lie within 16\,kpc, whereas the corresponding radius is $\sim$30\,kpc for the MP and Int GCs. Kolmogorov--Smirnov and Anderson--Darling tests confirm that the radial distribution of the MR GCs differs from that of the Int population ($p \lesssim 0.01$) and from that of the MP population ($p \lesssim 0.05$), whereas the MP and Int GCs have indistinguishable radial distributions ($p > 0.25$).

The results are not driven by the young GCs. When we repeat the analysis using only GCs older than 8\,Gyr, the median radius of the MR GCs is 72\,kpc, compared with 101\,kpc for the MP and Int GCs ($p \le 0.01$). The Int population is therefore as extended as the MP population and more extended than the MR population. This is consistent with the flat metallicity gradient of the Int population in our fiducial configuration and with the decrease in the MR fraction with radius.

In contrast, we do not find significant evidence  for azimuthal segregation between the populations. The second moments of the projected positions yield similar axis ratios, $b/a = 0.79$--$0.85$, and position angles for the three subpopulations within their uncertainties. The same elongation is also present in the full sample, suggesting that it reflects the spatial coverage of the T80S/DECam fields. The distribution of position angles does not differ between populations (Kolmogorov--Smirnov $p > 0.1$). Since these position angles are folded into the 0--180$^\circ$ range, they trace the elongation but not a possible lopsidedness; we therefore also compared the number of GCs in the south-western (PA\,=\,135$^\circ$--315$^\circ$) and north-eastern halves. The final sample is slightly lopsided, with 54\% of the GCs in the south-western half, compared with 51\% in the initial sample, which likely reflects the differing completeness of the T80S fields (see Sect.~\ref{sec:completeness}). Relative to the coverage of the initial sample, the MR and Int GCs show no significant asymmetry (53\% and 52\% in the south-western half; binomial $p=0.73$ and $p=0.67$), and the mild south-western excess of the MP GCs (59\%, $p=0.03$) is not significant when compared with the other two populations (Fisher exact test, $p=0.11$). We note that the classification into populations relies on photometric metallicities. These results therefore inherit the uncertainties discussed in Sect.~\ref{sec:model_dependence}, in particular the overestimation of metallicities at the metal-rich end.

    \section{Discussion} 
    \label{sec:Dis}
    
    In this section, we present an interpretation of our CIGALE results aimed at reconstructing the assembly history of NGC\,5128 through its GCS. By analysing the metallicity distributions, radial gradients, and age structure of the GC populations, we seek to connect the properties of these clusters with the galaxy's broader evolutionary history and to place our results in the context of earlier work.
    
    \subsection{The presence of intermediate-age GCs}
    
    Young massive clusters (YMCs) are commonly found in major starbursts, particularly in galaxies that have experienced recent mergers in the Local Universe \citep{li22,he22}, as well as at larger redshift \citep{cal19,lin23}. Despite their younger ages and typically higher metallicities compared to classical GCs, theoretical works support the idea that YMCs represent the early evolutionary stages of GC populations \citep{rei22,rod23,sha25}. This aligns with observations of intermediate-age GCs in nearby galaxies that have experienced a gas-rich merger over the past Gyrs \citep{tra14,ses18,esc22}.
    
    Starburst activity is not necessarily restricted to the merger remnant itself, but may begin in the accreted satellite well before the final coalescence. A clear example is the starburst in M82, a satellite of M81, whose star formation rate has increased dramatically over the last $\sim 500$\,Myr as a consequence of its interaction with M81 \citep{dem08,vel24}, leading to the formation of YMCs \citep[e.g.][]{lev24}. Therefore, merger-induced star formation is likely not an instantaneous event associated only with the final coalescence, but rather an extended process that can enrich the satellite with new stellar populations over Gyr timescales. The gradual tidal disruption of the satellite galaxy over successive pericentric passages leads to the dispersal of its stellar population throughout the halo of the host galaxy \citep[e.g.][]{bul05,amo17,ril25}. This scenario offers a natural explanation for the intermediate‑age, relatively metal‑rich globular clusters detected in the halo of NGC\,5128, as they may have formed in a gas‑rich satellite that experienced a merger‑induced starburst before being accreted.
   
    This is consistent with the presence of a significant contribution of stars with intermediate ages in the stellar halo of NGC\,5128: from the study of long-period variables at galactocentric distances ranging $\sim 10-20$\,kpc, \citet{agh24} dated the increase of the star formation rate at $\sim$4 and $\sim 6$\,Gyr ago. Similar results were found by \citet{rej11} and \citet{rej22} from several HST fields, where the presence of asymptotic giant branch stars trace a 2--4\,Gyr old population within $\sim$30\,kpc. 
    These ages are also in agreement with the major-merger scenario of \citet{wan20}, in which the interaction started $\sim$6\,Gyr ago, the first passage took place $\sim$5\,Gyr ago, and the coalescence of the two progenitors was completed $\sim$2\,Gyr ago. 
   The detection of tidal streams and stellar substructures out to galactocentric distances of several tens of kpc \citep{Crn:2016} also support this scenario. The large telescope time requirements for stellar population synthesis studies have limited the spectroscopic confirmation of intermediate-age GCs to within $\sim 10$\,kpc \citep[e.g.][]{Woodley:2010}. However, a small fraction of GCs has been kinematically associated with more distant stellar streams \citep{hug23}, spanning a spatial distribution similar to that of our intermediate-age GCs.
  
  The origin of these intermediate-age GCs might have taken place in a different merging episode than the prominent gas and dust structures in the centre of the galaxy, which have been dated on timescales of a few hundred Myr \citep{str10,nef15}. This could also be connected with the presence of stellar populations with ages below 1\,Gyr in the stellar halo \citep[e.g.][]{agh24}, as well as in tidal streams \citep{pen02}. However, it cannot be ruled out that all the features listed in this section are the product of a single merger episode, and that the younger dynamical age of the disc obeys to gas that is still falling back \citep{wan20}, a process that can last up to few Gyr.

    \subsection{Implications of metallicity gradients}
    
    Colour gradients have been reported in the GCS of several massive ETGs, with both blue and red samples getting bluer towards larger galactocentric distances \citep{Forbes:2011,pen12,cas17,wu22}, as a consequence of the formation massive ETGs in two phases, with the second one ruled by the accretion of stars and GCs from low-mass satellite galaxies. This interpretation is also supported by the analysis of the intracluster GC properties \citep{Chies-Santos:2022} from deep photometric data, that suggest an appreciable contribution of GC accreted from dwarf galaxies at large radii \citep{klu25,dab26}.
    
    Although spectroscopical studies differ in their conclusions, metallicity gradients are found in 12 ETGs out to more than 10 $R_{\rm eff}$ \citep{pas15}, as well as variations in the $\alpha$-enrichment of GCs at different galactocentric distances \citep{ko22,vil20}. In this sense, \citet{ko22} conclude that the outskirts of GCSs are accreted from low-mass satellites, while more massive progenitors, quenched at high redshift, contribute mainly to the inner regions of GCSs. This might be the case of the metal-poor population of NGC\,5128, that presents a negative metallicity gradient.

    The Int population exhibits a flat radial gradient, which contrasts with the negative gradient observed for our own MR population and with the negative gradients commonly found for red (metal-rich) GCs in massive elliptical galaxies \citep{for18}. 
    
    Flat metallicity gradients for metal-rich GCs have been reported in some galaxies with multiple subpopulations \citep{esc22}, and similarly flat colour gradients for red GCs have been seen in other merger remnants \citep{ses16}. These examples suggest that processes associated with major mergers can redistribute metal-rich populations throughout the halo and flattened any pre-existing metallicity gradient of the {\it in-situ} population. This is consistent with the proposed accretion origin for the intermediate-age (i.e., younger than 8\,Gyr) GCs in NGC\,5128.

\subsection{The progenitor of the late merger}

     Estimating the mass of the satellite galaxy involved in the merger experienced by NGC\,5128 around 2--3~Gyr ago is difficult on the basis of its intermediate--age GC population alone. Since the original gas content and the subsequent star formation are intrinsically linked, both would need to be constrained before drawing firm conclusions. If we assume that a single merger is responsible for all the features discussed in this section, the gas and dust in the disc of NGC\,5128 might provide some clues about the $M_\star$ of the progenitor that merged with the galaxy around 2\,Gyr ago. \citet{par12} calculated a total dust mass of $\approx1.6 \times 10^7\,M_\odot$ and a total gas mass of $\approx4 \times 10^9\,M_\odot$. In the Local Universe, the decreasing fraction of total gas mass to $M_\star$ \citep{cat18} leads to a wide mass range, from several $10^9\,M_\odot$ to $\approx 10^{11}\,M_\odot$. Besides, we are aware that these values are lower limits, since it is expected that part of the accreted gas has been consumed by star formation or removed in the past Gyr. The dust mass can constrain this $M_\star$ range: the scaling relations from \citet{cor12} for galaxies with a normal content of ${\rm H_I}$ leads to $M_\star$ ranging from $3\times 10^9$ to $10^{10}\,M_\odot$, and the large gas-to-dust ratio suggest metallicity enriched gas \citep{rem14}, that favours the upper mass limit. In this sense, \citet{dso18} estimate that the most massive contributor to the stellar halo of NGC\,5128 presented $M_\star \approx 10^{10}\,M_{\odot}$, while they calculate the total accreted mass in $\approx 4\times 10^{10}\,M_\odot$ . 
   The two-dimensional GMM analysis at Appendix~\ref{sec:2D-GMM} leads to an intermediate-age component (Comp\,4 in Fig.\,\ref{fig:2D-Gmm} and Table\,\ref{tab:gmm2d_both}) with 85 members and ${\rm [Fe/H]}$ spanning a wide range, with the bulk of members enclosed between -0.7 and -0.1\,dex. Although the scatter of this component is particularly large, it is consistent with the $M_\star$–stellar metallicity relations at low-redshift for galaxies in the $M_\star$ regime $10^{9.5}-10^{10}\,M_{\odot}$ \citep[e.g.][]{ma16}.
   In comparison with other nearby galaxies, the M\,81 group offers a present-day analogue of the merging scenario experienced by NGC\,5128 a few Gyrs ago. In this system, the spiral galaxy M\,81 is accreting M\,82 ($M_\star \approx 2.8\times10^{10}$\,M$_\odot$) and the lower-mass NGC\,3077, which will add $\sim$$3\times10^{10}$\,M$_\odot$ of metal-rich material to its stellar halo \citep{sme20}, becoming one of the most massive stellar haloes in the vicinity of the Local Group. The recent interaction with M\,81 triggered a stellar burst in the disc of M\,82 that lead to the origin of more than a thousand star clusters \citep{lim13}, with more than a hundred of them presenting ages from 0.1 to 1\,Gyr, and $M_\star>10^5\,M_\odot$ (see their Fig.\,14). Since M\,82 is expected to merge with M\,81 within $\sim$2\,Gyr \citep{sme20}, its surviving massive clusters will be redistributed to the halo of the resulting galaxy with ages of a few Gyr, as seems to be the case for the intermediate-age GCs of NGC\,5128. Another striking example of a merger remnant with a large population of intermediate-age GCs is NGC\,1316, which has experienced several starbursts in the past Gyr, as a consequence of at least one merger with a gas-rich spiral of $M_\star\approx 1-6\times 10^{10}\,M_\odot$ and similar gas content than that assumed for the progenitor of the merger in NGC\,5128 \citep{lan10,ser19}. The photometric studies of the GCS conclude that the population of intermediate-age and metal-rich GCs has around 200 members \citep{gou12,ses16}.

  Hence, the analysis of the stellar halo, masses of the gas and dust, and the population of intermediate-age GCs are consistent with a merger that occurred 2\,Gyr ago, involving a gas rich galaxy with $M_\star \approx 10^{10}\,M_\odot$.

\subsection{Connection with stellar streams}
\label{sec:streams}

As an exploratory step toward linking the GC populations with specific accretion events, we searched for coincidences between our 884 GCs with high-quality metallicity measurements and the six prominent substructures reported by the Panoramic Imaging Survey of Centaurus and Sculptor \citep[PISCeS;][]{Crn:2016,Crn:2019}, whose wide-field stellar maps reveal a wealth of tidal streams and shells in the halo of NGC\,5128. Using a projected radius of 10\,kpc, we found 25 associated GCs ($\sim$3\% of the sample), 13 of them along the Dw3 stream. The results are shown in Table~\ref{tab:all_substructures}. Most of them (21 of the 25) have ages $\ge 8$\,Gyr. The remaining four (three along the Dw3 stream with ages of 6--8\,Gyr, and one near Shell~2 with an age of $\sim$3.7\,Gyr) are younger, although their ages are subject to the uncertainties discussed in Sect.~\ref{sec:comp-lit}.

The 13 GCs found in the Dw3 stream have a mean metallicity of $\langle{\rm [Fe/H]}\rangle = -0.73\pm0.55$\,dex, which broadly agrees with the metallicities previously estimated along the stream ($-0.86$ to $-0.61$\,dex; \citealt{Crn:2019}, Table~5), and 54\% of them belong to the Int population. Such a connection between the stellar populations of the stream and their associated GCs is also found in hydrodynamical simulations \citep{hughes19,kru19}. The four GCs along the Second Stream are metal-poor ($\langle{\rm [Fe/H]}\rangle = -1.22$\,dex), whereas the eight GCs near Shell~2 span a wide range of metallicities.

To compare the stream-associated GCs with those in the relaxed halo, we selected the objects farther than 10\,kpc from any substructure, within the same range of projected radii. As shown in Table~\ref{tab:all_substructures}, the GCs associated with those streams are indistinguishable from the halo GCs in metallicity, showing a Kolmogorov--Smirnov $p = 0.63$ for all substructures and $p = 0.99$ for Dw3, ages ($p \ge 0.4$) and population fractions, e.g.\ an Int fraction of $0.54^{+0.16}_{-0.17}$ for Dw3, compared with $0.51 \pm 0.08$ for the halo GCs at similar radii. However, the small numbers only allow us to exclude large differences. The 10\,kpc aperture could include halo interlopers, and the photometric uncertainties (${\rm MAE}\sim0.28$\,dex) limit the precision of individual comparisons. We also note that \citet{Crn:2019} found the stars in the tails of Dw3 to be more metal-poor than the surrounding halo field stars, suggesting that satellites of similar luminosity did not dominate the build-up of the outer stellar halo of NGC\,5128.

A similar connection between presumably accreted GCs and tidal streams has also been found in early-type merger remnants such as NGC\,3640 \citep{enn24}, and in spirals that experienced minor mergers \citep{foster14,alabi20}. This supports the scenario of a two-phase build-up of the GC system. We note, however, that the accretion of a satellite can disperse its GCs over extended and complex structures. As a result, the GCs that currently follow the spatial and kinematic distributions of the debris of their parent galaxies are only a fraction of the accreted population \citep[e.g.,][]{qian22}.

\begin{table}
\centering
\footnotesize
\setlength{\tabcolsep}{2pt}
\caption{Globular clusters associated with the halo substructures of
NGC\,5128, and comparison with the relaxed halo.}
\label{tab:all_substructures}
\begin{tabular}{lccccc}
\hline
Region & $N_{\rm GC}$ & [Fe/H]$_{\rm lit}$ & [Fe/H]$_{\rm GC}$ & Age (Gyr) & $f_{\rm Int}$ \\
\hline
Dw3 core & 1 & $-0.61\pm0.01$ & $-0.95$ & $8.24$ & 1.00 \\
Dw3 North & 3 & $-0.80\pm0.01$ & $-0.37\pm0.18$ & $8.01\pm1.95$ & 0.67 \\
Dw3 South & 2 & $-0.86\pm0.01$ & $-0.61\pm0.33$ & $9.05\pm2.36$ & 1.00 \\
Dw3 SE & 4 & --- & $-1.11\pm0.41$ & $9.63\pm1.03$ & 0.50 \\
Dw3 NW & 3 & --- & $-0.60\pm0.95$ & $10.15\pm1.67$ & 0.00 \\
Second stream & 4 & --- & $-1.22\pm0.74$ & $10.66\pm0.28$ & 0.00 \\
Shell 2 & 8 & --- & $-0.62\pm0.51$ & $8.77\pm2.28$ & 0.50 \\
\hline
Dw3 stream (all) & 13 & $-0.61\pm0.01$ & $-0.73\pm0.55$ & $9.18\pm1.60$ & 0.54 \\
\hline
Relaxed halo\tablefootmark{a} & 293 & --- & $-0.67\pm0.50$ & $8.96\pm2.17$ & 0.51 \\
\hline
\end{tabular}
\tablefoot{Association radius 10\,kpc. Errors in [Fe/H]$_{\rm GC}$ and age are standard deviations.
 [Fe/H]$_{\rm lit}$: median photometric metallicities of the stars in the HST/ACS pointings of \citet[Table 5]{Crn:2019}, with the uncertainty of the median (the value for Dw3 North excludes stars with [Fe/H]~$> -0.5$; for the full Dw3 stream we give the value of the Dw3 remnant). $f_{\rm Int}$: fraction of GCs in the Int population. \tablefoottext{a}{GCs farther than 10\,kpc from any substructure, within the same range of projected radii as the stream-associated GCs (20--107\,kpc).}}
\end{table}
       
    \section{Summary and Conclusions} 
    \label{sec:conclusions}
    
    We present an imaging study of the GCS of NGC\,5128 based on 12-band photometry. This work provides the first homogeneous narrow-band photometric study of its GC system, using seven filters specifically designed to probe key spectral features. For example, the $J$0861 filter probes the spectral region of the Ca II triplet, a well-known metallicity indicator. These data are complemented by five broad-band filters from DECam. Narrow-band photometry was obtained for the entire GC catalogue compiled by \citet{Taylor:2017}, which comprises approximately 3000 clusters, covering a projected radial extent of up to $\sim$186\,kpc ($\sim$32\,$R_{\rm e}$). After applying cleaning criteria and imposing a threshold on the probability of being a genuine GC, we performed SED fitting with CIGALE for 1394 GC candidates. This is the first study to provide ages and metallicity estimates for a final sample of 884 clusters with reliable fits ($\chi^2_\nu \leq 2$). Our main conclusions are as follows.
    
    \begin{enumerate}
    
    \item Our metallicity estimates show good agreement with spectroscopic measurements by \citet{Beasley:2008} and \citet{Hernandez:2018}, with a mean absolute error of $\sim$0.26--0.28\,dex, demonstrating the reliability of narrow- and broad-band photometry sensitive to key stellar absorption features for deriving physical properties of extragalactic GCs through SED fitting. The inclusion of the narrow-band filters improves the accuracy of the metallicities with respect to the broad-band filters alone, mainly by partially breaking the degeneracy between metallicity and dust attenuation. They also help to partially break the age--metallicity degeneracy, although only for the brightest clusters. The absolute metallicity scale carries a systematic uncertainty of up to $\sim$0.3\,dex associated with the modelling choices.
    
    \item Stellar population parameters derived from SED fitting reveal a broad metallicity distribution with tentative multimodality. For the full sample of 884 GCs, the BIC minimum occurs at $n=4$, but bootstrap tests in which each [Fe/H] value is perturbed according to its uncertainty favour $n=2$ in $50.0\%$ of the trials, $n=3$ in $49.0\%$, and $n\ge4$ in only $1.0\%$. For the old ($>8$~Gyr) subsample, $n=3$ is selected in $55.5\%$ of the trials and $n=2$ in $38.5\%$, supporting the three-population model for the old population. A separate young ($<8$~Gyr) and relatively metal-rich population, identified in the age--metallicity plane (upper region of Figure~\ref{fig:age-fe}), is likely associated with the recent major merger of NGC\,5128. We therefore adopt the three-component model as a physically motivated working hypothesis for the old GCS, while noting that for the full sample the distinction between two and three components is only marginal. The three populations are present at all radii. We also note that the old metal-rich population is affected by a systematic overestimation of photometric metallicity and should not be interpreted as a genuine ancient solar-metallicity population.

    \item Taking advantage of the extended radial coverage of our GC sample and the reliability of the CIGALE fits, we investigate both the global radial metallicity gradient and the gradients of the subpopulations identified by GMM. The global gradient, computed for the full sample, reveals a moderate negative trend ($-0.110 \pm 0.035$\,dex\,dex$^{-1}$), indicating that metallicity decreases with projected galactocentric distance, consistent with a centrally concentrated metal-rich population. This gradient is driven by the old GCs, whereas the young GCs show no significant gradient.

    \item When separated into subpopulations, both MR and MP GCs show significant negative radial metallicity gradients, indicating that the inner regions host more metal-rich clusters than the outer halo. This trend is consistent with formation scenarios involving more efficient chemical enrichment in the inner regions. In contrast, the Int subpopulation exhibits a flatter gradient, consistent with the radial mixing of the halo GC population produced by the late merger. The global radial metallicity gradient is primarily driven by the MR and MP populations, while the Int population has a weaker contribution due to its flatter metallicity distribution. These gradients are robust: the MP and MR slopes remain negative when their uncertainties are estimated with a jackknife or a bootstrap, and for all the modelling choices tested with CIGALE. In contrast, the flat Int gradient is recovered with the XSL library but not with BC03.
When the sample is divided into three radial bins, the mean metallicities of the MP and MR GCs are lower in the outer bins, and the fraction of MR GCs decreases outwards (from 0.29 to 0.17) for all the modelling choices.

   \item The MR GCs are significantly more centrally concentrated than the MP and Int GCs (median projected radii of 76, 95, and 98\,kpc, respectively), whereas the MP and Int GCs have indistinguishable radial distributions. We find no significant evidence of azimuthal segregation among the three populations.

   \item We found that most (21 of 25) GCs associated with the stellar streams in the halo of NGC~5128 (e.g., the Dw3 stream) have ages $\geq 8$\,Gyr, consistent with an ancient origin unrelated to the recent major merger \citep[e.g.,][]{wan20}. Their metallicities, ages, and population fractions are indistinguishable from those of the GCs in the relaxed halo at similar radii, although the small numbers only allow us to exclude large differences.
    
    \end{enumerate}
    
    Overall, this study demonstrates that wide-field multi-band photometric surveys are capable of recovering GC metallicities that agree with spectroscopic values within a mean absolute error of $\sim$0.26--0.28\,dex, while covering substantially larger areas and at a fraction of the observational cost. This opens a promising avenue for systematic studies of galaxy assembly histories in the local universe through their GC systems. Future surveys with even richer filter sets, such as J-PAS \citep{Benitez:2014}, which employs 56 narrow-band filters covering the entire optical range, will further improve the constraints on age and metallicity, enabling more detailed reconstructions of galaxy formation histories across a wide range of environments. In particular, the detailed view of NGC~5128 hierarchical assembly provided by our GC analysis, including evidence for recent major merger and prolonged satellite accretion, makes this galaxy a fundamental test case for testing such future observations. Our results also provide a benchmark for future comparisons with analogues of NGC\,5128 in cosmological simulations (e.g. TNG50), in which the redistribution of GCs by mergers can be traced in time.

    \section*{Data availability} 
    The T80S narrow-band photometry of the GC candidates of \citet{Taylor:2017} and the ages and metallicities derived with CIGALE are only available in electronic form at the CDS via anonymous ftp to cdsarc.u-strasbg.fr (130.79.128.5) or via \url{http://cdsweb.u-strasbg.fr/cgi-bin/qcat?J/A+A/}.
    
   \begin{acknowledgements}
   We thank the referee for the careful revision, that helped improve the paper.
    LAG-S acknowledges support from the CAPES/AUGM exchange programme between UNLP and UFRGS (Edital nº 16/2024) and CONICET, and from grant \#2025/14514-3, São Paulo Research Foundation (FAPESP). MTM acknowledges the Brazilian agencies: Conselho Nacional de Desenvolvimento Científico e Tecnológico (CNPq) through grant 140900/2021-7, Coordenação de Aperfeiçoamento de Pessoal de Nível Superior (CAPES) through 88887.936624/2024-00 and Fundação de Amparo à Pesquisa do Estado de São Paulo (FAPESP) through grant 2025/09192-7. ACS acknowledges support from FAPERGS (grants 23/2551-0001832-2 and 24/2551-0001548-5), CNPq (grants 314301/2021-6, 312940/2025-4, 445231/2024-6, and 404233/2024-4), and CAPES (grant 88887.004427/2024-00). A.M. gratefully acknowledges support by FONDECYT Regular grant 1251882 and by the ANID BASAL project FB210003, as well as funding from the HORIZON-MSCA-2021-SE-01 Research and Innovation Programme under the Marie Sklodowska-Curie grant agreement number 101086388. We thank Matheus Koren for their careful reading of the article and suggestions. This work was funded with grants from Consejo Nacional de Investigaciones Cient\'{\i}ficas y T\'ecnicas de la Rep\'ublica Argentina, and Universidad Nacional de La Plata (Argentina). The S-PLUS project, including the T80-South robotic telescope and the S-PLUS scientific survey, is a partnership between FAPESP, the Observat\'orio Nacional (ON), the Federal University of Sergipe (UFS), and the Federal University of Santa Catarina (UFSC), with important contributions from other collaborating institutes in Brazil, Chile (Universidad de La Serena), and Spain (CEFCA). This work made use of S-PLUS data obtained through a Target of Opportunity programme. This research made use of Astropy \citep{2013A&A...558A..33A,2018AJ....156..123A,2022ApJ...935..167A}, CIGALE \citep{Boquien:2019}, Photutils \citep{larry:2025}, NumPy \citep{Harris:2020}, Matplotlib \citep{Hunter:2007}, and pandas \citep{Mckinney:2010}.
    \end{acknowledgements}
    
\bibliographystyle{bibtex/aa}
\bibliography{bibtex/references}

\begin{appendix}
\nolinenumbers

\section{Filter system and synthetic photometry validation}
\label{sec:filters}

\begin{figure}[H]
    \centering
    \includegraphics[width=0.5\textwidth]{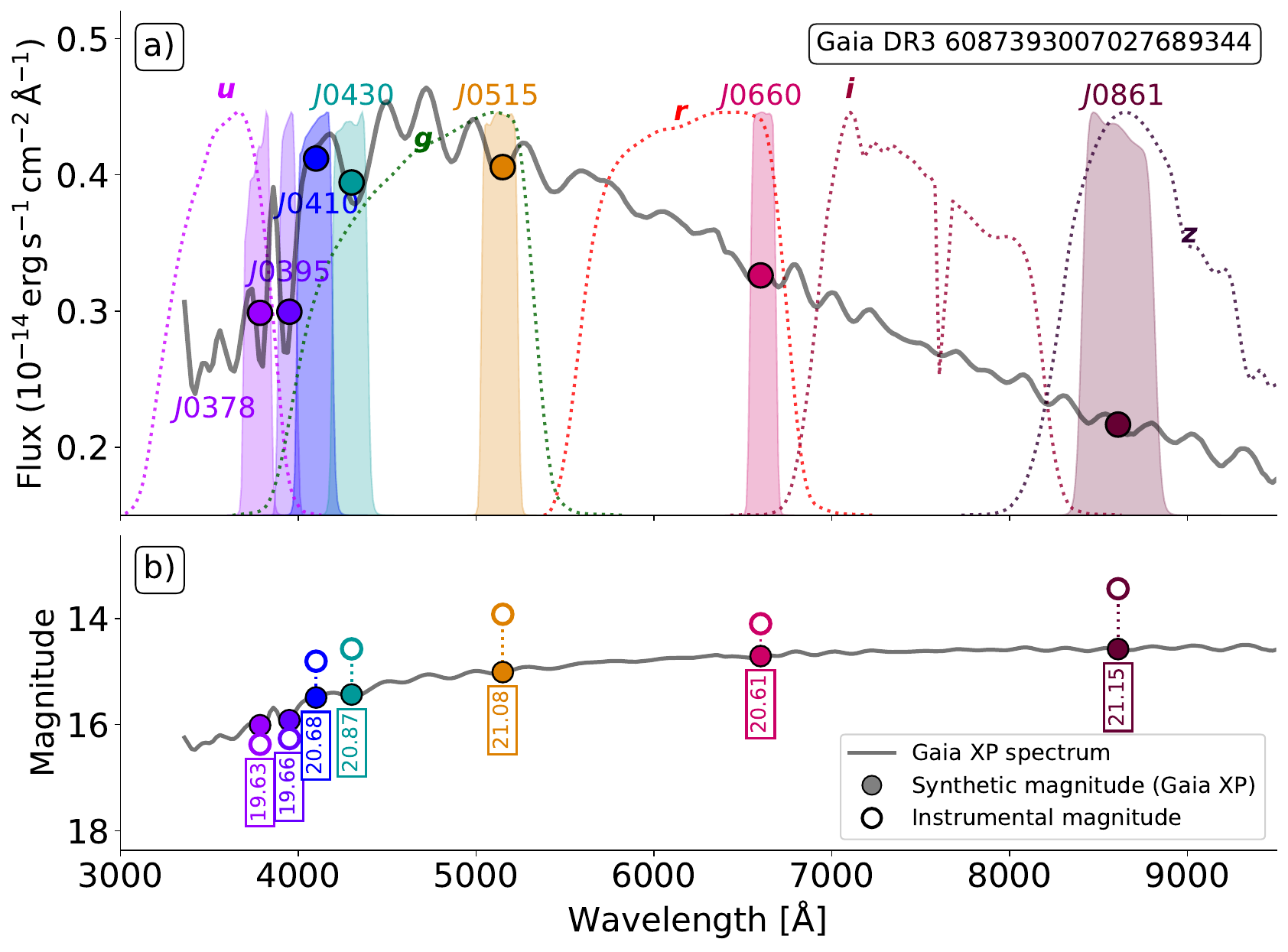}
    \caption{Photometric calibration of the T80S narrow-band data, illustrated for the reference star Gaia DR3 6087393007027689344 (field CenA01). \textit{a)} Gaia XP spectrum (grey line), with the transmission curves of the seven T80S narrow-band filters (filled curves) and of the SDSS $u'g'r'i'z'$ broad-band filters (dotted curves), the system in which the DECam photometry of \citet{Taylor:2017} is calibrated. Circles show the synthetic narrow-band magnitudes obtained by convolving the spectrum with the filter transmission curves. \textit{b)} Gaia XP spectrum in AB magnitudes (grey line), synthetic magnitudes (filled circles), and instrumental magnitudes (open circles). The boxes give the zero point of the CenA01 pointing in each filter, computed from its 100 reference stars (Sect.~\ref{sec:Aper-pho}).}
    \label{fig:exam-synt}
    \end{figure}

Table~\ref{tab:filters} summarises the main features of the narrow-band S-PLUS filter system, as well as the broad-band DECam filters used in this study. For illustration, Figure~\ref{fig:exam-synt} shows the transmission curves of the narrow-band filters together with a Gaia XP spectrum of a representative reference star used for calibration.
 
    \begin{table*}
    \centering
    \caption{Filter System Characteristics}
    \label{tab:filters}
    \begin{tabular}{llcccc}   
    \hline
    \hline
    Instrument & Filter & $\lambda_{\mathrm{eff}}$ & $\Delta\lambda$ & Exp.\ Time & Primary \\
     & Name & (\AA) & (\AA) & (s) & Spectral Feature \\
    \hline
     \textit{T80-South-Camera}& $J0378$ & 3770 & 151 &  $3\times220$ & [O\,\textsc{ii}] $\lambda$3727 \\
    \textit{Narrow-band} & $J0395$ & 3940 & 103 & $3\times118$ & Ca\,\textsc{h+k} $\lambda\lambda$3934,3968 \\
     & $J0410$ & 4094 & 201 & $3\times59$  & H$\delta$ $\lambda$4101 \\
     & $J0430$ & 4292 & 201 & $3\times57$ & CH G-band $\lambda$4300 \\
     & $J0515$ & 5133 & 207 & $3\times61$ & Mg\,\textsc{b} triplet $\lambda$5175 \\
     & $J0660$ & 6614 & 147 & $3\times290$ & H$\alpha$ $\lambda$6563 \\
     & $J0861$ & 8611 & 408 & $3\times80$ & Ca\,\textsc{ii} triplet $\lambda\lambda$8498,8542,8662 \\
    \hline
    Blanco/DECam & $u$ & 3543 & 570 & --- & Continuum (UV) \\
    (\textit{Taylor+2017}) & $g$ & 4770 & 1480 & --- & Continuum (blue) \\
    \textit{Broad-band} & $r$ & 6231 & 1380 & --- & Continuum (red) \\
     & $i$ & 7625 & 1535 & --- & Continuum (near-IR) \\
     & $z$ & 9134 & 1370 & --- & Continuum (IR) \\
    \hline
    \end{tabular}
    \tablefoot{Narrow-band filters are from the T80-South telescope at CTIO \citep{Mendes:2019, Cenarro:2019}. Exposure times are the sum of three individual exposures per field, following the standard S-PLUS main survey. DECam broad-band filters are from the Dark Energy Camera at CTIO, with photometry from \citet{Taylor:2017}. $\lambda_{\mathrm{eff}}$: effective wavelength; $\Delta\lambda$: FWHM bandwidth. Spectral features are identified for the narrow-band filters; broad-band filters primarily sample the stellar continuum. The combined system provides 12-band coverage from $\sim$3500--9500~\AA.
    }
    \end{table*}

\section{Galaxy Background Subtraction} 
\label{sec:galaxy_subtraction}
    
    We implemented a galaxy background subtraction technique as a critical preprocessing step to obtain reliable photometry of GCs in regions dominated by the bright background of NGC\,5128. The methodology was based on an unsharp masking technique, used regularly in GCs systems studies \citep[e.g.][]{Cantiello:2014, Beasley:2016, Obasi:2024}, and implemented here following the approach successfully applied to S-PLUS data by \citet{Buzzo:2022}.
    
    The unsharp mask procedure consisted of two main steps: first, we applied a median filter with a 25$\times$25 pixel box to remove point sources and small-scale structures while preserving the large-scale galaxy light distribution. Second, we convolved the median-filtered image with a circular Gaussian kernel with $\sigma = 5$ pixels to model the smooth galaxy background. The final residual image for photometry was obtained by subtracting this galaxy background model from the original science image.

\begin{figure*}
    \centering
    \includegraphics[width=\textwidth]{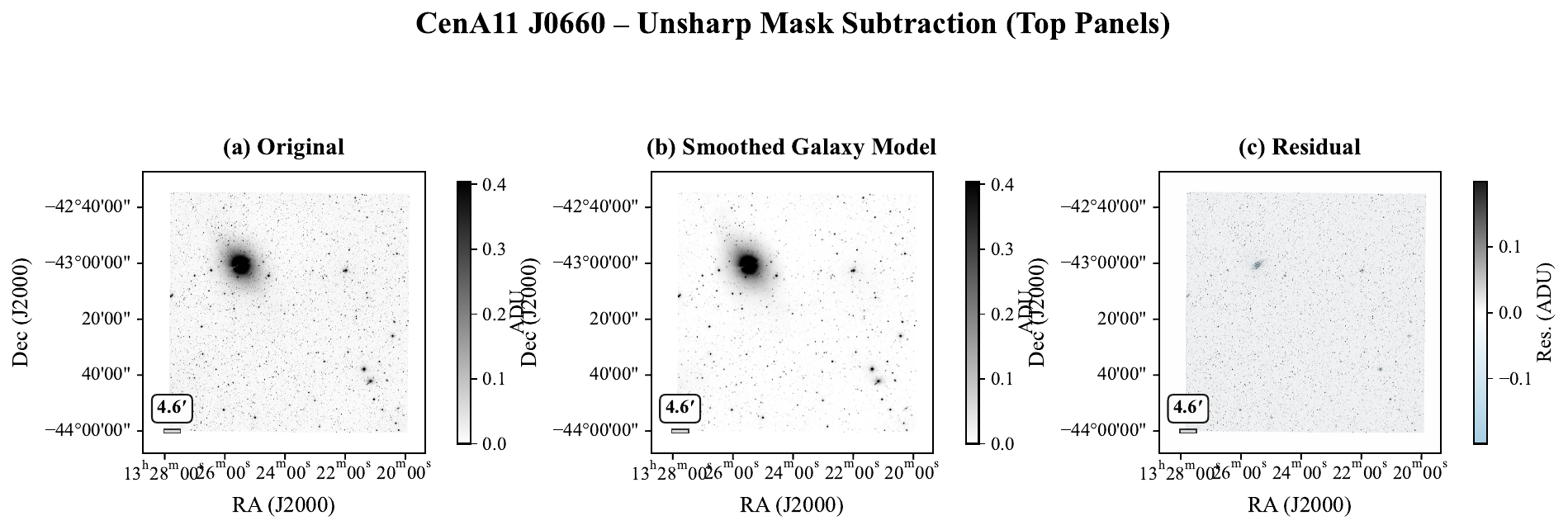}
    \caption{
      Galaxy background subtraction for CenA11 in $J$0660. \textit{From left to right:} (a) original image, (b) galaxy background model, and (c) residual image after subtraction.}
    \label{fig:unsharp_comparison}
    \end{figure*}

    This technique effectively separates the diffuse galaxy light from compact sources, as demonstrated in Figure~\ref{fig:unsharp_comparison}. The unsharp mask successfully suppresses the dominant galaxy background while preserving GCs and other point sources, enabling robust photometric measurements in regions that would otherwise be photon-dominated by the galaxy light. The parameters were optimised through iterative testing on the CenA11 field in the $J$0660 filter, which samples H$\alpha$ emission and shows particularly strong galaxy background gradients. It was then applied to all seven filters and all fields.

    \section{Galactic Extinction Correction}
     \label{sec:extinc}
    
    All photometry was corrected for Galactic foreground extinction using the dust maps of \citet{Schlegel:1998} (SFD), queried via the \texttt{dustmaps} package \citep{Green:2019}. We adopted the standard Milky Way extinction parameter $R_V = 3.1$.
    
    For the narrow-band filters, we applied the official extinction coefficients $A_{\lambda}/A_V$ from the S-PLUS instrumental characterisation (see Table A.1 from \citealp{Herpich:2024}), which are based on the \citet{Fitzpatrick:1999} extinction law. Although our observations were taken as part of a separate programme, they were obtained with the same T80S telescope, filter set, and T80Cam detector used in the main S-PLUS survey, making these coefficients fully applicable. The extinction in each narrow-band filter was computed as $A_{\lambda} = (A_{\lambda}/A_V) \times A_V$, where $A_V = R_V \times E(B-V)_{\text{SFD}}$.
    
    For the complementary DECam broadband photometry from \citet{Taylor:2017}, we adopted the extinction coefficients $A_{\lambda}/E(B-V)$ listed in Table~6 of \citet{Schlafly:2011}, which provide values specifically calibrated for the SDSS filter system. The extinction for DECam filters was calculated directly as $A_{\lambda} = (A_{\lambda}/E(B-V)) \times E(B-V)_{\text{SFD}}$.
    
    The resulting median Galactic reddening for our sample of  GC candidates in NGC~5128 is $E(B-V)_{\text{SFD}} = 0.113$~mag, corresponding to a median $A_V = 0.35$~mag. All observed magnitudes were corrected on a per-source basis using the SFD reddening value at each cluster coordinates. Typical extinction corrections are $A_{\lambda} \approx 0.53$~mag for the $J$0378 filter and $A_{\lambda} \approx 0.38$~mag for the $g$-band. All observed magnitudes were dereddened as $m_{\lambda}^{\text{corr}} = m_{\lambda}^{\text{obs}} - A_{\lambda}$, and fluxes were scaled by $10^{0.4 A_{\lambda}}$, with uncertainties propagated accordingly.
    
    \section{photometric quality criteria}
    \label{sec:quality}
    
    The thresholds were defined to obtain objects with good photometry while retaining a reliable number of sources, so as not to lose too many GC candidates. These thresholds were established considering that the blue filters have lower sensitivity and transmission, and are more affected by extinction. Table~\ref{tab:quality_cuts} lists, for each filter, the maximum tolerated per-object photometric error and the minimum signal-to-noise ratio adopted in the selection process, which together were
designed to yield the median sample errors below 0.5 mag discussed in Section~\ref{sec:SED-Fitting}.
    
    \begin{table}
    \centering
    \caption{Photometric quality criteria adopted for the final GC sample.}
    \label{tab:quality_cuts}
    \begin{tabular}{lcc}
    \hline
    Filter & Max. error (mag) & Min. SNR \\
    \hline
    $J$0378 & 0.8 & 1.5 \\
    $J$0395 & 0.7 & 1.5 \\
    $J$0410 & 0.5 & 2.0 \\
    $J$0430 & 0.5 & 2.0 \\
    $J$0515 & 0.4 & 3.0 \\
    $J$0660 & 0.3 & 4.0 \\
    $J$0861 & 0.4 & 3.0 \\
    \hline
    \end{tabular}
    \end{table}
    
    \section{CIGALE Configuration}
\label{sec:conf}

We configured CIGALE with the modules listed in Table~\ref{tab:cigale_config},
optimised for old stellar populations typical of globular clusters.

\begin{table*}[h!]
\centering
\caption{CIGALE modules and parameter grid adopted in this work.}
\label{tab:cigale_config}
\small
\begin{tabular}{lll}
\hline
Module & Description & Key parameters \\
\hline
\texttt{sfhdelayed} & Delayed SFH; approximates SSP for small $\tau$ & $\tau_{\rm main}=0.1,1,2,3,5,50,100$ Myr \\
\texttt{xsl} & XSL SSP library; Chabrier IMF & $Z=0.0004$--$0.03$ (5 values) \\
\texttt{dustatt\_modified\_starburst} & Modified Calzetti law; low attenuation & $E(B-V)_{\rm lines}=0$--$0.7$ mag \\
\texttt{dale2014} & Dust emission; AGN off & fracAGN$=0$ \\
\texttt{redshifting} & Fixed redshift & $z=0.001825$ \\
\hline
\end{tabular}
\end{table*}

Ages were sampled with 14 values from 1 to 13~Gyr, with finer sampling at $\gtrsim10$~Gyr. Dust attenuation included 11 values of $E(B-V)_{\rm lines}$, 3 values of the attenuation reduction factor, and 11 values of the power-law slope. The resulting grid contains 177,870 models. For the broad bands we adopted the SDSS $u'g'r'i'z'$ transmission curves, since the photometry of \citet{Taylor:2017} is calibrated onto the AB $u'g'r'i'z'$ standard system using the standard-star field LSE\_44 \citep{Taylor:2016}. Using instead the natural DECam transmission curves substantially degrades the fits (571 vs. 884 GCs with $\chi^2_\nu \le 2$).

\section{Age-metallicity diagram coloured by $(g-i)_0$}
\label{sec:age-meta-gi}

\begin{figure}
    \centering
    \includegraphics[width=0.5\textwidth]{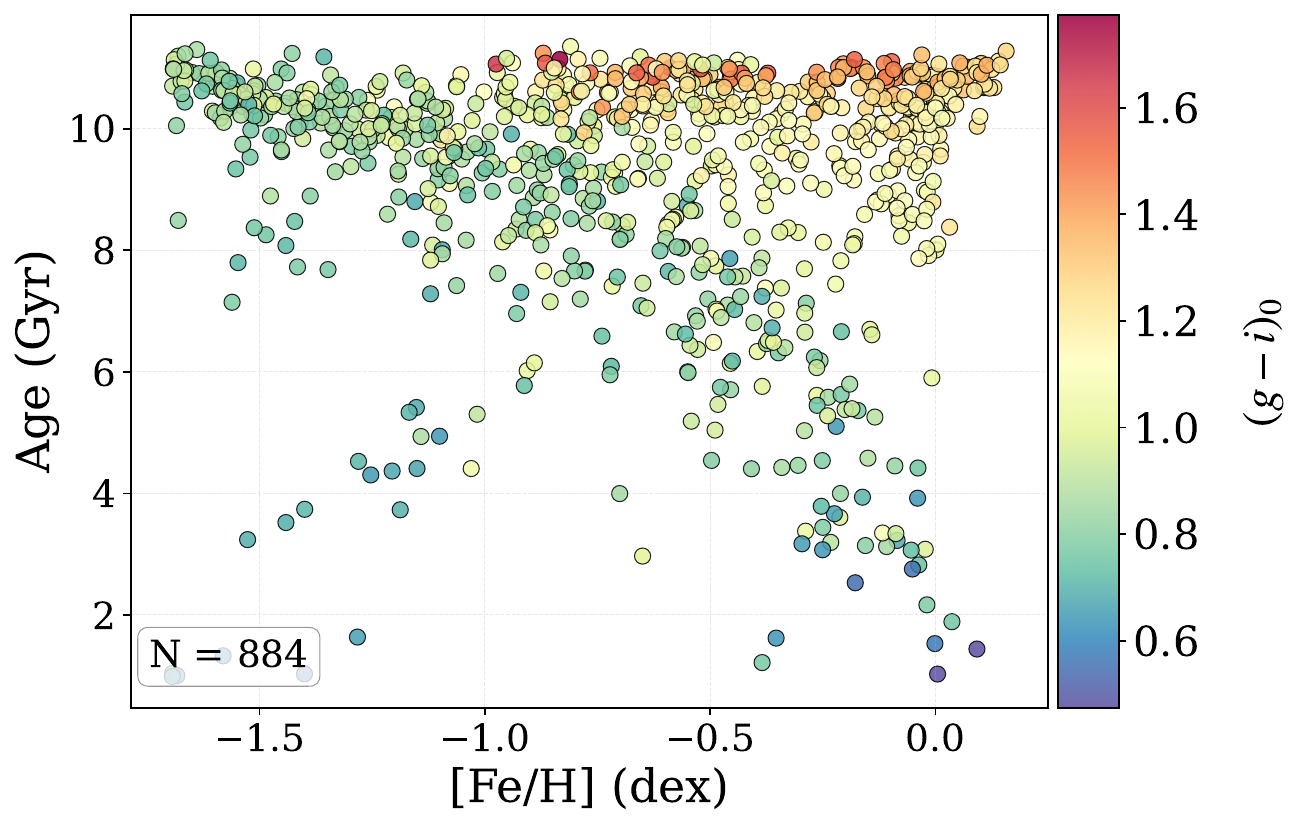}
    \caption{Same age--metallicity diagram as Figure~\ref{fig:age-fe}, but now colour-coded by the dereddened $(g-i)_0$ colour. Only objects with good SED fits ($\chi^2_\nu \leq 2.0$) are shown.}
    \label{fig:age-fe-g-i}
    \end{figure}

Figure~\ref{fig:age-fe-g-i} shows this diagram for the 884 GCs with good-quality fits ($\chi^2_\nu \leq 2.0$). As anticipated from stellar population synthesis models, $(g-i)_0$ correlates primarily with metallicity at fixed old age, with redder colours corresponding to more metal-rich clusters. However, objects with $(g-i)_0 \lesssim 1$ trace a continuous sequence from old, metal-poor clusters to younger, more metal-rich ones, illustrating the age--colour degeneracy. Their blue
colours, despite high metallicities, arise because younger ages shift the integrated light blueward. In contrast, objects with $(g-i)_0 \gtrsim 1$ are predominantly old and metal-rich. This separation provides a photometric confirmation of the two-component
structure inferred from the CIGALE analysis.

\section{GMM population results}
\label{sec:gmm_tables}

\begin{figure*}
    \centering
    \includegraphics[width=\textwidth]{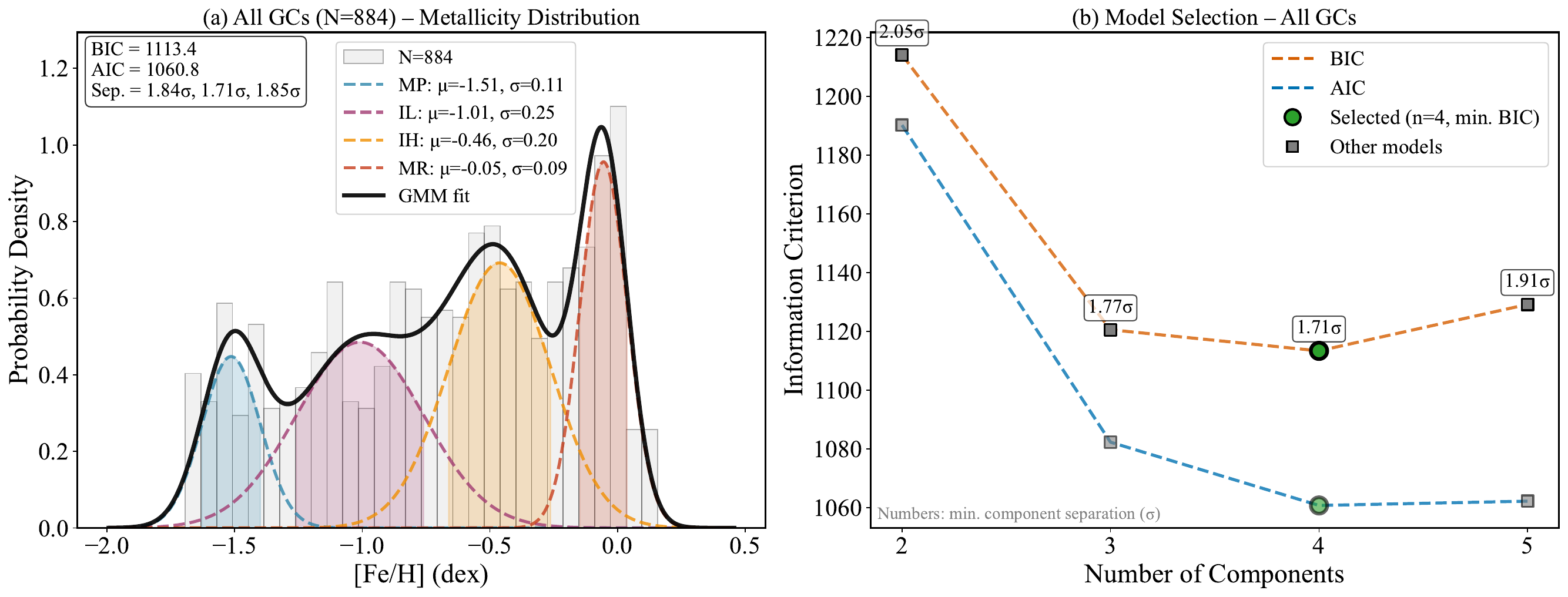}
        \caption{Results of the GMM analysis for the complete sample of 884 globular clusters in NGC\,5128 with $\chi^2_\nu \leq 2$. \textit{Left panel:} Metallicity distribution (histogram) with the best-fitting four-component GMM (solid black curve). Individual Gaussian components are shown as dashed curves: metal-poor (MP, blue: $\mu = -1.514$, $\sigma = 0.114$\,dex, $f = 12.8\%$), intermediate-low (IL, purple: $\mu = -1.009$, $\sigma = 0.249$\,dex, $f = 30.3\%$), intermediate-high (IH, orange: $\mu = -0.462$, $\sigma = 0.200$\,dex, $f = 34.6\%$), and metal-rich (MR, red: $\mu = -0.055$, $\sigma = 0.093$\,dex, $f = 22.2\%$). The shaded areas mark $\pm1\sigma$ around the mean of each component. \textit{Right panel:} Bayesian Information Criterion (BIC, orange) and Akaike Information Criterion (AIC, blue) for models with 2 to 5 components. The minimum BIC occurs for $n=4$ (highlighted with a green circle), providing evidence ($\Delta\mathrm{BIC}=7.2$) in favour of the four-component model over the three-component model (see Table~\ref{tab:gmm_full}). Numbers above the BIC points indicate the minimum separation between components (in $\sigma$). However, this solution is not robust against the [Fe/H] uncertainties (Sect.~\ref{sec:GC-Sub}).}
    \label{fig:Fe-distr-gmm-full}
    \end{figure*}

\begin{figure*}
    \centering
    \includegraphics[width=\textwidth]{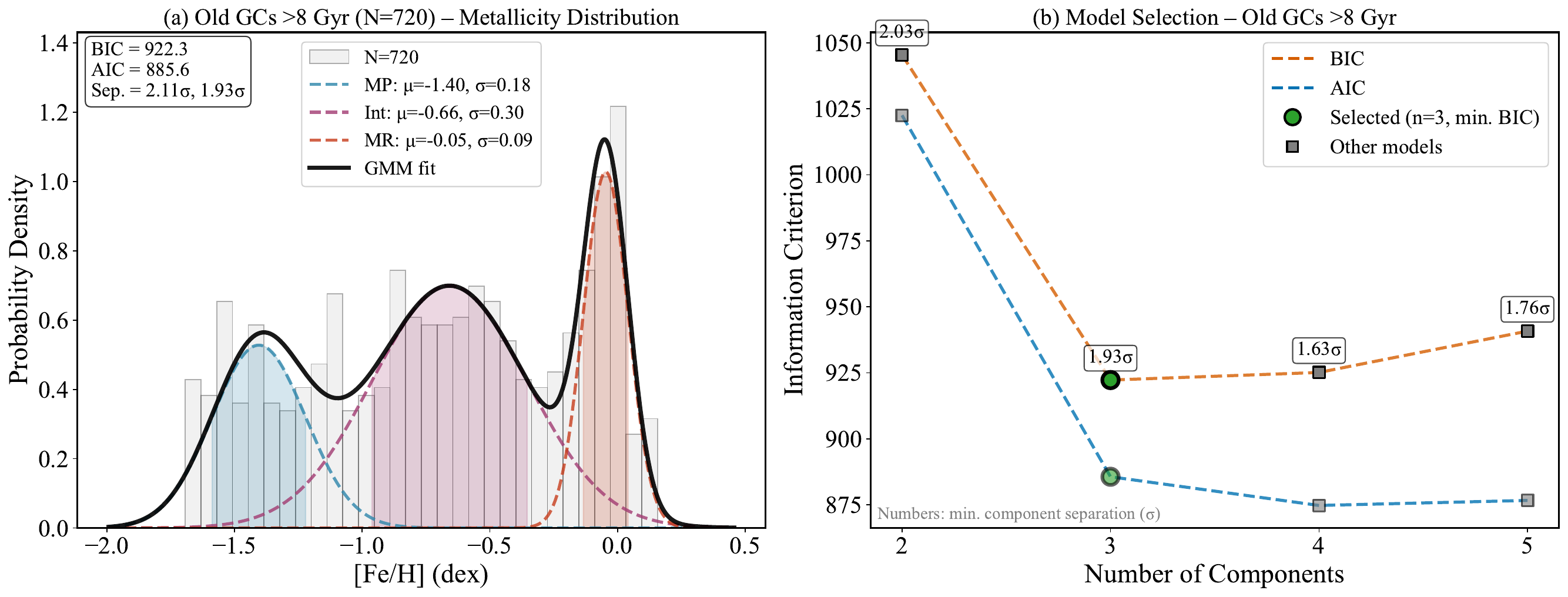}
        \caption{As Figure~\ref{fig:Fe-distr-gmm-full}, but restricted to old globular clusters with ages $>8$ Gyr ($N=720$). \textit{Left panel:} Metallicity distribution (histogram) with the best-fitting three-component GMM (solid black curve). Individual Gaussian components are shown as dashed curves: metal-poor (MP, blue: $\mu = -1.405$, $\sigma = 0.183$\,dex, $f = 24.2\%$), intermediate (Int, purple: $\mu = -0.658$, $\sigma = 0.304$\,dex, $f = 53.3\%$), and metal-rich (MR, red: $\mu = -0.046$, $\sigma = 0.087$\,dex, $f = 22.5\%$). The shaded areas mark $\pm1\sigma$ around the mean of each component. The separations between the components are $2.11\sigma$ (MP--Int) and $1.93\sigma$ (Int--MR). \textit{Right panel:} Bayesian Information Criterion (BIC, orange) and Akaike Information Criterion (AIC, blue) for models with 2 to 5 components. The minimum BIC is attained for $n=3$ (highlighted with a green circle), with a $\Delta\mathrm{BIC}=2.9$ compared to $n=4$, corresponding to a Bayes factor of $4.2$, which constitutes positive evidence in favour of the three-component model. The numbers above the BIC points indicate the minimum separation between components (in $\sigma$).}
    \label{fig:Fe-distr-gmm-old}
    \end{figure*}

Figures~\ref{fig:Fe-distr-gmm-full} and \ref{fig:Fe-distr-gmm-old} show the metallicity distributions and Gaussian fits from the GMM for the complete sample and the old GC subsample, respectively. Tables~\ref{tab:gmm_full} and \ref{tab:gmm_old} list the parameters of the Gaussian Mixture Model fits for the complete sample of 884 GCs and for the old GC subsample (age $>8$ Gyr, $N=720$), respectively. The adopted model has three components; the individual component means, dispersions, and weights are reported for all tested numbers of components. For the complete sample, Fig.~\ref{fig:Fe-distr-gmm-full} shows the minimum-BIC solution ($n = 4$), which is not robust against the [Fe/H] uncertainties; the adopted three-component model is shown in Fig.~\ref{fig:gmm_adopted}
(Sect.~\ref{sec:GC-Sub}).

\begin{table*}
    \centering
    \small
    \caption{Complete Gaussian Mixture Model Results for 884 Globular Clusters in NGC\,5128 (Complete  Sample)}
    \label{tab:gmm_full}
    \begin{tabular}{lcccc}
    \hline
    \hline
    Parameter & 2 comp. & 3 comp. & 4 comp. & 5 comp. \\
    \hline
    BIC                & 1214.2 & 1120.6 & 1113.4 & 1129.2 \\
    AIC                & 1190.2 & 1082.3 & 1060.8 & 1062.2 \\
    $\Delta$BIC$^\dagger$ & +100.8 & +7.2 & 0.0 & +15.8 \\
    Bayes Factor$^\ddagger$ &  $7.67\times10^{21}$ & 36.4 & 1.0 & $2.72\times10^{3}$ \\
    \hline
    \multicolumn{5}{l}{\textit{Component parameters ($\mu \pm \sigma$, weight)}} \\
    \hline
    Comp. 1 & $-1.161\pm0.320$, $0.426$ & $-1.353\pm0.213$, $0.263$ & $-1.514\pm0.114$, $0.128$ & $-1.510\pm0.113$, $0.146$ \\
    Comp. 2 & $-0.310\pm0.265$, $0.574$ & $-0.584\pm0.278$, $0.519$ & $-1.009\pm0.249$, $0.303$ & $-1.157\pm0.121$, $0.146$ \\
    Comp. 3 & --- & $-0.062\pm0.096$, $0.218$ & $-0.462\pm0.200$, $0.346$ & $-0.802\pm0.121$, $0.181$ \\
    Comp. 4 & --- & --- & $-0.055\pm0.093$, $0.222$ & $-0.460\pm0.132$, $0.255$ \\
    Comp. 5 & --- & --- & --- & $-0.078\pm0.106$, $0.272$ \\
    \hline
    \multicolumn{5}{l}{\textit{Descriptive metrics}} \\
    \hline
    Min. separation ($\sigma$) & 2.05 & 1.77 & 1.71 & 1.91 \\
    Mean membership prob.      & 0.921 & 0.883 & 0.846 & 0.884 \\
    Min. membership prob.      & 0.916 & 0.833 & 0.832 & 0.834 \\
    \hline
    \multicolumn{5}{l}{$^\dagger$ $\Delta$BIC relative to the minimum BIC model (n=4).} \\
    \multicolumn{5}{l}{$^\ddagger$ Bayes factor $\mathrm{BF}(M_4,M_n)=\exp[(\mathrm{BIC}_n-\mathrm{BIC}_4)/2]$.} \\
    \end{tabular}
    \end{table*}

     \begin{table*}
    \centering
    \small
    \caption{Complete Gaussian Mixture Model Results for 720 Old Globular Clusters (Age $>$8 Gyr) in NGC\,5128}
    \label{tab:gmm_old}
    \begin{tabular}{lcccc}
    \hline
    \hline
    Parameter & 2 comp. & 3 comp. & 4 comp. & 5 comp. \\
    \hline
    BIC                & 1045.4 & 922.3 & 925.1 & 940.8 \\
    AIC                & 1022.5 & 885.6 & 874.8 & 876.7 \\
    $\Delta$BIC$^\dagger$ & +123.2 & 0.0 & +2.9 & +18.5 \\
    Bayes Factor$^\ddagger$ &    $5.54\times10^{26}$ & 1.0 & 4.20 & $1.05\times10^{4}$ \\
    \hline
    \multicolumn{5}{l}{\textit{Component parameters ($\mu \pm \sigma$, weight)}} \\
    \hline
    Comp. 1 & $-1.155\pm0.325$, $0.475$ & $-1.405\pm0.183$, $0.242$ & $-1.509\pm0.115$, $0.149$ & $-1.514\pm0.109$, $0.157$ \\
    Comp. 2 & $-0.290\pm0.275$, $0.525$ & $-0.658\pm0.304$, $0.533$ & $-1.036\pm0.235$, $0.285$ & $-1.163\pm0.130$, $0.164$ \\
    Comp. 3 & --- & $-0.046\pm0.087$, $0.225$ & $-0.518\pm0.215$, $0.329$ & $-0.811\pm0.118$, $0.176$ \\
    Comp. 4 & --- & --- & $-0.046\pm0.089$, $0.237$ & $-0.481\pm0.147$, $0.239$ \\
    Comp. 5 & --- & --- & --- & $-0.058\pm0.097$, $0.265$ \\
    \hline
    \multicolumn{5}{l}{\textit{Descriptive metrics}} \\
    \hline
    Min. separation ($\sigma$) & 2.03 & 1.93 & 1.63 & 1.76 \\
    Mean membership prob.      & 0.916 & 0.896 & 0.851 & 0.879 \\
    Min. membership prob.      & 0.913 & 0.871 & 0.808 & 0.790 \\
    \hline
    \multicolumn{5}{l}{$^\dagger$ $\Delta$BIC relative to the minimum BIC model (n=3).} \\
    \multicolumn{5}{l}{$^\ddagger$ Bayes factor $\mathrm{BF}(M_3,M_n)=\exp[(\mathrm{BIC}_n-\mathrm{BIC}_3)/2]$.} \\
    \end{tabular}
    \end{table*}

\section{Two-dimensional GMM Analysis}
    \label{sec:2D-GMM}

\begin{figure*}
    \centering
    \begin{minipage}{0.48\textwidth}
    \centering
    \includegraphics[width=\textwidth, clip]{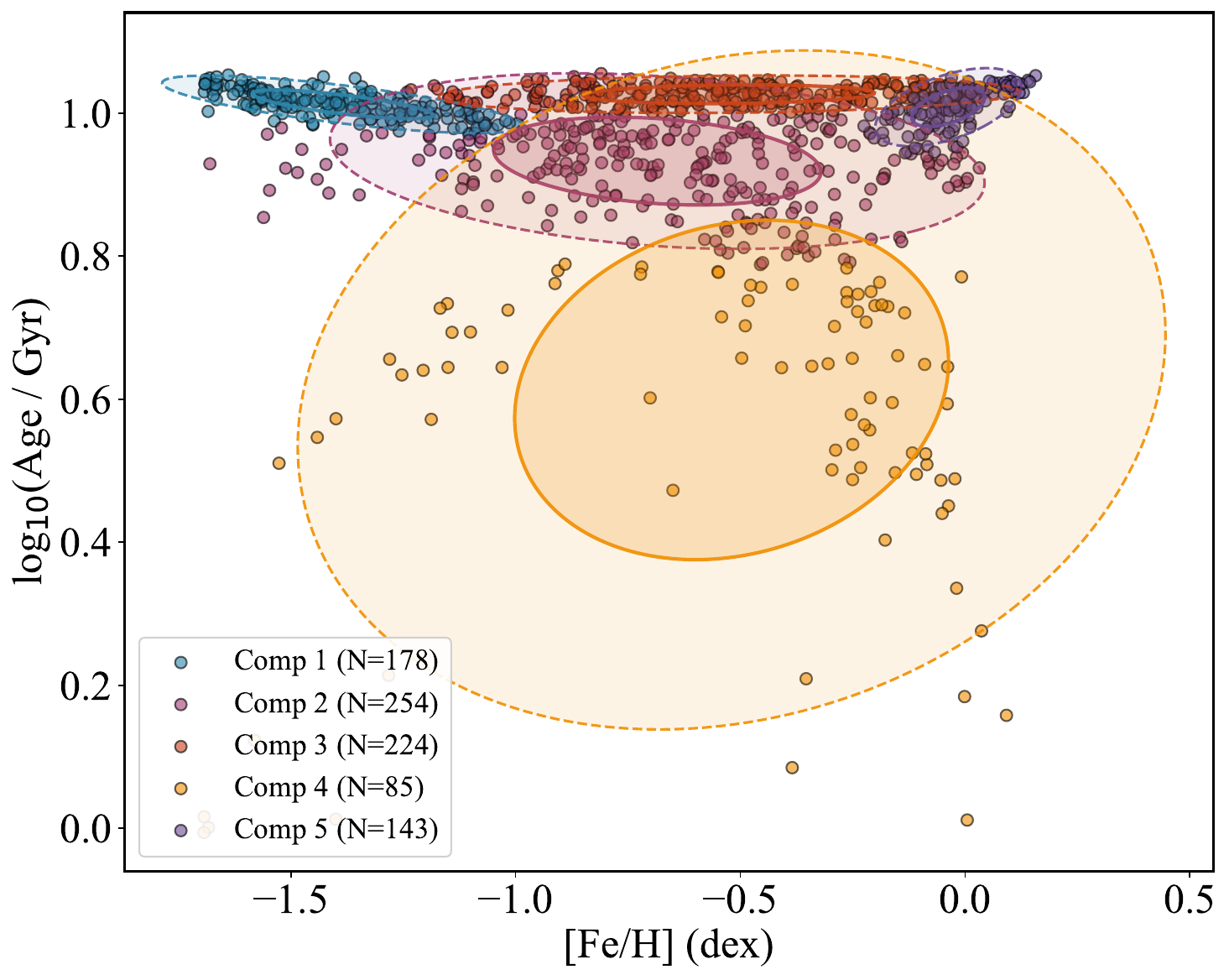}
    \end{minipage}
    \hfill
    \begin{minipage}{0.48\textwidth}
    \centering
    \includegraphics[width=\textwidth, clip]{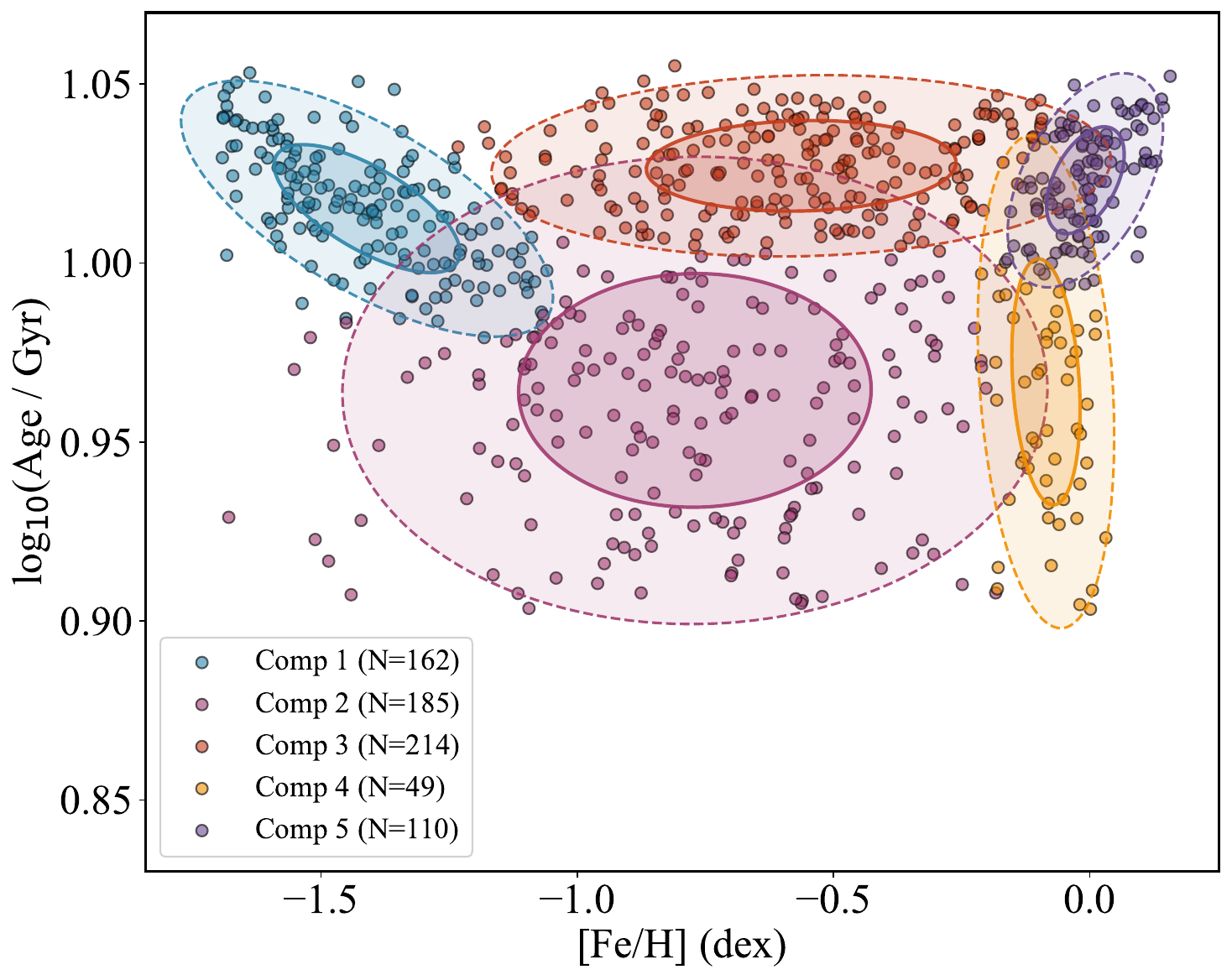}
    \end{minipage}
    \caption{Results of the 2D GMM model using metallicity and $\log(\mathrm{Age}/\mathrm{Gyr})$ as input. \textit{Left panel}: Full sample with good CIGALE fits. Five groups are found, in agreement with the BIC criterion. \textit{Right panel}: The same analysis applied only to the old population. Here the BIC also identifies five groups. In both panels, the inner filled ellipses represent the $1\sigma$ confidence regions, while the outer ellipses mark the $2\sigma$ contours.}
    \label{fig:2D-Gmm}
    \end{figure*}

We extend the Gaussian Mixture Model analysis by adding $\log(\mathrm{Age}/\mathrm{Gyr})$ as a second input dimension alongside [Fe/H]. Figure~\ref{fig:2D-Gmm} presents the two-dimensional clustering for the full sample and for the old population. In both cases the BIC selects five components as the optimal solution. However, the additional recovered components are not well separated in metallicity. The minimum separation between the components in [Fe/H] is only 0.01$\sigma$ for the complete sample. For the old population the BIC also selects five groups, which is inconsistent with the three-component model selected in the 1D GMM analysis. We attribute this result to overfitting driven by the age uncertainties inherent in the photometric SED fitting of old populations. \citet{Asad:2020} demonstrates that even with spectroscopic fitting the age uncertainties rise to $\pm0.3$~dex for $\log(\mathrm{Age/yr}) \geq 9.5$, owing to the near-identical SEDs of old RGB-dominated populations. The 2D experiment independently confirms that one of the five components in the full sample (Component~4; Figure~\ref{fig:2D-Gmm} and Table~\ref{tab:gmm2d_both}) is consistent with the young population (mean $\sim$3.6~Gyr), lending support for the recent major merger of NGC\,5128. We therefore retain the three-component 1D model as our primary classification of the GCS.
    
    Table \ref{tab:gmm2d_bic} presents the values of the BIC for the two models. In both cases the BIC selects $n=5$ as the optimal solution, with decisive evidence over all simpler models ($\Delta\mathrm{BIC}>93$ for the full sample; $\Delta\mathrm{BIC}\approx 6$ for the old subsample relative to $n=4$).
    
    \begin{table}[ht!]
    \centering
    \caption{BIC comparison for 2D GMM models ($n=2$--$5$) applied to the complete sample and the old subsample. $\Delta$BIC is measured relative to the minimum-BIC model ($n=5$ in both cases).}
    \label{tab:gmm2d_bic}
    \begin{tabular}{c r r r r}
    \hline\hline
    $n$ & BIC (all) & $\Delta$BIC (all) & BIC (old) & $\Delta$BIC (old) \\
    \hline
    2 & 3856.6 & $+525.1$ & 3867.4 & $+253.7$ \\
    3 & 3609.9 & $+278.4$ & 3708.9 & $+95.2$  \\
    4 & 3425.1 & $+93.7$  & 3619.7 & $+6.0$   \\
    5 & 3331.5 & $0.0$ & 3613.7 & $0.0$ \\
    \hline
    \end{tabular}
    \end{table}
    
    The parameters of the five-components GMM models are listed in Table~\ref{tab:gmm2d_both}.
    
    \begin{table}
    \centering
    \caption{Parameters of the five-component 2D GMM model for the full samples and for the old subsample (\(>8\) Gyr).}
    \label{tab:gmm2d_both}
    \begin{tabular}{c c c c c}
    \hline
    \multicolumn{5}{c}{Full sample} \\
    \hline
    Comp. & [Fe/H] & $\log(\mathrm{Age}/\mathrm{Gyr})$ & Weight ($f$) & $N$ \\
    \hline
    1 & $-1.389\pm0.187$ & $1.01\pm0.02$ & 0.191 & 178 \\
    2 & $-0.660\pm0.351$ & $0.92\pm0.05$ & 0.314 & 254 \\
    3 & $-0.583\pm0.280$ & $1.03\pm0.01$ & 0.250 & 224 \\
    4 & $-0.526\pm0.496$ & $0.56\pm0.22$ & 0.110 & 85 \\
    5 & $-0.030\pm0.083$ & $1.01\pm0.03$ & 0.136 & 143 \\
    \hline
    \multicolumn{5}{c}{Old subsample ($>$8 Gyr)} \\
    \hline
    Comp. & [Fe/H] & $\log(\mathrm{Age}/\mathrm{Gyr})$ & Weight ($f$) & $N$ \\
    \hline
    1 & $-1.417\pm0.169$ & $1.02\pm0.02$ & 0.219 & 162 \\
    2 & $-0.780\pm0.318$ & $0.96\pm0.03$ & 0.291 & 185 \\
    3 & $-0.588\pm0.277$ & $1.03\pm0.01$ & 0.285 & 214 \\
    4 & $-0.081\pm0.062$ & $0.96\pm0.03$ & 0.075 & 49  \\
    5 & $-0.008\pm0.074$ & $1.02\pm0.01$ & 0.130 & 110 \\
    \hline
    \end{tabular}
    \end{table}

\section{Bootstrap distributions of the gradient slopes}
\label{sec:boot_slopes}

\begin{figure*}
    \centering
    \includegraphics[width=\textwidth]{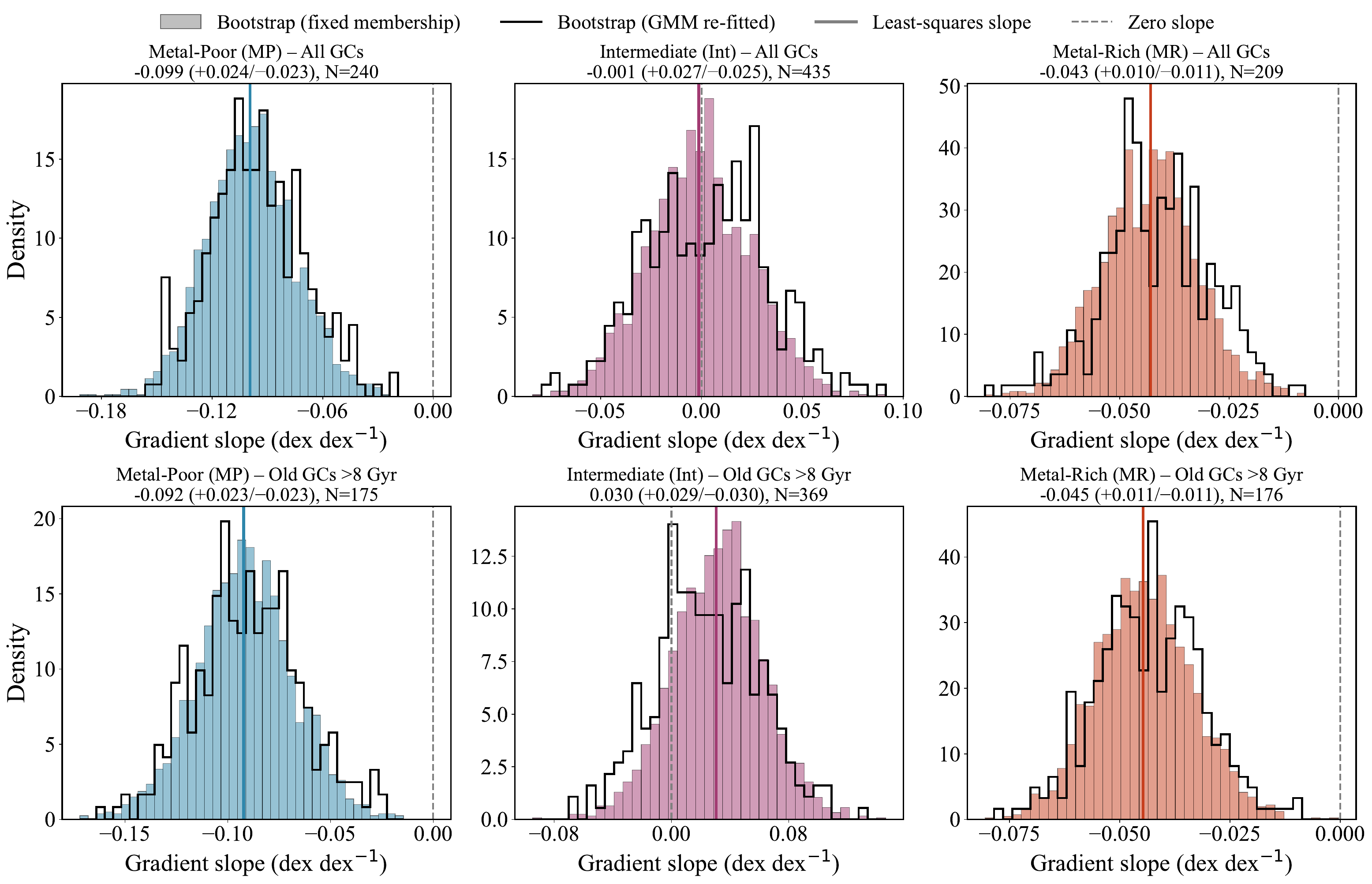}
    \caption{Bootstrap distributions of the radial metallicity gradients of the MP, Int, and MR populations, for the full sample (top) and for the old GCs (bottom). Filled histograms: bootstrap with fixed population membership (2000 realisations); black histograms: bootstrap with the GMM re-fitted in each realisation (300 realisations). The vertical solid lines mark the least-squares slopes, and the dashed lines mark zero.}
    \label{fig:boot_slopes}
\end{figure*}

Figure~\ref{fig:boot_slopes} shows the distributions of the gradient slopes obtained with bootstrap resampling, for fixed population membership and with the GMM re-fitted in each realisation.

    \section{Limitations and Systematic Uncertainties}
    \label{sec:limitations}
    
    A fundamental limitation in photometric studies of stellar populations is the age--metallicity degeneracy \citep{Worthey:1994}. While our 12-band photometry, including seven narrow-band filters targeting specific spectral features, provides better constraints than typical broad-band studies, some residual correlation between age and metallicity estimates persists (Fig.~\ref{fig:age-fe}). This degeneracy is particularly relevant for intermediate-age clusters ($\sim$5--9~Gyr), where the effects of age and metallicity on integrated colours are most similar. However, for the predominantly old GC population of NGC~5128 ($\langle \mathrm{age} \rangle = 9.2 \pm 2.1$~Gyr), the degeneracy is less severe because stellar evolutionary phases are simpler and their integrated colours are more sensitive to metallicity variations at older ages \citep{Conroy:2013}. Furthermore, the inclusion of S-PLUS narrow-band filters tracing age- and metallicity-sensitive features provides additional constraints that help separate the two effects, consistent with the improved metallicity accuracy obtained with the full 12-band system relative to broad-band photometry alone (Section~\ref{sec:comp-lit}). Nevertheless, this systematic uncertainty should be considered when interpreting our age and metallicity distributions, particularly for clusters with intermediate estimated ages.

    As discussed in Section~\ref{sec:comp-lit}, our photometric metallicities are systematically overestimated at the metal-rich end, with only 2 of 27 metal-rich candidates confirmed spectroscopically. This bias is not specific to the XSL library; a similar or larger offset is found when using BC03 models. We therefore interpret the metal-rich component identified by the GMM as likely biased by the age--metallicity degeneracy and the limited metallicity sensitivity of the photometry.

Consequently, the most reliable metal-rich population of NGC\,5128 likely peaks at lower metallicities, around $\mathrm{[Fe/H]}\approx-0.4$ to $-0.5$, consistent with spectroscopic studies \citep{Beasley:2008, Hernandez:2018}. The negative gradients of the metal-poor and metal-rich populations are robust against the modelling choices, whereas the flat gradient of the intermediate population depends on the stellar population library (see Sect.~\ref{sec:gradi-Sub}). However, the global radial metallicity gradient should be interpreted with caution, as it includes the biased metal-rich component.

    \FloatBarrier 

\end{appendix}
\end{document}